\pdfoutput=1
\documentclass[11pt]{article}

\usepackage[margin=1in]{geometry}
\usepackage[T1]{fontenc}
\usepackage{lmodern}
\usepackage{microtype}
\usepackage{amsmath,amssymb,amsthm,mathtools}
\usepackage{booktabs}
\usepackage{array}
\usepackage{enumitem}
\usepackage{xcolor}
\usepackage{tikz}
\usetikzlibrary{arrows.meta,positioning,fit,calc,backgrounds,decorations.pathreplacing,shapes.geometric}
\usepackage{subcaption}
\usepackage[numbers,sort&compress]{natbib}
\usepackage[hidelinks]{hyperref}
\hypersetup{pdfauthor={Tomer Solberg},pdftitle={zk-Sable: Per-Client Zero-Knowledge Proofs of Batched, Bit-Exact LLM Inference with Open Weights}}
\usepackage[capitalise,noabbrev]{cleveref}

\setlist[itemize]{itemsep=0.2em,topsep=0.3em}
\setlist[enumerate]{itemsep=0.2em,topsep=0.3em}

\newcommand{\F}{\mathbb{F}}
\newcommand{\Z}{\mathbb{Z}}
\newcommand{\Fp}{\F_p}
\newcommand{\Fq}{\F_{p^4}}
\newcommand{\Fo}{\F_{p^8}}
\newcommand{\bits}{\{0,1\}}
\newcommand{\eq}{\mathrm{eq}}
\newcommand{\mle}[1]{\widetilde{#1}}
\newcommand{\FO}{F_{\mathsf{O}}}

\newcommand{\Pro}{\mathcal{P}}
\newcommand{\Ver}{\mathcal{V}}
\newcommand{\Sim}{\mathcal{S}}
\newcommand{\Rel}{\mathcal{R}}
\newcommand{\st}{\mathsf{st}}
\newcommand{\sel}{\mathrm{sel}}
\newcommand{\gc}{\mathsf{gc}}
\newcommand{\sqc}{\mathsf{sc}}
\newcommand{\hd}{\mathsf{head}}

\theoremstyle{plain}
\newtheorem{theorem}{Theorem}[section]
\newtheorem{lemma}[theorem]{Lemma}
\newtheorem{corollary}[theorem]{Corollary}

\newtheorem{assumption}[theorem]{Assumption}
\crefname{assumption}{Assumption}{Assumptions}
\theoremstyle{definition}
\newtheorem{definition}[theorem]{Definition}

\title{zk-Sable: Per-Client Zero-Knowledge Proofs of Batched,\\Bit-Exact LLM Inference with Open Weights}
\author{Tomer Solberg\\[0.3em]
\normalsize MoonMath.ai\\
\normalsize\texttt{research@moonmath.ai}}
\date{}

\begin{document}
\maketitle

\begin{abstract}
\noindent
Sable proves that a committed, integer-quantized transformer produced a given reply from a given prompt, bit for bit, but its proofs are hundreds of MiB, are not zero-knowledge, and reveal every sequence of a batch. zk-Sable turns a Sable proof of a batch into a zero-knowledge proof of about 0.8\,MiB per client, which reveals that client's own statement and hides the other clients' prompts and replies, the trace and the main proof; the model and its weights are public. Two recursive layers in Sable's proof system prove the main verifier, then the first layer's verifier and the batch statement; a third proves the second's verifier in zero knowledge. We prove the final layer statistical zero-knowledge (honest-verifier; non-interactive in the programmable random-oracle model) and knowledge sound in the random-oracle model; as implemented, with ChaCha20 as the prover's randomness, its zero knowledge is computational. Each layer's round-by-round soundness error is at most \(2^{-103.4}\) per hash evaluation with its proofs of work (\(2^{-73.4}\) per round without them). The composition's error is \(2^{-101.4}\) per hash evaluation in an ideal-permutation model of Poseidon2, under two assumptions: the recorded circuits compute their verifiers, which we test, and the Fiat--Shamir transforms of the main proof and the two inner layers keep the per-layer bound with a straight-line extractor. On one NVIDIA RTX PRO 6000 Blackwell GPU, for Qwen2.5-32B, Qwen3-32B and Qwen3-30B-A3B with up to four sequences of 4{,}096 tokens or one of 16{,}384, each ending in a 16-token greedy reply, the main proof takes 99 to 713\,s and the recursion adds a median of 17 to 32\%, after a one-time preparation per model and shape; each client's proof verifies in about 1\,s. On eight such GPUs, under the same assumptions and our argument for forked transcripts, the 45-layer GLM-5.3-Flash is proved at 4K and 16K tokens in 147 to 396\,s, and a warm recursion service adds 186 to 316\,s per batch. The proved integer function loses accuracy: WikiText-2 perplexity is 1.9 to 8.3\% above BF16 (up to 9.9\% on 16{,}384-token windows of PG-19 books) and MMLU 1.4 to 1.6 points lower.
\end{abstract}

\paragraph{Generative AI use statement.}
\emph{Designation (IACR Generative AI Policy): substantial AI contribution.}
This work was developed with substantial assistance from Anthropic's Claude models, including Claude Opus~5.5, used through the Claude Code agent.
The AI wrote most of the recursive verifier, the outer layers and the zero-knowledge final layer, ran and scripted the experiments, drafted the soundness and zero-knowledge proofs, carried out internal reviews of the protocol, the proofs and the code, whose findings were fixed before publication, and drafted most of this text.
The author set the goals, chose between the designs, directed and reviewed the work, checked the proofs and the measurements, and edited the paper.
The author takes full responsibility for the content of this paper, including its claims, proofs, measurements and citations.

\paragraph{Competing interests.}
The author is affiliated with MoonMath.ai and declares no competing interests related to MoonMath.ai.

\newpage

\section{Introduction}
\label{sec:intro}

Sable~\cite{sable} lets an inference server attach evidence to a reply: a proof that the reply \(y\) is the output of a fixed integer function \(\FO\) of the prompt \(x\), under weights fixed by a public commitment \(C_W\), bit for bit.
For the three models evaluated here the proof takes 99 to 713\,s on one GPU (\cref{tab:main}), and its round-by-round soundness error is \(2^{-103.4}\) per hash evaluation, the proofs of work included.
Three properties keep that proof from the clients of an inference service.
It is not zero-knowledge: it opens every committed column at 177 positions and reveals evaluations of the trace, so the verifier of a \(4 \times 4\)K proof sees all four prompts and replies and opened values of all four residual streams, and a server that batches different clients' requests cannot give the proof to any of them.
It is large, 117 to 540\,MiB, a size that suits an auditor who samples replies and is too much to send with every reply.
Its weight commitment is not hiding and is opened at fresh positions in every proof, so enough proofs determine the weights by linear algebra, and the main proof as it stands cannot serve closed weights.

The standard answer is recursive composition~\cite{valiant,bctv14,fractal}: a short proof that the verifier of the long proof accepts, made zero-knowledge in its last step, so that the main proof stays with the server as a private witness.
We build this system for Sable and prove it secure.
Three problems arise.
First, the verifier must become a circuit of Sable's own proof system.
It replays a transcript of about a million challenges, checks hundreds of thousands of Merkle paths and evaluates sumcheck, GKR and statement claims.
We record it once per \emph{pair} (a model and a shape), before serving, as a graph of extension-field operations and hash permutations.
At the four largest dense pairs the record takes 48 to 116 minutes, and each pair's one-time preparation 3 to 51 minutes (\cref{sec:eval-l1}).
Two features of the main proof make this affordable.
Its transcript and Merkle trees use Poseidon2~\cite{poseidon2} over KoalaBear, which costs the main prover 9.5 to 19.2\% over BLAKE3 but makes a hash 506 circuit cells instead of an estimated 5{,}300 for a BLAKE3 compression.
Its verifier computes block-weight sums, which would otherwise grow with the square of the context, in closed form.
Second, the statement must be private past the first layer.
The first layer takes the batch statement as public input; the second checks the first layer's statement claims in its circuit and publishes only a commitment to the model release and policy and one commitment per sequence; each client receives its own final proof, which exposes the first commitment and its own.
Third, the published layer must be provably zero-knowledge.
The final layer uses random padding rows, LogUp with committed fractions, one Libra-masked~\cite{libra} sumcheck over all domains and a hiding commitment opened at a single point; no circuit verifies it, so it hashes with BLAKE3 and its zero knowledge does not rest on Poseidon2.

\paragraph{Contributions.}
(i) A recursive pipeline for bit-exact LLM inference in which every layer uses Sable's sumcheck, LogUp and BaseFold primitives and the circuits are recorded from the verifiers (\cref{sec:main,sec:layer1,sec:outer,sec:zkl}).
(ii) Per-client statements: a batch proof becomes one proof per client that binds only the commitments to the model release and policy and to that client's sequence (\cref{sec:model,sec:outer}).
(iii) A final layer that is honest-verifier statistical zero-knowledge (\cref{thm:hvzk}).
(iv) A soundness analysis in the unique-decoding regime, with a per-tuple argument for LogUp with more than \(p\) lookups.
Each layer's round-by-round soundness error is at most \(2^{-103.4}\) per hash evaluation with its proofs of work (\(2^{-73.4}\) per round without them).
The final layer is knowledge sound with error \(2^{-103.8}\) per hash evaluation in the random-oracle model (\cref{thm:zkl-ks}).
The composition is knowledge sound for each client's sequence with error \(2^{-101.4}\) per hash evaluation (\cref{thm:composed}) in the ideal-permutation model for Poseidon2, assuming that the recorded circuits compute their verifiers and the Fiat--Shamir heuristic for the hash that a circuit evaluates.
(v) An evaluation of Qwen2.5-32B, Qwen3-32B and Qwen3-30B-A3B at \(1\), \(2\) and \(4 \times 4\)K and \(1 \times 16\)K tokens on one GPU, with the integer function's accuracy loss against BF16 and FP8, and of the 45-layer GLM-5.3-Flash on eight GPUs (\cref{sec:eval,sec:glm}).

\paragraph{Scope.}
The system is for open-weight models: a client's proof hides the other clients' prompts and replies, the trace and the main proof, while the model, its weights and the policy are public.
A batch holds sequences of equal lengths, per-client proofs cover greedy decoding, our measurements use 16-token replies, and the keys are specific to the model, the shape and its split into prompt and reply, the client index and the code version.
Proving costs 134 to 708 times FP8 serving on the same GPU (\cref{sec:discussion}).
The final layer's zero knowledge is statistical for uniform randomness and computational as implemented, since the prover's randomness comes from ChaCha20 (\cref{sec:zk}).
Where a client is alone in its batch, holds the weights and a GPU, or trusts a GPU vendor's attested hardware, simpler designs serve it (\cref{sec:discussion}).

\section{Background}
\label{sec:background}

We use the notation of the Sable paper~\cite{sable}; \cref{tab:notation} lists the symbols of this paper.

\paragraph{Fields, multilinear extensions and sumcheck.}
\(p = 2^{31} - 2^{24} + 1\) is the KoalaBear prime, \(\Fq = \Fp[Y]/(Y^4 - 3)\) and \(\Fo = \Fp[Y]/(Y^8 - 3)\), with \(|\Fq| \approx 2^{124}\) and \(|\Fo| \approx 2^{248}\).
Witness values lie in \(\Fp\), interactive-proof challenges in \(\Fq\) and commitment challenges in \(\Fo\).
An index \(i \in [2^{n_f}]\) is identified with its little-endian bit vector, and the multilinear extension of \(f : \bits^{n_f} \to \F\) is \(\mle f(r) = \sum_{\mathbf{x}} \eq(r, \mathbf{x}) f(\mathbf{x})\) with \(\eq(r, \mathbf{x}) = \prod_j (r_j \mathbf{x}_j + (1 - r_j)(1 - \mathbf{x}_j))\); a \emph{claim} \((r, v)\) on \(f\) asserts \(\mle f(r) = v\).
The sumcheck protocol~\cite{lfkn} reduces \(\sum_{\mathbf{x} \in \bits^{n_H}} H(\mathbf{x}) = v_0\), for \(H\) of degree at most \(\deg_H\) in each variable, to one evaluation \(H(r)\); a false sum survives a round with probability at most \(\deg_H / |\F|\).
A \emph{zerocheck} proves that an expression \(C\) in committed columns vanishes on \(\bits^{n_d}\) by the sumcheck of \(\sum_{\mathbf{x}} \eq(\tau, \mathbf{x}) C(\mathbf{x}) = 0\) at a random \(\tau\).

\paragraph{LogUp, tuples and domains.}
LogUp~\cite{logup} proves that a signed multiset of terms balances, for instance that looked-up values lie in a table or that every read of a memory returns the value written, through the identity \(\sum_i \nu_i / (Z - u_i) = 0\) at a random \(Z\), with numerators \(\nu_i\) (\(+1\) per read, minus a multiplicity per write).
A tuple \((u_0, \ldots, u_{N_\beta})\) is compressed to \(u_0 + \beta_1 u_1 + \cdots + \beta_{N_\beta} u_{N_\beta}\) with independent random \(\beta_i\).

\begin{lemma}[Tuple compression~{\cite[Lem.~8.1]{sable}}]
\label{lem:tuple}
Let \(\{(\nu_i, u_i)\}\) be terms with \(\nu_i \in \Fq\) and tuples \(u_i \in \Fp^{N_\beta+1}\), and let \(D\) be the number of distinct tuples among them.
If the rational function \(\sum_i \nu_i / \phi_{u_i}\), \(\phi_u = Z - u_0 - \sum_j \beta_j u_j\), is not identically zero in \(\Fq(Z, \beta)\), then for uniform \((Z, \beta)\) it vanishes, with all denominators nonzero, with probability at most \((D - 1)/|\Fq|\), and some denominator vanishes with probability at most \(D/|\Fq|\).
\end{lemma}

The function is identically zero exactly when the numerators of every distinct tuple sum to zero in \(\Fq\), which for integer numerators implies equality over \(\Z\) only when each tuple's terms have absolute sum below \(p\); Sable splits the lookups into chunks of fewer than \(p\), and the recursive layers use a per-tuple bound instead (\cref{lem:logup-tuple}).
A \emph{domain} \(d\) is a set of committed columns of \(2^{n_d}\) rows with polynomial constraints, each required to vanish on every row, and lookups whose tuples and numerators are polynomials in the row's columns.
Constraints are \emph{row-local}; anything that relates different rows goes through a lookup. Sable proves a domain's constraints and the leaf layer of its LogUp-GKR trees in one sumcheck, and the trees' roots across domains must balance.

\paragraph{The commitment.}
\label{sec:bg-pcs}
Sable's multilinear commitment (GPCS) encodes each column with a Reed--Solomon code of rate \(\varrho = 1/2\) over a multiplicative subgroup of \(\Fp^\times\), commits Merkle trees whose leaves hold four adjacent codeword symbols of every column, and proves a batch of claims with one BaseFold~\cite{basefold} opening over \(\Fo\).
Codeword positions are in bit-reversed order, so a leaf holds \(f(\omega), f(-\omega), f(\iota\omega), f(-\iota\omega)\), where \(\iota\) is a primitive fourth root of unity.
With \(f(Y) = f_0(Y^2) + Y f_1(Y^2)\), where \(f_0\) and \(f_1\) carry the even- and odd-indexed halves of the message, folding with challenge \(\psi\) maps the pair \(f(\pm\omega)\) to the value at \(\omega^2\) of the codeword of \((1 - \psi) f_0 + \psi f_1\), since
\[
\tfrac{f(\omega) + f(-\omega)}{2} = f_0(\omega^2), \qquad \tfrac{f(\omega) - f(-\omega)}{2\omega} = f_1(\omega^2).
\]
An opened pair thus reveals evaluations of the two halves separately, which the final layer masks (\cref{sec:zkl-pcs}).
The main proof uses 177 queries after a 30-bit proof of work, analyzed in the unique-decoding regime (\cref{lem:pcs-ud}): a word that is not close to the code passes a query with probability at most \((1 + \varrho)/2 = 3/4\), and \((3/4)^{177} = 2^{-73.46}\).

\paragraph{Fiat--Shamir, round-by-round soundness, recursion and Poseidon2.}
Every proof in this paper is the Fiat--Shamir transform~\cite{fiatshamir} of a public-coin interactive oracle proof~\cite{bcs16}; if the interactive proof has round-by-round soundness error \(\epsilon_{\mathrm{rbr}}\)~\cite{rbr}, the argument with a random-oracle hash has soundness error at most \(Q\epsilon_{\mathrm{rbr}}\) against provers making \(Q\) queries, up to hash collisions.
An \(N_{\mathrm{pow}}\)-bit proof of work before a challenge multiplies the cost of each attempt at it by \(2^{N_{\mathrm{pow}}}\)~\cite{bgkttz23}; we report bits, \(\log_2(1/\epsilon_{\mathrm{rbr}})\), per hash evaluation with the proofs of work.
In recursive composition~\cite{valiant,bctv14} the prover of layer \(k + 1\) evaluates layer \(k\)'s hash inside a circuit, where it is no longer an oracle, so each recursive step rests on the Fiat--Shamir heuristic (\cref{ass:fs}).
Poseidon2~\cite{poseidon2} is a permutation of \(\Fp^{16}\); we use Plonky3's full-round instance for KoalaBear~\cite{plonky3} (cubing S-box, 8 external and 20 internal rounds).
Merkle leaves are hashed by a sponge of rate 8 that overwrites the rate, nodes are compressed by taking the first eight outputs of the permutation of the two children, and the transcript is a duplex sponge of rate 8 in overwrite mode, whose security reduces to that of the sponge~\cite{bdpv11}; a Poseidon2 digest has 8 elements, 248 bits.

\begin{definition}[Honest-verifier zero knowledge]
\label{def:hvzk}
A public-coin interactive proof \((\Pro, \Ver)\) for a relation \(\Rel\) is \emph{honest-verifier statistical zero-knowledge} with error \(\epsilon_{\mathrm{zk}}\) if there is an efficient simulator \(\Sim\) such that for every \((X, w) \in \Rel\) the statistical distance between \(\Sim(X)\) and the view of \(\Ver\) (its coins and the prover's messages) in an interaction with \(\Pro(X, w)\) is at most \(\epsilon_{\mathrm{zk}}\).
In the random-oracle model, the simulator also answers the oracle queries.
\end{definition}
If the first prover message has high min-entropy, the Fiat--Shamir transform of such a protocol is non-interactive zero-knowledge in the programmable random-oracle model~\cite{fkmv12}.

\begin{table}[tp]
\centering\footnotesize
\setlength{\tabcolsep}{3pt}
\begin{tabular}{@{}>{\raggedright}p{0.15\linewidth}>{\raggedright}p{0.33\linewidth}>{\raggedright}p{0.15\linewidth}>{\raggedright\arraybackslash}p{0.33\linewidth}@{}}
\toprule
Symbol & Meaning & Symbol & Meaning \\
\midrule
\(p\), \(\Fp\), \(\Fq\), \(\Fo\) & KoalaBear prime, base field, extensions &
\(Q\) & hash evaluations of a prover \\
\multicolumn{4}{@{}p{0.98\linewidth}@{}}{\raggedright Statements: \(\st\), batch statement; \(C_W\), weight commitment; \(h_{\mathrm{circ}}\), digest of \(\FO\)'s configuration and constants; \(B\), \(S\), \(P\), \(N_{\mathrm{gen}}\), batch size, positions, prompt and reply tokens per sequence; \(x_b\), \(y_b\), prompt, reply; \(N_{\mathrm{voc}}\), vocabulary size; \(\hd\), \(\gc\), \(\sqc\), head, its commitment, sequence commitment; \(q\), \(X_q\), client index, client statement; \(k\), layer index.} \\
\(N_Q\), \(N_{\mathrm{cw}}\) & queries of an opening; codeword length &
\(\varrho\), \(\delta\), \(\eta\) & code rate; radius \((1 - \varrho)/2\); query bias \\
\(u\), \(\mathit{mult}\), \(D\) & tuple; multiplicity; distinct tuples &
\(\nu_l\), \(\phi_l\), \(Z\), \(\beta_i\) & LogUp numerator, denominator, challenges \\
\(N_{\mathrm{byte}}\), \(N_{\mathrm{blk}}\), \(o_s\) & hashed bytes; blocks; slot offset &
\(\mathbf{x}\), \(Y\) & Boolean-cube point or cube variable; indeterminate \\
\(N_{\mathrm{call}}\), \(N_{\mathrm{sort}}\), \(\chi_1, \chi_2\) & layer 2's sorts: number, length, challenges &
\(\Ver_1'\) & layer 1's verifier with deferred checks \\
\(N_V\), \(n_d\), \(n_s\) & variables of final cube, domain, slot &
\(N_K\), \(N_{\mathrm{dom}}\) & column-index bits; number of domains \\
\(C_{d,i}\), \(\mathcal{G}\), \(R_{d,\mathcal{G}}\) & constraints; lookup group, its relation &
\(\mathit{fr}_{d,\mathcal{G}}\), \(\mathit{fsum}\) & fraction columns; their sum \\
\(\gamma, \gamma', \lambda, \tau\), \(\Gamma\) & final sumcheck's challenges; combination &
\(g, g_j, \deg_g, G\), \(\lambda_g\) & Libra mask, parts, degree, sum; weight \\
\(H_d\), \(\mathit{rp}_j\), \(r\) & summand of domain \(d\); round polynomials; sumcheck point &
\(\mathcal{D}_h\), \(\mathcal{N}_h\), \(U_{\mathrm{vec},h}\) & data column, random half, committed column \\
\(\Psi\), \(z, \mu, \zeta\) & common-point randomizer; challenges &
\(\vartheta\), \(\varpi\), \(n_{\mathrm{Lib}}\), \(\mathcal{B}\) & Libra opening: challenge, weights, variables, mask \\
\(\Pi\), \(N_\Pi\) & padding rows; their free variables &
\(\mathcal{K}\), \(\Theta\), \(\mathbf{v}\) & data difference; its extension; private claims \\
\(Q_{\mathrm{zk}}\), \(J\), \(N_{\mathrm{ch}}\) & distinguisher queries; colluders; challenges &
\(\epsilon_{\mathrm{rbr}}\), \(N_{\mathrm{pow}}\), \(N_{\mathrm{pos}}\) & round-by-round error; proof-of-work and query-position bits \\
\multicolumn{4}{@{}p{0.98\linewidth}@{}}{\raggedright GPCS analysis (\cref{app:pcs}): \(\Omega_\ell\), \(\mathcal{C}_\ell\), \(\iota\), domain and code at folding level \(\ell\), a primitive 4th root of unity; \(\Delta_{\mathrm{pt}}, \Delta_{\mathrm{pr}}, \Delta_{\mathrm{lf}}\), \(\Delta_L\), point, pair and leaf distances, distance of a class entering at level \(L\); \(N_G\), \(c\), \(L_c\), \(L_{\mathrm{f}}\), variables of an opening, class of columns of \(2^c\) entries, its entry level, final level; \(\mathcal{U}\), stacked tuple of committed columns at level 0; \(t\), \(\alpha_{t,i}\), \(\varsigma_t\), \(\kappa_t\), a unit's class, column coefficients, reduction point, weight; \(I\), \(\ell_i\), \(a_i\), \(\psi_\ell\), folding segments, start levels, folds, folding challenges; \(m\), \(n_z\), coefficients and variables of one batching challenge; \(N_{\mathrm{err}}\), \(N_{\min}\), disagreeing columns at distance \(\delta\), minimum distance; \(\mathrm{rep}_{L \to \ell}\), replication; \(\Phi^{(i)}\), \(f^{(i)}\), \(K_c\), \(M_{\mathrm{f}}\), virtual oracle, fold oracle, combined word of class \(c\), final message.} \\
\bottomrule
\end{tabular}
\caption{Notation (a subscripted \(n\) counts variables; \(r_{<n_d}\) is the first \(n_d\) coordinates of \(r\)).}
\label{tab:notation}
\end{table}

\section{Statements, Clients and the Threat Model}
\label{sec:model}

\paragraph{The batch statement.}
Sable proves a batch statement~\cite[Def.~3.4]{sable} \(\st = (C_W, \mathsf{policy},\allowbreak (x_b, y_b)_{b < B},\allowbreak n_c)\) of \(B\) prompts \(x_b\) of \(P\) tokens each, their replies \(y_b\) of \(N_{\mathrm{gen}}\) tokens each, a public policy and a batch nonce \(n_c\).
The policy holds the temperature, the maximum output length, the stop tokens, tokenizer and template identifiers, and a 32-byte digest that the server may set to name a prefix it adds to every prompt, such as a system prompt; the proof does not relate this digest to the tokens, and it is zero in our proofs.
Its relation \(\Rel_{\mathrm{main}}\) holds when every \(y_b\) is the autoregressive output of \(\FO\) from \(x_b\) under the weights committed by \(C_W\) and the policy, including the stopping rule: a reply ends at its first stop token or at the maximum output length.
The model's configuration and every constant of \(\FO\) outside the weights enter through a digest \(h_{\mathrm{circ}}\) published with the model release.
A \emph{shape} \((B, S)\) fixes the batch size and the \(S = P + N_{\mathrm{gen}} - 1\) proved positions per sequence; our keys also fix the split of \(S\) into \(P\) and \(N_{\mathrm{gen}}\).
For the Poseidon2 transcript the statement is encoded as the element string
\(\hd \,\|\, \sqc(x_0, y_0) \,\|\, \cdots\) \(\|\, \sqc(x_{B-1}, y_{B-1}) \,\|\, n_c \,\|\, \mathsf{salt}\).
The \emph{head} \(\hd\), common to all clients, is a fixed tag followed by the policy, \(C_W\), \(h_{\mathrm{circ}}\) and the number \(BS\) of token positions.
The \emph{sequence commitment} \(\sqc(x, y)\) is eight elements squeezed from a fresh Poseidon2 duplex sponge after absorbing a domain tag and the sequence's tokens; the \emph{head commitment} \(\gc(\hd)\) is the same hash, with another tag, of the head's elements.
The 32-byte salt, absorbed only by the main transcript, is zero in our proofs and does not enter \(\sqc\).

\paragraph{Per-client statements.}
A client \(q\) knows its own prompt and reply, the model release and the policy, hence \(\hd\) and \(\sqc(x_q, y_q)\), but not the other sequences.

\begin{definition}[Per-client relation]
\label{def:client}
For a client index \(q\), the \emph{client statement} is the pair of commitments \(X_q = (\gc(\hd), \sqc(x_q, y_q))\), 16 field elements.
The relation \(\Rel_q\) holds for \((X_q, w)\) when \(w = (\st, \pi)\) is a batch statement whose head commits to \(\gc(\hd)\), whose \(q\)-th sequence commits to \(\sqc(x_q, y_q)\) and whose tokens are all below the vocabulary size \(N_{\mathrm{voc}}\), and \(\pi\) is a main proof that passes the Sable verifier's proof checks for \(\st\).
The policy's checks of a sequence, which concern the statement alone, are left to client \(q\) for its own sequence.
\end{definition}

\(\FO\) couples no two sequences of a batch: attention is causal within a sequence, every quantization exponent is a constant of the model or is computed from the row it scales, and the router of Qwen3-30B-A3B selects each token's experts from that token's hidden state, with no capacity limit.
An argument of knowledge for \(\Rel_q\), with the client's policy checks, therefore shows that the client's reply is the greedy output of \(\FO\) on its prompt under the committed weights (\cref{lem:batch,thm:composed}), and a zero-knowledge argument for \(\Rel_q\) reveals nothing about the other sequences, the trace or the main proof beyond \(X_q\) (\cref{thm:hvzk}).
The sampling seed of \(\Rel_{\mathrm{main}}\) depends on all \(B\) prompts, which a client cannot recompute, so per-client proofs cover greedy decoding, which the head's policy fixes and layer 1's record enforces.

\paragraph{Soundness threat model.}
The adversary is the server, which runs every prover and may deviate arbitrarily.
A client trusts three inputs: the registry entry of the model release (\(C_W\) and \(h_{\mathrm{circ}}\), which anyone recomputes from an open checkpoint), its own tokenization, and the digest of the final layer's verification key, one per model, shape, client index and code version, published with the release; the digest fixes every part of the key (\cref{sec:zkl-pcs}).
Layer 2's circuit asserts the head's \(C_W\) and \(h_{\mathrm{circ}}\) against constants of the key, so a key made for one model accepts no head that names another.
The keys are recorded once per shape, before serving, from a main proof of public data, and the records are deterministic: anyone with the model, the code and one main proof of the shape can remake the keys and compare the digest, at the one-time cost of \cref{sec:eval-l1}; a remade key that differs shows up as a different digest.
No registry of key digests exists yet (\cref{sec:discussion}), so today a client trusts the digests published with the release or remakes the keys.
The client verifier takes the key as a data file, checks it against the digest, runs no code from the server, and accepts when the final proof verifies against the \(X_q\) it computes itself.
The batch nonce \(n_c\) is not part of \(X_q\), so a client's proof does not show freshness against the client's own request; binding a client nonce is a format change, listed in the limitations with the blinding of \(\sqc\) (\cref{sec:discussion}).

\paragraph{Zero-knowledge threat model.}
The adversary is a client, or anyone who obtains a client's proof, and wants to learn about the other sequences of the batch, the trace, or the main or intermediate proofs.
Public are the model, its weights, the policy, the shape, the client's index \(q\) and the verification keys; the final proof reveals nothing beyond \(X_q\) and these.
A client thus learns the batch size and, since the sequences of a batch have equal lengths, the prompt and reply lengths of every other client in its batch.
Proving time is not hidden and can depend on the data, for instance on the routing of a mixture of experts.
\(X_q\) is not hiding: anyone who holds the proof can test a guess of \((x_q, y_q)\) against \(\sqc(x_q, y_q)\) (\cref{sec:discussion}).
The server learns everything.

\section{The Main Proof}
\label{sec:main}

The main proof proves \(\Rel_{\mathrm{main}}\) with Sable's constraint system, domains, lookups and commitment, changed in two ways that make its verifier cheap to prove in a circuit.

\paragraph{Poseidon2 transcript and Merkle trees.}
\label{sec:main-p2}
A BLAKE3 compression would cost about \(5{,}300\) cells of layer 1's circuit, an estimate from the layout of its rows (64 rows of byte, carry and nibble columns with XOR lookups), and a Poseidon2 permutation \(506\) (\cref{sec:layer1}), so the transcript is a Poseidon2 duplex sponge of rate 8.
A message of \(N_{\mathrm{byte}} < 2^{29}\) bytes is absorbed in one of two ways.
If \(N_{\mathrm{byte}} \equiv 0 \pmod 4\) and every 32-bit word is below \(p\), it is absorbed as the header \(2N_{\mathrm{byte}}\) and its words; otherwise it is absorbed as the header \(2N_{\mathrm{byte}} + 1\) and its 16-bit halves.
A field-element message is absorbed as its length and its elements.
Since the protocol fixes each message's type, the absorbed strings are prefix-free.
The transcript first absorbs a \emph{label}, a protocol prefix that names the version and so fixes the soundness parameters (rate \(1/2\), 177 queries, proofs of work of 30 bits before the queries and 11 bits before the LogUp challenges), and then the statement.
A challenge in \(\Fp\), \(\Fq\) or \(\Fo\) is one, four or eight squeezed elements; a query position of \(N_{\mathrm{pos}} \le 22\) bits is the \(N_{\mathrm{pos}}\) low bits of one squeezed element (at distance \(\eta < p^{-1}\) from uniform); an \(N_{\mathrm{pow}}\)-bit proof of work requires the low bits of \(\lceil N_{\mathrm{pow}}/24 \rceil\) elements squeezed after an 8-byte nonce, \(N_{\mathrm{pow}}\) in all, to vanish.
A Merkle leaf holds four symbols per column, hashed by the sponge in chunks of 64 columns whose digests are chained by compression; nodes compress their two children, a mixed-height tree~\cite[Sec.~7]{sable} injects a smaller class's leaf digest at its level, and a cap is the \(2^7\) nodes at depth 7.
The compression is not collision resistant against inverse queries, but the trees are binding and extractable in the ideal-permutation model (\cref{lem:tree}).

\paragraph{Logarithmic block-weight sums.}
In the LogUp-GKR layers above the per-block roots, and in domains that merge their blocks, the verifier checks \(\mathit{red} = \big(\sum_{\mathbf{x} < N_{\mathrm{blk}}} \eq(r^{\mathrm{blk}}, \mathbf{x})\, \eq(r'^{\mathrm{blk}}, \mathbf{x})\big) \cdot \mathit{fin}\), where \(N_{\mathrm{blk}}\), for attention the number of causal tiles (\(528\) per attention head at \(4\)K tokens, \(8{,}256\) at \(16\)K), grows with the square of the context.
The verifier evaluates these sums, and the padded-root correction \(1 - \sum_{\mathbf{x} < N_{\mathrm{blk}}} \eq(r^{\mathrm{blk}}, \mathbf{x})\), with \(O(\log N_{\mathrm{blk}})\) field operations by a closed form (\cref{lem:prefix} in \cref{app:prefix}), obtaining the values of the direct computation, so the prover is unaffected.

\section{Layer 1: The Main Verifier as a Circuit}
\label{sec:layer1}

Layer 1 proves that the main verifier accepts a main proof \(\pi_0\), its private witness, for a batch statement \(\st\), its public input.

\paragraph{Recording the verifier.}
\label{sec:l1-record}
The circuit is recorded once per pair (model and shape) by running the reference verifier with instrumented primitives.
Every Poseidon2 permutation is recorded as 16 input identifiers (a constant, a statement element, a proof-message element or an earlier output), and a path node orders its digest and sibling by a recorded query bit.
Arithmetic in \(\Fq\) and \(\Fo\) uses traced values, so every operation becomes a node of a directed acyclic graph and every equality test an assertion between two nodes; values enter as \emph{sources} (proof-message elements, challenges, query bits, bits of the statement's token arrays).
The recorder stops on a check that would bind nothing: an assertion between two constants, an assertion whose two operands resolve to one and the same node other than a constant or a challenge, and an extension value without a node.
It also stops on any random-looking constant, and it links base-field values without provenance to no node.
A record's \emph{structure fingerprint} is a hash of its graph and pins.
The verifier's control flow depends only on the model, the shape and the protocol, so records made from main proofs of different statements of a shape are expected to give the same graph.
We tested this with a WikiText-2 and a random-token main proof per pair: the circuit recorded from the WikiText-2 proof verifies the random-token proof at every pair, the two records have the same structure fingerprint wherever both were made, and at the three pairs where keys were recorded from both, one per model, the keys are identical (\cref{sec:eval}).
The graph's identifiers, operation types and multiplicities are the layer's fixed columns, and their caps form layer 1's verification key.
Three byte strings that the verifier checks outside the traced arithmetic are \emph{pinned} to the recorded values by constraints on public columns: the caps of the weight commitment (compared with \(C_W\)), the caps of the fixed tables, and the LogUp chunk assignment, which the honest prover derives from the shape alone.
A coverage check, necessary for faithfulness (\cref{ass:faithful}) but not sufficient, verifies that every message element is read by some check other than the transcript sponge (apart from caps, nonces and pinned messages).

\paragraph{Circuit domains.}
LogUp memories of tuples \((\mathsf{tag}, \mathit{id}, \mathit{value})\) join the domains: a value's producer writes it once with its read count as multiplicity, each consumer reads it with numerator one, and the identifiers are fixed columns, so the wiring is part of the key.
A Poseidon2 permutation takes one row in each of six domains, 506 cells: 410 cells constrained by one constraint of degree at most 3 each, and 96 inputs; a path node reads its digest with numerator \(1 - \mathit{bit}\) and its sibling with numerator \(\mathit{bit}\) for its query bit.
A decomposition row writes a squeezed element as \(\mathit{sq} = \sum_{j < 24} \mathit{bit}_j 2^j + 2^{24} \mathit{top}\) with Boolean \(\mathit{bit}_j\) and \(\mathit{top} \in [0, 126]\) (lookups of \(\mathit{top}\) and \(\mathit{top} + 1\) in a 7-bit table), so the right side is below \(p\) and the split is unique (\(p - 1\) has none: a completeness error of about \(2^{-21.9}\) over the 531 query positions of the main proof and layers 1 and 2, and the prover skips proof-of-work nonces that squeeze it); query and proof-of-work rows use these bits, and a root row checks the recomputed digest against the selected cap entry.
Algebra rows compute linear combinations with public coefficients, products in \(\Fq\) and \(\Fo\), and inverses with \(0^{-1} = 0\) (\(\mathit{out}(\mathit{in} \cdot \mathit{out} - 1) = \mathit{in}(\mathit{in} \cdot \mathit{out} - 1) = 0\)), and assertion rows read both nodes into the same columns.
Three kinds of public columns depend on the statement (the transcript's first message, the statement bits that sources read, and block sums over token arrays for the output checks' vocabulary indicators); layer 1's verifier evaluates them from the statement, layer 2 in its circuit (\cref{sec:outer-stmt}).

\paragraph{Proving layer 1.}
\label{sec:l1-prove}
Layer 1 is proved like a main proof, with one LogUp identity over all domains, a 14-bit proof of work before its challenges, and one BaseFold opening at rate \(1/2\) with 177 queries after a 30-bit proof of work.
Its witness is built by evaluating (i) the permutation list on the proof's messages, which yields challenges, query positions and digests (12 host threads), and (ii) the graph's nodes from the sources (GPU, one kernel launch per dependency level); each domain column is a gather from the node values, regenerated whenever the prover reads it.
What depends only on the structure (fixed columns, key, domain skeleton, index arrays of (i) and (ii)) is computed once per pair, the \emph{preparation}.

\section{Outer Layers and Private Statements}
\label{sec:outer}

\begin{figure}[t]
\centering
\begin{tikzpicture}[font=\scriptsize, node distance=0.3cm,
  box/.style={draw, rounded corners=2pt, align=center, text width=3.7cm, minimum height=0.8cm, inner sep=2pt},
  arr/.style={-{Stealth[length=1.6mm]}}]
\node[box] (m) {main proof \(\pi_0\)\\ 117--540\,MiB\\ statement \(\st\)};
\node[box, right=of m] (l1) {layer 1: verifies \(\pi_0\)\\ 7--32\,MiB\\ public: \(\st\)};
\node[box, right=of l1] (l2) {layer 2: verifies \(\pi_1\), checks \(\st\)\\ 1.4--2.0\,MiB\\ public: \(\gc(\hd)\), all \(\sqc\)};
\node[box, right=of l2] (l3) {final layer (ZK), per client\\ 0.80--0.84\,MiB\\ public: \(X_q\)};
\draw[arr] (m) -- (l1); \draw[arr] (l1) -- (l2); \draw[arr] (l2) -- (l3);
\begin{scope}[on background layer]
\node[fill=black!6, rounded corners, fit=(m)(l1)(l2), inner sep=2pt, label={[font=\footnotesize, inner sep=1pt]above:private to the server}] {};
\end{scope}
\end{tikzpicture}
\caption{The layers.  Only the final layer's proofs leave the server; each binds the head commitment \(\gc(\hd)\) and one sequence commitment \(\sqc(x_q, y_q)\).}
\label{fig:layers}
\end{figure}
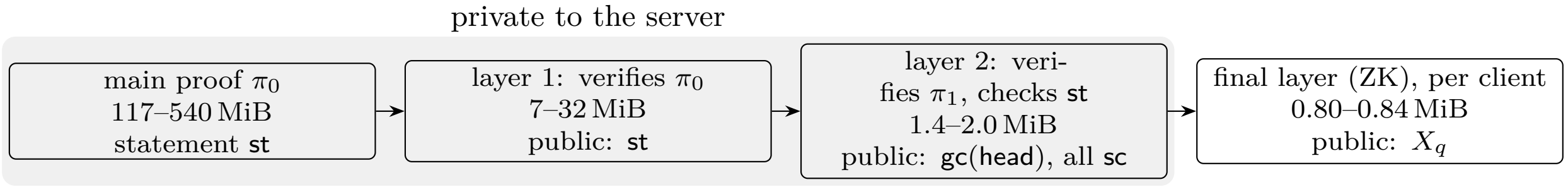

Layer \(k + 1\) proves that the verifier of layer \(k\) accepts, with a circuit recorded as in \cref{sec:l1-record}, prepared once per pair (for the final layer, also per client index) and built per proof as in \cref{sec:l1-prove} (\cref{fig:layers}).
Layer \(k\)'s verifier compares the caps of its fixed columns with its key outside the traced arithmetic, and free caps would let a prover substitute a circuit that accepts every statement; the record therefore pins each word \(v\) of the verified caps by \(\mathit{pin} \cdot (v - \mathit{pinv}) = 0\) with public columns \(\mathit{pin}\) and \(\mathit{pinv}\), so the verified key is a constant of layer \(k + 1\)'s circuit, and by induction the final key fixes every earlier key and, through layer 1, the main protocol and the weight commitment.
A layer proof begins with its public input \(X_k\), \(\Fq\) values absorbed before any challenge; each value that layer \(k + 1\) publishes is asserted equal to a public-input source, so its statement columns hold \(X_{k+1}\) at fixed rows, evaluated in layer \(k + 2\)'s circuit (the final layer's when \(k + 1 = 2\)) as \(\sum_i X_{k+1, i}\, \eq(r, \mathit{row}_i)\).
Layer 2 has 0.63 to 2.64 billion cells and the final layer 0.13 to 0.16 billion, so another layer would gain little.

\paragraph{Layer 2: the statement in the circuit.}
\label{sec:outer-stmt}
Layer 1's public input is the statement (the main transcript's label, the encoded statement of \cref{sec:model} and the token arrays).
Its transcript absorbs it and draws two \(\Fq\) challenges, the \emph{statement challenges}.
The prover then sends the sorted order of each token array, two more challenges \((\chi_1, \chi_2)\) are drawn, and unabsorbed hints follow.
Layer 2 runs layer 1's verifier with the statement as a private witness and replaces every check on a statement column by checks in its circuit; the label's elements are a sparse extension over their rows.
The statement bits are recomposed from Boolean decompositions of the tokens, and each token \(\mathit{tok}\) and \(N_{\mathrm{voc}} - 1 - \mathit{tok}\) are decomposed into the same number of bits, at most 18, so their sum, below \(p\), equals \(N_{\mathrm{voc}} - 1\) over the integers.
The block sums of a token array are accumulated in its sorted order, with a permutation argument between the tuples \((i, \mathit{block}_i, \mathit{operand}_i)\) of the array and of its sorted copy, comparing \(\prod_i (\chi_1 - (i + \chi_2\, \mathit{block}_i + \chi_2^2\, \mathit{operand}_i))\) over \(N_{\mathrm{sort}} \le 2^{14}\) factors each, and range checks that the sorted blocks are non-decreasing and that ties keep their order.
If the multisets differ, the products agree with probability at most \(2 N_{\mathrm{sort}} / |\Fq|\), which \cref{sec:security} charges, for the \(N_{\mathrm{call}} = 5\) block-sum calls of a greedy proof, to layer 1's verifier with these deferred checks, \(\Ver_1'\).
Every range relation holds over the integers, its operands' bounds summing to less than \(p\).
The statement challenges bind the statement before any other challenge of layer 1 depends on it, so these are checks of the statement that layer 1 proved; the unabsorbed hints enter only through Boolean decompositions of values that the circuit computes, or through \(1 - \mathit{step} \cdot \mathit{step}^{-1}\) for a value \(\mathit{step}\) that the circuit computes, constrained to vanish when \(\mathit{step} \ne 0\).
Layer 2 also asserts that the zero padding of layer 1's public input is zero and that the label's \(C_W\) and \(h_{\mathrm{circ}}\) equal constants of its key.
It computes \(\gc(\hd)\) and each \(\sqc(x_b, y_b)\) with recorded Poseidon2 sponges, checks each \(\sqc(x_b, y_b)\) against the label, and publishes only \(X_2 = (\gc(\hd), \sqc(x_0, y_0), \ldots, \sqc(x_{B-1}, y_{B-1}))\).

\section{The Zero-Knowledge Final Layer}
\label{sec:zkl}

For client \(q\), the final layer proves the circuit recorded from layer 2's verifier and publishes only \(X_q = (\gc(\hd), \sqc(x_q, y_q))\) (\cref{def:client}); the client checks its own sequence against the policy (vocabulary, stopping rule, generated tokens fed back) and verifies the proof against the \(X_q\) it computes.
The final layer departs from the outer layers wherever they reveal witness data (uncommitted GKR layers, per-domain sums, final sumcheck evaluations, opened codeword symbols); with at most \(2^{20}\) rows per column, it uses the simplest design whose zero-knowledge proof we could write in full.

\paragraph{Padding rows.}
\label{sec:zkl-pad}
Every domain gets padding rows of uniformly random witness values, which a public selector \(\sel\), zero exactly on padding rows, removes from every constraint and lookup; the padding decision is part of the key.
A domain of at least eight variables pads its last 64 rows if the setup shows, by propagating constraints that force witness columns to zero, that every lookup numerator vanishes there for every satisfying assignment and its statement columns vanish there for every statement; otherwise it is extended from \(n'_d\) to \(n_d = \max(n'_d, 6) + 1\) variables and pads every row from \(2^{n'_d}\) on.
The six free padding variables make the \(\Fq\)-valued claims on base-field columns uniform (\cref{lem:uniform,lem:span}).

\begin{lemma}[Padding preserves the circuit]
\label{lem:padding}
Let \(d^{\sel}\) be domain \(d\) with its constraints and lookups gated by \(\sel\).
If an assignment satisfies \(d^{\sel}\), then replacing its padding rows by honest values yields an assignment that satisfies \(d\) with the same lookup terms.
\end{lemma}

\begin{proof}
For an extended domain, the rows of \(d\) are the non-padding rows of \(d^{\sel}\); for 64 padding rows, constraints are row-local, the statement columns are zero there and the fixed columns are those of \(d\), so honest values satisfy \(d\)'s constraints on those rows, and their lookup numerators vanish, as the setup checked.
\end{proof}

\paragraph{Committed LogUp and one masked sumcheck.}
\label{sec:zkl-logup}
\label{sec:zkl-sumcheck}
The lookups of a domain are grouped eight to a group, and after \(Z\) and \(\beta\) the prover commits, for each group \(\mathcal{G}\), the \(\Fq\)-valued column \(\mathit{fr}_{\mathcal{G}} = \sum_{l \in \mathcal{G}} \nu_l / \phi_l\), \(\phi_l = Z - \mathsf{tag}_l - \sum_i \beta_i u_{l,i}\), as four base columns with uniform padding entries.
The relation \(R_{\mathcal{G}} = \mathit{fr}_{\mathcal{G}} \prod_{l \in \mathcal{G}} \phi_l - \sum_{l \in \mathcal{G}} \nu_l \prod_{l' \in \mathcal{G} \setminus \{l\}} \phi_{l'} = 0\) joins the domain's constraints, gated by \(\sel\), and the LogUp identity becomes \(\sum_d \sum_{\mathbf{x}} \sel(\mathbf{x}) \sum_{\mathcal{G}} \mathit{fr}_{\mathcal{G}}(\mathbf{x}) = 0\) over all domains at once, with no uncommitted intermediate fraction.

Let \(N_V\) be the largest number of variables of a domain.
Domain \(d\) uses the first \(n_d\) variables of the global cube, and the prover proves
\begin{equation}
\label{eq:global}
\begin{aligned}
&\textstyle\sum_{\mathbf{x} \in \bits^{N_V}} \big( \sum_d 2^{n_d - N_V} H_d(\mathbf{x}_{< n_d}) + \lambda_g\, g(\mathbf{x}) \big) = \lambda_g\, G, \\
&\textstyle H_d = \eq(\tau_{< n_d}, \mathbf{x})\, \sel(\mathbf{x}) \big(\sum_i \gamma_{d,i} C_{d,i} + \sum_{\mathcal{G}} \gamma'_{d,\mathcal{G}} R_{d,\mathcal{G}}\big) + \lambda\, \sel(\mathbf{x}) \sum_{\mathcal{G}} \mathit{fr}_{d,\mathcal{G}},
\end{aligned}
\end{equation}
where \(C_{d,i}\) are the constraints, \(\gamma, \gamma', \lambda, \tau\) are drawn after the columns and fractions are committed, and the mask weight \(\lambda_g\) after \(G\) is sent.
The term \(\lambda_g g\) is a Libra mask~\cite{libra}: \(g(\mathbf{x}) = \sum_{j < N_V} g_j(\mathbf{x}_j)\) for univariate \(g_j\) of the sumcheck's degree \(\deg_g\) with uniform coefficients in \(\Fq\), committed before any challenge, and \(G = \sum_{\mathbf{x}} g(\mathbf{x})\).
For an honest prover the left side is \(\lambda_g G\), and no per-domain sum is revealed.
After round \(n_d - 1\), before \(r_{n_d}\), the prover sends domain \(d\)'s \emph{claims}, the evaluations at \(r_{< n_d}\) of its committed and fraction base columns; the opening below binds a data column's slots only through one combination of their claims, so claims sent after all of \(r\) is drawn could be chosen to cancel in it (\cref{lem:packed}).
Finally the prover sends \(g(r)\); the verifier evaluates statement columns and selectors, computes each \(H_d(r_{< n_d})\) from the claims, checks the last round, and the commitment opens every claim.

\paragraph{The hiding commitment.}
\label{sec:zkl-pcs}
The final layer commits four vectors (public fixed columns, witness columns, fraction base columns, coefficients of \(g\)) at rate \(1/8\); each leaf of a hiding vector's tree also holds eight rows of uniform salt symbols.
Trees and transcript use BLAKE3, so hiding, binding and challenges do not depend on Poseidon2; challenges are drawn by rejection from a fixed number of 31-bit words, and the prover restarts if too few survive (probability about \(2^{-44}\)).
Before the public input, the transcript absorbs a digest of the whole key (hash name, padding decisions, made for every statement at once, fixed cap, soundness parameters, and a digest of the domains' structure and of the statement map from \(X\) to the statement columns), so the verifier uses nothing from the server that the digest does not fix.
A client checks the key file against the published digest and its parameters against \cref{tab:budget} (89 queries at rate \(1/8\), proofs of work of 30 and 14 bits) and verifies the proof, 819 to 858\,KiB, in about 1\,s.

\paragraph{The common-point opening.}
Every claim on the first three vectors is a column's evaluation at a prefix \(r_{< n_d}\) of the one point \(r\), so these vectors pack their columns (\emph{slots}), largest first and aligned, into data columns of \(2^{N_V}\) entries, with \(\mle{\mathcal{D}}_h(r) = \sum_{s \in h} \eq(r_{[n_s, N_V)}, o_s)\, v_s\) for slot \(s\) of size \(2^{n_s}\) at offset \(o_s 2^{n_s}\) with claim \(v_s\).
A hiding vector commits each \(\mathcal{D}_h\) with a uniformly random upper half \(\mathcal{N}_h\) (one more variable \(\mathbf{x}_R\)), which masks the data evaluation that an opened leaf pair yields by the fold identity of \cref{sec:bg-pcs} (\cref{lem:masked}); the public vector's upper half is zero.
To open, the prover commits an \(\Fo\)-valued random message \(\Psi\) (eight salted base columns) and sends \(\mle{\Psi}(r, 0)\); the verifier draws \(z\), \(\mu\) and \(\zeta\), and one BaseFold opening with fresh folding challenges, fold oracles at every second level, the last \(2^5\) entries in the clear, a 30-bit proof of work and 89 queries proves
\[
\Phi'(r, 0) = \sum_{\mathrm{vec}} \mu_{\mathrm{vec}} \sum_h \eq(z, h)\, \mle{\mathcal{D}}_{\mathrm{vec}, h}(r) + \zeta\, \mle{\Psi}(r, 0)
\quad\text{for}\quad \Phi' = \sum_{\mathrm{vec}} \mu_{\mathrm{vec}} \sum_h \eq(z, h)\, U_{\mathrm{vec}, h} + \zeta \Psi.
\]
There is no batching sumcheck: its tables, with a base-field mask and an extension-field challenge, would lie in a two-dimensional \(\Fp\)-subspace shifted by the data and reveal it.

\paragraph{The Libra opening.}
The claim \(g(r) = \sum_j g_j(r_j)\) combines evaluations at \(N_V\) points, so the coefficients of \(g\) form their own small vector, opened by a batching sumcheck and BaseFold, whose data column is committed as the message \(U(\mathbf{x}_{\mathrm{m}}, \mathbf{x}, \mathbf{x}_R)\) with \(U(0, \cdot) = (\mathit{data} \,\|\, \mathcal{N})\) and \(U(1, \cdot) = \mathcal{B}\), a uniform \(\Fo\)-valued mask (\cref{lem:masked-g}).
The mask bit \(\mathbf{x}_{\mathrm{m}}\) is bound first, by the batching sumcheck's first challenge \(\vartheta\), so every later table is \(T = (1 - \vartheta) \mathcal{D} + \vartheta \mathcal{B}\); the same challenge folds level 0 of the codewords, and BaseFold opens the combined word from level 1 on.

\section{Soundness}
\label{sec:security}

We bound the round-by-round soundness error of each layer's interactive proof, prove the final layer knowledge sound in the random-oracle model, and compose the layers; \cref{tab:notation} lists the symbols and \cref{app:pcs,app:layers,app:composed,app:ks} give the proofs.

\paragraph{Models and assumptions.}
The analysis rests on five hypotheses.
\begin{enumerate}
\item[(H1)] The Poseidon2 permutation is an ideal permutation with forward and inverse queries.
It underlies the transcripts and trees of the main proof and of layers 1 and 2, and the statement commitments \(\gc\) and \(\sqc\); with it the duplex sponge is a random oracle on our prefix-free encodings (\cref{sec:main-p2}).
\item[(H2)] BLAKE3, with its extendable output, is a random oracle on byte strings: each string maps to an independent uniform output stream, of which an evaluation reads a prefix.
It underlies the final layer's transcript, trees and proofs of work (\cref{sec:zkl-pcs}).
\item[(H3)] The recorded circuits compute their verifiers (\cref{ass:faithful}).
This includes two inputs that no check binds.
First, layer 1's statement columns are those that the statement map declares; we tested this on a small Poseidon2 protocol whose layer-1 circuit computes, by block sums, the one-hot indicator of two target tokens over a 16-token vocabulary, comparing the columns with the map over 24 random statements.
Second, the verifier's domains of layers 1 and 2 have the prover's structure, which their keys do not bind (the final layer's key does).
\item[(H4)] The Fiat--Shamir transform of the interactive proofs of layers 1 and 2, and of the main proof as verified inside layer 1, is an argument of knowledge (of soundness, for the main proof) with a straight-line extractor, also for provers whose hash evaluations are part of a circuit's witness, and such evaluations behave, for collisions of the statement commitments, as queries to the ideal permutation of (H1) (\cref{ass:fs}).
\item[(H5)] The recorded circuits of layers 1 and 2 and of the final layer meet the hypotheses of \cref{lem:logup-tuple}: every writer's identifier is made of fixed columns, and so is every table writer's tuple; each \((\mathsf{tag}, \mathit{id})\) of a memory has at most one \emph{live} writer row, one whose numerator is not forced to zero, over all domains of its tag; a read's numerator is in \(\{0, 1\}\) for every satisfying witness (a lookup that is not provably so counts as a writer); table tags and memory tags are disjoint; every identifier has fewer than \(p\) reads and every table tag fewer than \(p\) lookups.
The setup establishes all of them before it makes a key, taking the two inputs of (H3) as given, and refuses a circuit that breaks one (\cref{sec:sec-logup-limits}).
\end{enumerate}
For the final layer, whose hash no circuit evaluates, knowledge soundness is a theorem under (H2) and (H5) (\cref{thm:zkl-ks}).
Its zero knowledge (\cref{sec:zk}) is statistical and honest-verifier for the interactive proof and, for the Fiat--Shamir proof, rests only on (H2) and on keys recorded independently of every client's witness; as implemented it also rests on ChaCha20 (\cref{sec:zk}).
(H1) is a model, and no reduction relates the fixed public permutation to it; we adopt it because Poseidon2 is designed for 128-bit security, a claim that the published analyses of the full-round permutation leave standing~\cite{bblp22,abm23,gkr25}.

\paragraph{Commitments, trees and LogUp.}
\label{sec:sec-pcs}
Both commitments are analyzed in the unique-decoding regime, radius \(\delta = (1 - \varrho)/2\), with 177 queries at rate \(\varrho = 1/2\) and 89 at rate \(1/8\), each after a 30-bit proof of work (about 147 queries at rate \(1/2\) would give the same 73.4 bits in the Johnson regime).
\Cref{app:pcs} proves the Poseidon2 trees binding although their compression is not collision resistant under inverse queries (\cref{lem:tree}), and bounds each round of an opening (\cref{lem:pcs-ud}); the tree argument, the batching steps and the reduction of mixed lengths to one length are ours, and \cref{app:pcs} gives their standard alternatives with costs.
The recursive layers check one LogUp identity over all their lookups, more than \(p\) in layer 1: under (H5) an identically vanishing LogUp function certifies every read and lookup (\cref{lem:logup-tuple}), and by \cref{lem:tuple} it vanishes at a random \((Z, \beta)\) without vanishing identically, or a denominator vanishes, with probability at most \(2D/|\Fq|\), \(D\) at most the number of lookup slots.

\paragraph{Checking (H5) at setup.}
\label{sec:sec-logup-limits}
Before it makes the key of layer 1, layer 2 or the final layer, the setup checks every hypothesis of (H5) on the recorded circuit and refuses the circuit if one fails; the GLM pipeline runs the same check.
A lookup counts as a read only if its numerator is 0 or 1 on every row for every satisfying witness (fixed values, or a polynomial in Boolean-constrained committed columns that takes only these values), and as a writer otherwise; a writer row is live unless a constraint of its domain forces its numerator to zero once the fixed columns are substituted.
The memory tags and the table tags are two fixed lists, asserted disjoint; the check refuses a written tag in neither list, a writer or read whose tag is not fixed, a table writer with a committed component, and a table tag read as a memory.
It refuses a writer identifier not made of fixed columns and a \((\mathsf{tag}, \mathit{id})\) with two or more live writer rows over all domains of the identity, so each identifier has one live writer.
It refuses an identifier that may be read \(p\) or more times (bounded by the live read rows of its tag, or by the exact largest count when these reach \(p\)) and a table tag with \(p\) or more live lookups.
It also checks the contents of the range tables: every live row of a range table holds a value below the table's range, with its other components zero.
Statement columns of layer 2 and the final layer enter with the values the verifier uses; layer 1's enter as the statement map declares them (H3).
The allocators refuse identifiers at or above \(p\), which would alias.
On all twelve measured pairs the check passes: layer 1 has \(6.3 \times 10^8\) to \(2.8 \times 10^9\) live writer identifiers summed over its memory tags, each written once, and the largest read bound is \(0.75\,p\) (Qwen3-32B at \(16\)K); the check of layer 1 takes 17 to 24\,s (76\,s at that shape) once per pair, and its result is kept per key digest.

\subsection{Each layer}

For \(k = 1, 2\), \(\Rel_k\) is the relation of layer \(k\): \((X_k, w_k) \in \Rel_k\) when \(w_k\) satisfies layer \(k\)'s recorded circuit with public input \(X_k\); \(\Rel_{\mathrm{fin}}\) is the final layer's relation, defined in the same way.
Layer 2 checks layer 1's statement columns by a randomized permutation argument on the token arrays and their sorted copies, with challenges \((\chi_1, \chi_2)\) drawn in layer 1's transcript after the sorted orders are absorbed (\cref{sec:outer-stmt}); \(\Ver_1'\) is layer 1's verifier with these deferred checks, \(N_{\mathrm{call}} = 5\) permutation arguments of \(N_{\mathrm{sort}} \le 2^{14}\) factors each.

\begin{theorem}[Round-by-round soundness of the main proof and layers 1 and 2]
\label{thm:rbr-layers}
Assume (H5) for layers 1 and 2.
For the interactive proofs of the main proof, of layer 1 with \(\Ver_1'\) and \(X_1 = \st\), and of layer 2, there is a doomed predicate on partial transcripts (\cref{app:layers}) such that the initial state is doomed if the statement is false (for the main proof: if the relation of the Sable paper does not hold), and each round leaves the doomed set with probability at most its term, listed in \cref{app:layers} for the main proof and in \cref{tab:budget} for layers 1 and 2.
With the proofs of work, every round's error is at most \(2^{-103.4}\) per hash evaluation; without them, at most \(2^{-73.4}\).
\end{theorem}

\begin{proof}[Proof sketch]
A false statement starts doomed by~\cite[Lem.~6.1, 6.2, 7.1, 7.2]{sable}, and an escape from a constraint, lookup or sort clause leads to a false claim, which the sumchecks and the opening carry to a doomed commitment state.
\end{proof}

\begin{theorem}[Final-layer soundness]
\label{thm:zkl-sound}
Assume (H5) for the final layer's circuit.
There is a doomed predicate on partial transcripts of the final layer's interactive proof (\cref{app:layers}) such that, if the circuit is not satisfied for the public input, the initial state is doomed, and each round leaves the doomed set with probability at most the term of that round in \cref{tab:budget}, without its proof of work.
The round-by-round soundness error is the largest of these terms, \(\epsilon_{\mathrm{zkl}} \le (9/16)^{89} = 2^{-73.8}\); with the proofs of work, every round's error is at most \(2^{-103.8}\) per hash evaluation.
\end{theorem}

\begin{proof}[Proof sketch]
A wrong read or lookup makes the LogUp sum nonzero at \((Z, \beta)\); the fractions then violate a relation or do not sum to zero, the combination makes the combined polynomial nonzero at \(\tau\), \(\lambda_g\) makes the masked sumcheck's claim false, and the openings carry it to a rejected query.
\end{proof}

\begin{theorem}[Knowledge soundness of the final layer]
\label{thm:zkl-ks}
Model BLAKE3 as in (H2), and assume (H5) for the final layer's circuit.
There is a straight-line extractor \(\mathcal{E}\) such that, for every prover \(\tilde\Pro\) that makes at most \(Q\) queries (its proof-of-work attempts, the verification of its output and the key's setup included) and outputs a public input \(X\) and a final proof that the verifier accepts with probability \(\epsilon\), \(\mathcal{E}\), which runs \(\tilde\Pro\) once and reads its queries, outputs \(w\) with \((X, w) \in \Rel_{\mathrm{fin}}\) with probability at least
\[
\epsilon - Q \max_i \epsilon_i^{\mathrm{h}} - (\Lambda + 2)\, Q^2\, 2^{-256} \;\ge\; \epsilon - Q \cdot 2^{-103.8} - Q^2 \cdot 2^{-235},
\]
where \(\epsilon_i^{\mathrm{h}} = \epsilon_i 2^{-N_{\mathrm{pow},i}}\) for the term \(\epsilon_i\) of round \(i\) in \cref{tab:budget} and its proof of work of \(N_{\mathrm{pow},i}\) bits (\(N_{\mathrm{pow},i} = 0\) without one), \(\Lambda < 2^{20}\) bounds the length in bytes of a string that the protocol hashes, and a query on a string of \(N_{\mathrm{byte}}\) bytes counts \(\lceil N_{\mathrm{byte}} / \Lambda \rceil\) times in \(Q\).
\end{theorem}

\begin{proof}[Proof sketch]
This is the BCS transformation~\cite{bcs16} with round-by-round knowledge soundness~\cite{cms19,fractal}, the decoding of the committed witness vector serving as the round-by-round extractor (\cref{app:ks}).
\end{proof}

\begin{table}[!t]
\centering\footnotesize
\begin{tabular}{@{}p{0.6\linewidth}lr@{}}
\toprule
Term & Bound per occurrence & Bits \\
\midrule
\multicolumn{3}{@{}l}{\emph{Layers 1 and 2} (main-proof protocols; Poseidon2 transcript)} \\
Sumcheck or GKR round, degree \(\le 19\) & \(19/|\Fq|\) & \(119.7\) \\
Zerocheck point, \(\le 48\) variables & \(49/|\Fq|\) & \(118.3\) \\
Batching coefficients (domain, opening) & \(2/|\Fq|\) & \(122.9\) \\
LogUp, \(D \le 2^{33.48}\), independent tuple coefficients, 14-bit proof of work & \(2D/|\Fq| \cdot (127 \cdot 2^{10} + 1)/p\) & \(103.4\) \\
Sort permutations of \(\Ver_1'\), \(N_{\mathrm{call}} = 5\), \(N_{\mathrm{sort}} \le 2^{14}\) & \(2 N_{\mathrm{call}} N_{\mathrm{sort}}/|\Fq|\) & \(106.6\) \\
Batching combination (\cref{lem:pcs-ud}(a)), \(m \le 2^{35}\), \(N_{\mathrm{cw}} \le 2^{24}\) & \((m N_{\mathrm{cw}} + 1)/|\Fo|\) & \(188.9\) \\
Reduction or BaseFold round (degree-2 sumcheck and fold) & \((N_{\mathrm{cw}} + 2)/|\Fo|\) & \(223.9\) \\
Queries: 177 at rate \(1/2\), 30-bit proof of work from 24-bit chunks & \((3/4 + \eta)^{177} \cdot 2^{-29.988}\) & \(103.4\) \\
\midrule
\multicolumn{3}{@{}l}{\emph{Final layer} (BLAKE3 transcript)} \\
Challenges \(\gamma\), \(\gamma'\), \(\lambda\) and point \(\tau\) (one message, \(N_V = 20\)) & \((2 + N_V)/|\Fq|\) & \(119.4\) \\
Mask weight \(\lambda_g\) & \(1/|\Fq|\) & \(123.9\) \\
Sumcheck round, degree \(\deg_g \le 19\) & \(19/|\Fq|\) & \(119.7\) \\
LogUp challenges \((Z, \beta)\), \(D < 2^{26}\), 14-bit proof of work & \(2D/|\Fq| \cdot 2^{-14}\) & \(110.9\) \\
Packed claims, \(N_V - n_s \le 20\) & \(20/|\Fq|\) & \(119.6\) \\
Common-point challenges \(z\), \(\mu\), \(\zeta\) (one message), \(N_K \le 7\), \(N_{\mathrm{cw}} \le 2^{24}\) & \(\big((N_K + 1) + (N_K + 4) N_{\mathrm{cw}}\big)/|\Fo|\) & \(220.4\) \\
Libra opening: batching coefficients, sumcheck and fold rounds & \((N_{\mathrm{cw}} + 2)/|\Fo|\) & \(223.9\) \\
BaseFold round (degree-2 sumcheck and fold), \(N_{\mathrm{cw}} \le 2^{24}\) & \((N_{\mathrm{cw}} + 2)/|\Fo|\) & \(223.9\) \\
Queries: 89 at rate \(1/8\), 30-bit proof of work & \((9/16)^{89} \cdot 2^{-30}\) & \(103.8\) \\
\midrule
Round-by-round error per hash evaluation, every layer & & \(\mathbf{103.4}\) \\
Composition (\cref{thm:composed}), per hash evaluation & & \(\mathbf{101.4}\) \\
\bottomrule
\end{tabular}
\caption{Soundness terms of the recursive layers, as \(\log_2(1/\epsilon)\) rounded down; the main proof's commitment rows are those of layers 1 and 2, and \cref{app:layers} derives the proof-of-work factors and \(\eta < p^{-1}\).
\(D\) bounds the distinct tuples of a LogUp identity by its lookup slots, and the setup and the verifier refuse a layer whose identity has more than \(\lfloor 2^{33.48} \rfloor\) slots, and a final layer whose identity has \(2^{26}\) slots or more: the largest is \(1.195 \times 10^{10} = 2^{33.477}\) in layer 1 (Qwen3-32B, \(16\)K), and at most two per entry of the 30 fraction data columns of \(2^{20}\) entries in the final layer; \(m\) bounds the coefficients of one batching challenge, and \(m \le 2^{35}\) since a proof commits fewer than \(2^{40}\) field elements in columns of at least \(2^5\).
Without the proofs of work the query rows are \(73.4\) and \(73.8\) bits and the LogUp rows \(89.4\) and \(96.9\) bits.}
\label{tab:budget}
\end{table}

\subsection{Composition}

The composition rests on (H3) and (H4), where our analysis stops being a proof; \cref{app:composed} states them formally (\cref{ass:faithful,ass:fs}), discusses them, and proves the theorem.
The guarantee is per sequence: the client checks the policy on its own sequence (\cref{sec:zkl}), layer 2 bounds every token by the vocabulary, and a sequence's output then depends on no other sequence (\cref{lem:batch}).

\begin{theorem}[Composed knowledge soundness]
\label{thm:composed}
Assume (H1) to (H5), and let \(\epsilon_{\mathrm{cr}}\) bound the probability that two distinct inputs of the Poseidon2 sponge of the statement commitments, among those of the prover's evaluations (including those inside a circuit's witness), have equal outputs; under (H1), extended by (H4) to the evaluations inside a witness, \(\epsilon_{\mathrm{cr}} \le Q^2 (1 + 2^{-200})/ p^8\).
If a prover makes a client accept, with the client's own check of its sequence, a final proof for its client statement \(X_q = (\gc(\hd), \sqc(x_q, y_q))\) with probability \(\epsilon\), then an extractor outputs, with probability at least
\[
\epsilon - Q \cdot 2^{-103.8} - 3 Q \cdot 2^{-103.4} - Q^2 \cdot 2^{-235} - 3 Q^2 \cdot 2^{-244} - \epsilon_{\mathrm{cr}},
\]
a batch statement \(\st\) with head \(\hd\) whose \(q\)-th sequence is \((x_q, y_q)\) and a main proof that passes the main verifier's proof checks for \(\st\), such that the relations those checks establish hold; by \cref{lem:batch}, \(y_q\) is then the greedy output of \(\FO\) on \(x_q\) under the weights committed by \(C_W\).
Here \(Q\) counts the hash evaluations of the prover, its proof-of-work attempts included and BLAKE3 queries weighted as in \cref{thm:zkl-ks}, and those of the verifications that the extractors run (of the final proof and of \(\pi_2\), \(\pi_1\) and \(\pi_0\), bounded by the sizes of the recorded circuits).
For \(Q \le 2^{100}\) the loss is below \(Q \cdot 2^{-101.4}\); for example, \(Q = 2^{64}\) hash evaluations give a loss below \(2^{-37.4}\).
\end{theorem}

\begin{proof}[Proof sketch]
Three nested straight-line extractions (\cref{thm:zkl-ks} for the final layer, then \cref{ass:fs} for layers 2 and 1, each through \cref{ass:faithful}) yield the batch statement and a main proof; a mismatch with the client's head or sequence is a collision of the commitment sponge, since layer 2 computes the commitments that the final layer publishes; the main proof's soundness and \cref{lem:batch} conclude (\cref{app:composed}).
\end{proof}

The two bits lost relative to each layer come from the four arguments a prover may target; with unrounded per-layer values the loss is below \(Q \cdot 2^{-101.54}\).
For GLM-5.3-Flash (\cref{sec:glm-sound}) the chain has four recursive layers and the bound becomes \(Q \cdot 2^{-101.20}\) per hash evaluation, with the forked main transcript covered by \cref{lem:forks}, an argument of ours, and with the two inputs of (H3) extended to its layers 1 to 3.

\section{Zero Knowledge}
\label{sec:zk}

We prove that the final layer's interactive proof is honest-verifier statistical zero-knowledge (\cref{def:hvzk}) for the relation ``the recorded circuit of layer 2's verifier is satisfied with public input \(X_q\)'', and that its Fiat--Shamir transform is zero-knowledge in the programmable random-oracle model for BLAKE3; nothing in this section rests on Poseidon2.
The honest prover's randomness (padding entries, mask coefficients, random halves, masks and salts; \cref{app:zk}) is drawn from ChaCha20~\cite{chacha}, keyed with 32 fresh bytes from the operating system for every draw, and each 256-bit output is reduced modulo \(p\), so a proof's fewer than \(2^{30}\) elements are within statistical distance \(2^{-195}\) of uniform; the theorem is for uniform randomness, and for the implementation the guarantee is computational, holding if ChaCha20 is a pseudorandom function.
The simulator receives the public input and the verification keys, so the keys of all three layers must be independent of every client's witness; layer 1's key enters layer 2's circuit as pinned constants, and layer 2's key enters the final layer's circuit in the same way.
In the pipeline each shape's keys are recorded once, before serving, from a main proof of public data (a WikiText-2 window), so they depend only on the model, the policy, the shape, the client index and that public proof, and the test of \cref{sec:eval} confirms, for Qwen2.5-32B and Qwen3-30B-A3B at \(1 \times 4\)K and Qwen3-32B at \(4 \times 4\)K, that recording them from a main proof of random tokens gives the same keys.

\begin{theorem}[Zero knowledge of the final layer]
\label{thm:hvzk}
The final layer's interactive proof is honest-verifier statistical zero-knowledge, with
\[
\epsilon_{\mathrm{zk}} \le \frac{2}{|\Fo|} + \frac{1}{|\Fq|} + N_{\mathrm{dom}}\Big(\frac{N_V}{|\Fq|} + 22\,p^{-4}\Big) + 2^{25} Q_{\mathrm{zk}} \big(p^{-32} + 2^{-256}\big)
\]
for \(N_{\mathrm{dom}}\) domains and a distinguisher making \(Q_{\mathrm{zk}}\) random-oracle queries; the last term is \(Q_{\mathrm{zk}} (2^{-231} + 2^{-966.6})\).
For \(N_{\mathrm{dom}} = 23\) the terms other than the hybrid term are about \(2^{-114}\), and the hybrid term stays below them for \(Q_{\mathrm{zk}} < 2^{116.9}\).
\end{theorem}

\begin{proof}[Proof sketch]
The simulator samples the verifier's coins, the claims of the witness and fraction base columns uniformly in \(\Fq\), and the masked sumcheck's messages, builds data with these claims, and runs the honest commitments and openings on it (\cref{app:zk}).
The claims are uniform and independent of the witness because every domain has at least six free padding variables (\cref{lem:uniform}); given the claims, the Libra mask makes the sumcheck messages uniform subject to their sum conditions (\cref{lem:libra}); the openings depend on the data only through the claims (\cref{lem:masked,lem:masked-g}); and replacing the digests of unopened salted leaves by uniform ones costs \(2^{24} Q_{\mathrm{zk}} (p^{-32} + 2^{-256})\) in each of the two views (\cref{lem:hybrid}).
\end{proof}

\begin{corollary}[Non-interactive zero knowledge]
\label{cor:nizk}
The final layer's Fiat--Shamir proof is zero-knowledge in the programmable random-oracle model: a simulator that runs the simulator of \cref{thm:hvzk}, programs the oracle at each transcript prefix to return the sampled challenge, and for each proof of work runs the prover's nonce search, sampling the oracle lazily at the fresh prefix, produces proofs within \(\epsilon_{\mathrm{zk}} + Q_{\mathrm{zk}}\, N_{\mathrm{ch}}\, 2^{-256}\) of real ones, where \(N_{\mathrm{ch}}\) is the number of challenges.
\end{corollary}

\begin{corollary}[What a client learns]
\label{cor:client}
A client's final proof is simulatable from its client statement \(X_q = (\gc(\hd), \sqc(x_q, y_q))\) and the public verification key.
It reveals nothing about the other sequences of the batch, the trace, the main proof or the proofs of layers 1 and 2, beyond what \(X_q\) determines.
The same holds for any set of colluding clients \(J \subseteq [B]\) that pool their proofs, within \(|J| (\epsilon_{\mathrm{zk}} + Q_{\mathrm{zk}}\, N_{\mathrm{ch}} 2^{-256})\).
\end{corollary}

\Cref{cor:nizk} is the zero-knowledge theorem of the BCS transform with salted leaves~\cite{bcs16} for our protocol, written out in \cref{app:zk} because the protocol's own trees and proofs of work use the same oracle; \cref{app:zk} also gives the statistical tests of the implementation.

\section{Evaluation}
\label{sec:eval}

\paragraph{Setup.}
The Qwen models run on one NVIDIA RTX PRO 6000 Blackwell Server Edition GPU (96\,GB) with a 12-core Intel Xeon 6776P host and 214\,GiB of memory.
The models are the Sable paper's Qwen2.5-32B-Instruct (64 layers, dense), Qwen3-32B (64 layers, dense, QK-norm) and Qwen3-30B-A3B (48 layers, 128 experts, 8 active), each with one integer function \(\FO\), proved through every layer at \(B \times 4\)K for \(B = 1, 2, 4\) (\(B\) sequences of \(S = 4{,}096\) positions in one proof) and at \(1 \times 16\)K.
Sequence \(b\) is the \(b\)-th window of \(S\) tokens of the WikiText-2 test split, with a prompt of \(P = S - 15\) tokens and a greedy reply of \(N_{\mathrm{gen}} = 16\) tokens (\cref{sec:model}); the parameters are those of \cref{app:params}.
The released code reproduces the measured runs byte for byte, compared by hash of the layer-1 digest and the layer-1 and layer-2 proofs (the per-client final proofs are randomized): at every Qwen pair with the setup checks of (H5), at Qwen3-32B \(16\)K with the complete Qwen recursion, and on small test chains of both pipelines, GLM-5.3-Flash's included (\cref{sec:glm}).

\paragraph{Main proofs.}
\begin{table}[tbp]
\centering\footnotesize
\setlength{\tabcolsep}{3.2pt}
\begin{tabular}{@{}llrrrrrrr@{}}
\toprule
& & \multicolumn{2}{c}{Poseidon2 prove (s)} & \multicolumn{2}{c}{BLAKE3 prove (s)} & P2 proof & \multicolumn{2}{c}{Peak (GiB)} \\
\cmidrule(lr){3-4}\cmidrule(lr){5-6}\cmidrule(l){8-9}
Model & Shape & Median & Range & Median & Range & (MiB) & Host & GPU \\
\midrule
Qwen2.5-32B & \(1 \times 4\)K & \(109.5\) & \(109.2\text{--}109.6\) & \(93.0\) & \(92.7\text{--}93.4\) & \(149.9\) & \(101\) & \(36\) \\
 & \(2 \times 4\)K & \(172.2\) & \(172.0\text{--}181.1\) & \(150.5\) & \(150.4\text{--}150.7\) & \(183.1\) & \(121\) & \(49\) \\
 & \(4 \times 4\)K & \(284.9\) & \(284.7\text{--}285.5\) & \(250.6\) & \(250.4\text{--}251.3\) & \(268.2\) & \(156\) & \(62\) \\
 & \(1 \times 16\)K & \(461.7\) & \(456.8\text{--}462.2\) & \(387.5\) & \(387.4\text{--}388.1\) & \(390.8\) & \(176\) & \(71\) \\
Qwen3-32B & \(1 \times 4\)K & \(143.0\) & \(142.9\text{--}143.5\) & \(122.4\) & \(122.2\text{--}122.4\) & \(183.0\) & \(84\) & \(35\) \\
 & \(2 \times 4\)K & \(214.4\) & \(213.2\text{--}214.5\) & \(184.6\) & \(184.6\text{--}185.2\) & \(232.5\) & \(103\) & \(52\) \\
 & \(4 \times 4\)K & \(380.4\) & \(379.9\text{--}382.6\) & \(347.3\) & \(345.2\text{--}352.2\) & \(334.3\) & \(142\) & \(68\) \\
 & \(1 \times 16\)K & \(712.6\) & \(707.5\text{--}721.8\) & \(634.0\) & \(629.0\text{--}642.0\) & \(540.0\) & \(175\) & \(81\) \\
Qwen3-30B-A3B & \(1 \times 4\)K & \(98.9\) & \(98.4\text{--}99.8\) & \(85.4\) & \(84.6\text{--}85.7\) & \(116.6\) & \(74\) & \(17\) \\
 & \(2 \times 4\)K & \(131.7\) & \(130.5\text{--}132.0\) & \(115.4\) & \(114.3\text{--}116.5\) & \(134.9\) & \(83\) & \(28\) \\
 & \(4 \times 4\)K & \(198.2\) & \(194.2\text{--}199.0\) & \(173.0\) & \(172.6\text{--}174.4\) & \(169.2\) & \(102\) & \(50\) \\
 & \(1 \times 16\)K & \(292.9\) & \(290.1\text{--}307.8\) & \(264.0\) & \(259.0\text{--}274.1\) & \(246.1\) & \(125\) & \(67\) \\
\bottomrule
\end{tabular}
\caption{Main proofs through all transformer layers on one GPU (P2: Poseidon2): median and range of three timed runs after a warm-up run in the same process.
Peak: the largest resident host memory of the timed Poseidon2 runs, and PyTorch's peak GPU allocation.
Qwen3-32B at \(4 \times 4\)K and \(16\)K runs without CUDA-graph replay, whose memory pool does not fit next to the witness.
The upper ends of the Qwen2.5-32B \(2 \times 4\)K and Qwen3-30B-A3B \(16\)K ranges (the latter with the host peak of 125\,GiB) are runs that deviate from the other two by more than 2.5\%; a repetition reproduced both, with more user CPU time and no major page faults, compaction stalls or direct reclaim, and we have not traced them to a step.}
\label{tab:main}
\end{table}

With Poseidon2 a main proof takes 99 to 713\,s and is 117 to 540\,MiB (\cref{tab:main}); Poseidon2 costs the main prover 9.5 to 19.2\% over BLAKE3.
Qwen3-30B-A3B, with 8 of 128 experts per token, is the cheapest model at every shape, and Qwen3-32B the most expensive (64 query heads against 40, QK-norm, and no graph replay at \(4 \times 4\)K and \(16\)K).
The sequences of a batch share the weights, the table side and the evaluation proof: at \(4 \times 4\)K the main proof costs 71, 95 and 50\,s per sequence for the three models, against 110, 143 and 99\,s at \(1 \times 4\)K.
A batch of \(B = 8\) sequences at \(4\)K does not fit the machine.

\paragraph{Recursive layers.}
\label{sec:eval-l1}
\label{sec:eval-outer}
\begin{table}[tbp]
\centering\footnotesize
\setlength{\tabcolsep}{2.2pt}
\begin{tabular}{@{}llrrrrrrrrrrr@{}}
\toprule
& & \multicolumn{6}{c}{Layer 1} & \multicolumn{3}{c}{Layer 2} & \multicolumn{2}{c}{Final, per client} \\
\cmidrule(lr){3-8}\cmidrule(lr){9-11}\cmidrule(l){12-13}
& & Ops & Perms & Cells & Record & Prep & Size & Rec.+build & Cells & Size & Size & Verify \\
Model & Shape & (M) & (M) & (G) & (GiB) & (min, GiB) & (MiB) & (s) & (G) & (MiB) & (KiB) & (s) \\
\midrule
Qwen2.5-32B & \(1 \times 4\)K & \(162.0\) & \(6.29\) & \(13.1\) & \(59\) & \(4,\ 41\) & \(8.42\) & \(75\) & \(0.81\) & \(1.43\) & \(819\) & \(1.07\) \\
 & \(2 \times 4\)K & \(200.9\) & \(7.51\) & \(13.1\) & \(65\) & \(5,\ 49\) & \(11.03\) & \(117\) & \(1.26\) & \(1.57\) & \(823\) & \(1.04\text{--}1.05\) \\
 & \(4 \times 4\)K & \(298.8\) & \(10.58\) & \(25.8\) & \(81\) & \(9,\ 80\) & \(21.40\) & \(247\) & \(2.21\) & \(1.87\) & \(858\) & \(0.98\text{--}1.02\) \\
 & \(1 \times 16\)K & \(547.4\) & \(14.82\) & \(34.9\) & \(131\) & \(28,\ 126\) & \(25.00\) & \(260\) & \(2.51\) & \(1.98\) & \(858\) & \(1.00\) \\
Qwen3-32B & \(1 \times 4\)K & \(186.7\) & \(7.71\) & \(15.2\) & \(63\) & \(5,\ 48\) & \(9.30\) & \(83\) & \(0.82\) & \(1.43\) & \(819\) & \(1.03\) \\
 & \(2 \times 4\)K & \(240.5\) & \(9.38\) & \(21.1\) & \(73\) & \(7,\ 60\) & \(14.34\) & \(134\) & \(1.26\) & \(1.57\) & \(823\) & \(1.07\) \\
 & \(4 \times 4\)K & \(341.9\) & \(12.89\) & \(26.2\) & \(93\) & \(24,\ 94\) & \(21.99\) & \(263\) & \(2.21\) & \(1.87\) & \(858\) & \(0.97\text{--}1.00\) \\
 & \(1 \times 16\)K & \(642.9\) & \(20.01\) & \(51.5\) & \(162\) & \(51,\ 165\) & \(31.89\) & \(273\) & \(2.64\) & \(2.02\) & \(858\) & \(0.99\) \\
Qwen3-30B-A3B & \(1 \times 4\)K & \(106.7\) & \(4.98\) & \(10.1\) & \(48\) & \(3,\ 28\) & \(7.30\) & \(67\) & \(0.63\) & \(1.36\) & \(819\) & \(1.02\) \\
 & \(2 \times 4\)K & \(129.8\) & \(5.60\) & \(10.6\) & \(52\) & \(4,\ 33\) & \(10.17\) & \(105\) & \(0.94\) & \(1.46\) & \(819\) & \(1.05\text{--}1.08\) \\
 & \(4 \times 4\)K & \(170.1\) & \(6.80\) & \(13.2\) & \(58\) & \(5,\ 42\) & \(16.84\) & \(188\) & \(1.88\) & \(1.77\) & \(823\) & \(0.95\text{--}1.05\) \\
 & \(1 \times 16\)K & \(283.4\) & \(9.46\) & \(22.3\) & \(75\) & \(36,\ 74\) & \(20.38\) & \(209\) & \(1.89\) & \(1.77\) & \(823\) & \(0.98\) \\
\bottomrule
\end{tabular}
\caption{Recursive layers (per-proof times in \cref{tab:e2e}).
Ops: algebra operations of the recorded verifier; Perms: Poseidon2 permutations; Record: peak host memory of the record; Prep: time and peak host memory of the run that computes the shape's preparation (\cref{sec:l1-prove}) and makes its first layer-1 proof (peaks from the byte-identity runs, six of them on the eight-GPU machine of \cref{sec:glm}; the Qwen3-30B-A3B \(16\)K preparation time is with a cold page cache); layer-1 Size: with the data that layer 2 needs to check the statement columns (4.7 to 21.1\,MiB without it); Rec.+build: layer 2's one-time record and first build; Verify: the client's host check of its final proof, over the clients.}
\label{tab:l1}
\label{tab:outer}
\end{table}
Layer 1 is recorded once per pair, a step dominated by tracing the reference verifier operation by operation (48 to 116 minutes for the four dense pairs at \(4 \times 4\)K and \(16\)K, each measured alone; the byte-identity runs of Qwen3-32B at \(16\)K, beside another job, took 117 and 118 minutes), and each shape is prepared once, in 3 to 51 minutes (\cref{tab:l1}).
Per proof, the GPU builds the layer-1 witness in 6 to 29\,s (\cref{tab:e2e}), 36 and 42 times faster than the host build for Qwen3-32B and Qwen3-30B-A3B at \(1 \times 4\)K (355 and 252\,s), in a process that keeps the shape's fixed columns resident and its preparation in the page cache.
At the three \(1 \times 4\)K pairs the GPU-built proof has the transcript digest of a host-built reference, repeated runs give byte-identical layer-1 and layer-2 proofs, and a layer-1 proof verifies on the host in 3.4 to 13.5\,s.
Each client's final proof is 819 to 858\,KiB and verifies in 0.95 to 1.08\,s with our Python verifier (\cref{tab:l1}), with a verification key of 103\,KiB; every final proof verified, and for \(B > 1\) each was rejected against another client's sequence.
Only Poseidon2 main proofs are proved recursively, since the check of (H5) refuses the layer-1 circuit of a BLAKE3 main proof (\cref{sec:sec-logup-limits}).

\paragraph{End to end.}
\label{sec:eval-e2e}
\begin{table}[tbp]
\centering\footnotesize
\setlength{\tabcolsep}{3.0pt}
\begin{tabular}{@{}llrrrrrrrrrrr@{}}
\toprule
& & & \multicolumn{2}{c}{Layer 1} & \multicolumn{2}{c}{Layer 2} & Final & \multicolumn{2}{c}{Recursion} & \multicolumn{3}{c}{Total} \\
\cmidrule(lr){4-5}\cmidrule(lr){6-7}\cmidrule(lr){9-10}\cmidrule(l){11-13}
Model & Shape & Main & Build & Prove & Build & Prove & layer & Median & Range & Pipeline & \(\times\) & Per seq. \\
\midrule
Qwen2.5-32B & \(1 \times 4\)K & \(109.5\) & \(8\) & \(18.2\) & \(2.8\) & \(2.8\) & \(2.6\) & \(35\) & \(34\text{--}35\) & \(144\) & \(1.32\) & \(144\) \\
 & \(2 \times 4\)K & \(172.2\) & \(9\) & \(15.9\) & \(4.8\) & \(3.2\) & \(5.5\) & \(39\) & \(38\text{--}39\) & \(211\) & \(1.22\) & \(105\) \\
 & \(4 \times 4\)K & \(284.9\) & \(13\) & \(31.0\) & \(9.9\) & \(4.2\) & \(10.9\) & \(69\) & \(67\text{--}70\) & \(354\) & \(1.24\) & \(88\) \\
 & \(1 \times 16\)K & \(461.7\) & \(22\) & \(41.0\) & \(18.7\) & \(4.8\) & \(3.7\) & \(89\) & \(85\text{--}151\) & \(551\) & \(1.19\) & \(551\) \\
Qwen3-32B & \(1 \times 4\)K & \(143.0\) & \(10\) & \(20.8\) & \(2.9\) & \(3.0\) & \(2.7\) & \(40\) & \(39\text{--}40\) & \(183\) & \(1.28\) & \(183\) \\
 & \(2 \times 4\)K & \(214.4\) & \(12\) & \(24.9\) & \(5.1\) & \(3.0\) & \(5.4\) & \(50\) & \(49\text{--}51\) & \(264\) & \(1.23\) & \(132\) \\
 & \(4 \times 4\)K & \(380.4\) & \(17\) & \(31.7\) & \(10.8\) & \(5.1\) & \(10.9\) & \(76\) & \(73\text{--}78\) & \(457\) & \(1.20\) & \(114\) \\
 & \(1 \times 16\)K & \(712.6\) & \(29\) & \(59.5\) & \(20.0\) & \(5.0\) & \(4.3\) & \(125\) & \(113\text{--}180\) & \(837\) & \(1.17\) & \(837\) \\
Qwen3-30B-A3B & \(1 \times 4\)K & \(98.9\) & \(6\) & \(13.1\) & \(2.3\) & \(2.6\) & \(2.5\) & \(27\) & \(26\text{--}27\) & \(126\) & \(1.27\) & \(126\) \\
 & \(2 \times 4\)K & \(131.7\) & \(7\) & \(15.2\) & \(3.6\) & \(4.7\) & \(5.5\) & \(36\) & \(36\text{--}37\) & \(168\) & \(1.27\) & \(84\) \\
 & \(4 \times 4\)K & \(198.2\) & \(9\) & \(16.5\) & \(7.8\) & \(4.4\) & \(10.9\) & \(49\) & \(48\text{--}49\) & \(247\) & \(1.25\) & \(62\) \\
 & \(1 \times 16\)K & \(292.9\) & \(13\) & \(25.8\) & \(8.2\) & \(4.3\) & \(2.6\) & \(54\) & \(54\) & \(347\) & \(1.18\) & \(347\) \\
\bottomrule
\end{tabular}
\caption{The per-proof pipeline (s): medians of three consecutive runs on one saved main proof in a warm process with nothing else running (the components need not add up to the recursion median).
Builds run on the GPU, proofs are warm, and the final layer covers all \(B\) clients.
Pipeline: the median main proof (\cref{tab:main}) plus the median recursion; \(\times\): over the main proof; Per seq.: over \(B\).
The first proof of a process is up to 4\,s longer per layer (9\,s for layer 1 of Qwen3-32B at \(16\)K).
The upper ends of the dense \(16\)K ranges are runs whose layer-2 build read from disk; we have not explained the slow layer 2 of Qwen3-30B-A3B at \(2 \times 4\)K.}
\label{tab:e2e}
\end{table}
The recursion takes a median of 27 to 125\,s per proof and adds 17 to 32\% to the main proof's time (\cref{tab:e2e}).
We split it into three shares, each a median over the three runs as a fraction of the median main proof.
The warm proofs of layers 1 and 2 and of the final layer for all \(B\) clients take 9.4 to 21.5\%, the layer-1 build 4.1 to 7.3\%, and the layer-2 build with the final layer's builds for all clients 2.2 to 4.5\%.
The table's final-layer column holds builds and proofs together, and the three shares need not add up to the recursion's.
With the recursion, \(4 \times 4\)K is 1.60 to 2.04 times cheaper per sequence than \(1 \times 4\)K.
In the two dense \(16\)K pairs the first run's layer-2 build read 7.4 and 8.6\,GiB of its preparation from disk (72 and 79\,s against 13 to 20\,s), since the record's cache file, the preparations (201 and 257\,GiB) and the process together exceed the host's 214\,GiB.
A client adds one final layer, 2.5 to 4.3\,s with its build, and receives 0.80 to 0.84\,MiB, against main proofs of 117 to 540\,MiB.
Besides the one-time costs of \cref{tab:l1}, the verification key's setup with the checks of (H5) takes 19 to 30\,s (304\,s for Qwen3-32B at \(16\)K) per pair, and a serving process loads the layer-1 structure (2 to 5\,s) and makes its first layer-1 build, which reads the fixed columns from the preparation (13 to 249\,s); we have not measured kernel compilation.

\paragraph{Accuracy of \texorpdfstring{\(\FO\)}{F\_O}.}
\label{sec:eval-acc}
\begin{table}[tbp]
\centering\footnotesize
\setlength{\tabcolsep}{4pt}
\begin{tabular}{@{}llrrrr@{}}
\toprule
Model & Variant & WikiText-2 ppl. & over BF16 (\%) & MMLU (\%) & GSM8K (\%) \\
\midrule
Qwen2.5-32B & BF16\(^{\dagger}\) & \(5.151\ (0.17)\) & & \(83.2\ (0.3)\) & \(88.6\ (0.9)\) \\
& FP8\(^{\dagger}\) & \(5.186\ (0.17)\) & \(+0.69\ (0.06)\) & \(83.0\ (0.3)\) & \(88.4\ (0.9)\) \\
& \(\FO\) & \(5.580\ (0.17)\) & \(+8.33\ (0.58)\) & \(81.8\ (0.3)\) & \(88.0\ (0.9)\) \\
Qwen3-32B & BF16 & \(7.444\ (0.18)\) & & \(81.8\ (0.3)\) & \(94.0\ (0.7)\) \\
& FP8 & \(7.480\ (0.18)\) & \(+0.48\ (0.04)\) & \(81.9\ (0.3)\) & \(93.7\ (0.7)\) \\
& \(\FO\) & \(7.933\ (0.19)\) & \(+6.56\ (0.16)\) & \(80.4\ (0.3)\) & \(92.2\ (0.7)\) \\
Qwen3-30B-A3B & BF16 & \(8.455\ (0.21)\) & & \(79.6\ (0.3)\) & \(92.4\ (0.7)\) \\
& FP8 & \(8.484\ (0.21)\) & \(+0.35\ (0.05)\) & \(79.3\ (0.3)\) & \(92.9\ (0.7)\) \\
& \(\FO\) & \(8.618\ (0.21)\) & \(+1.93\ (0.17)\) & \(78.0\ (0.3)\) & \(91.4\ (0.8)\) \\
\bottomrule
\end{tabular}
\caption{Accuracy of \(\FO\) against BF16 and FP8, with standard errors in parentheses (over windows, paired for the excess, binomial for the tasks).
FP8: W8A8 E4M3 with per-tensor scales and dynamic activations, simulated by quantizing and dequantizing in BF16 (measured here for the Qwen3 models). \(^{\dagger}\)~The Sable paper's values from its logged runs.
Prompts without a chat template; WikiText-2~\cite{wikitext}: 145 windows of 2{,}048 tokens; MMLU~\cite{mmlu}: 14{,}042 questions; GSM8K~\cite{gsm8k}: 1{,}319 problems (method in the text).
\(\FO\) is run with the same model files as the proofs.}
\label{tab:acc-summary}
\end{table}
MMLU is 5-shot, and the prediction is the answer letter with the largest logit at the position after the final ``Answer:''; GSM8K is 8-shot with greedy decoding, the answer is the number after the first ``\#\#\#\#'', and every run stops at the first ``Question:'' or at the token limit, 1{,}024 generated tokens for the Qwen3 models and 256 for Qwen2.5-32B.
The Qwen3 \(\FO\) runs of GSM8K and of Qwen3-30B-A3B's MMLU ran on the eight-GPU machine of \cref{sec:glm}, whose WikiText-2 predictions and per-window negative log-likelihoods were bit-identical to this machine's for both models; Qwen3-30B-A3B's GSM8K ran split over four GPUs by problem, and a split of 165 Qwen3-32B problems gave predictions and texts identical to the unsplit run.
The proofs are about \(\FO\), which differs from the BF16 model (\cref{tab:acc-summary}).
Its WikiText-2 perplexity is 8.3, 6.6 and 1.9\% above BF16's for Qwen2.5-32B, Qwen3-32B and Qwen3-30B-A3B, against 0.69, 0.48 and 0.35\% for FP8.
Its accuracy is \(1.40 \pm 0.21\), \(1.42 \pm 0.23\) and \(1.60 \pm 0.23\) points lower on MMLU and \(0.53 \pm 0.79\), \(1.82 \pm 0.68\) and \(1.06 \pm 0.71\) points lower on GSM8K (paired; the Qwen2.5-32B difference on GSM8K is within one standard error), several times the loss of the 8-bit format.
In the Sable paper's attribution for Qwen2.5-32B, 12-bit queries and keys would remove about 37\% of the excess log perplexity.
At the contexts of the proofs (72 windows of 4{,}096 and 18 of 16{,}384 tokens, paired by window) the excess perplexity is \(8.63 \pm 0.78\) and \(9.65 \pm 1.09\%\) for Qwen2.5-32B, \(6.03 \pm 0.18\) and \(6.24 \pm 0.23\%\) for Qwen3-32B, and \(1.85 \pm 0.21\) and \(2.18 \pm 0.30\%\) for Qwen3-30B-A3B.
On long books the loss is larger for the Qwen3 models: on the first 16{,}384 tokens of each of the first 32 books of the PG-19 test set with at least that many tokens, the excess perplexity is \(8.85 \pm 0.23\%\) for Qwen2.5-32B, \(9.87 \pm 0.14\%\) for Qwen3-32B and \(6.66 \pm 0.30\%\) for Qwen3-30B-A3B (paired by window).
The excess negative log-likelihood is nearly constant over the positions of a window (for Qwen3-30B-A3B between 0.058 and 0.068 nats per token in five position bands), so it depends on the text more than on the context length, and WikiText-2 understates the loss of the Qwen3 models.

\paragraph{Tests.}
The Sable paper's tests pass on our main proof.
Small models of all three families run through layer 1 with the witness of a random-token main proof built from the structure recorded from a WikiText-2 main proof, and a full small-model chain rejects a proof of the wrong statement in layer 2.
Tamper and forgery tests cover every outer layer, every pin (\cref{sec:l1-record,sec:outer}) and the commitments; other tests compare \cref{lem:prefix} with brute-force sums and check the final layer's randomness statistically (\cref{app:zk}).
Forged small memories that satisfy every constraint and balance every LogUp tuple while a read returns a value that no writer wrote are refused by the setup of every recursive layer and accepted by a control without the check of (H5) (\cref{sec:sec-logup-limits}).
At full scale the layer-1 circuit recorded from the WikiText-2 main proof verifies the random-token main proof at every pair.
Where both records were made (Qwen2.5-32B and Qwen3-30B-A3B at \(1 \times 4\)K, Qwen3-32B at \(4 \times 4\)K), they have the same structure fingerprint (\cref{sec:l1-record}).
The keys do not depend on the proof they are recorded from.
For one pair per model, Qwen2.5-32B and Qwen3-30B-A3B at \(1 \times 4\)K and Qwen3-32B at \(4 \times 4\)K, recording all three layers from a random-token main proof gives byte-identical layer-1 and layer-2 key files and the same key digest for every client as recording them from the WikiText-2 proof.
The WikiText-2 proof, proved with the keys and preparations recorded from the random-token proof, gives the same layer-1 and layer-2 proofs, byte for byte, and every client's proof verifies.

\section{GLM-5.3-Flash on Eight GPUs}
\label{sec:glm}

\paragraph{The model.}
\label{sec:glm-model}
GLM-5.3-Flash~\cite{glm53} is a mixture-of-experts model of 45 layers: 3 with linear attention and a dense MLP, 31 with linear attention and a mixture of experts, and 11 with sparse latent attention and a mixture of experts.
The linear attention is a gated delta rule~\cite{kimilinear,gdn}; the sparse attention is multi-head latent attention~\cite{deepseekv2} over the 512 pools of four keys that an indexer scores highest~\cite{dsa}; a token is routed to 8 of 288 experts next to a shared one; and four residual streams per token are mixed by doubly stochastic matrices~\cite{hyperconn,mhc}.
Its \(\FO\) adds an exact rounded division and a normalization with a free scale to the gadgets of the Sable paper and processes the sequences of a batch independently, as \cref{lem:batch} requires.
We prove it through every layer at \(1 \times 4\)K, \(4 \times 4\)K and \(1 \times 16\)K on eight RTX PRO 6000 Blackwell GPUs with two Intel Xeon 6776P processors (192 cores).

\paragraph{What changes.}
\label{sec:glm-proto}
\label{sec:glm-sound}
The head \(\hd = \texttt{GLM} \,\|\, h_{\mathrm{circ}}\) carries no policy (the prover supports greedy decoding only) and no \(C_W\): layer 1 pins the weight and table caps as constants of its key (\cref{sec:l1-record}) and layer 2 asserts the head against its own key.
The main proof runs on eight ranks, one per GPU, each proving a contiguous range of layers on its own fork of the transcript after the shared LogUp challenges; the main transcript then absorbs every fork's final state and runs one opening, which the one-GPU verifier checks.
Layer 1 is recorded by 16 workers and proved on eight ranks in the same way, and the chain has three recursive Poseidon2 layers (layers 1, 2 and 3) before the zero-knowledge final layer.
Per hash evaluation the round-by-round error is at most \(2^{-103.45}\) for the main proof, \(2^{-103.44}\) for layers 1 to 3 and \(2^{-103.87}\) for the final layer, and \cref{thm:composed}, with one more extraction, gives \(Q \cdot 2^{-101.20}\) from the unrounded terms \(2^{-103.4503} + 3 \cdot 2^{-103.4497} + 2^{-103.8767}\), besides the birthday terms and \(\epsilon_{\mathrm{cr}}\).
The final layer's term uses its logged \(D\), which the key fixes, since the key digest binds the domains' structure; the bound that the setup enforces for the final layer, \(D \le 2^{33.5}\), would give \(Q \cdot 2^{-101.12}\).
The main proof's term uses LogUp chunks of \(D \le 2^{31.07}\) after a 12-bit proof of work and dynamic LogUp sets (the expert slots and the indexer's selected pools) of \(D \le 2^{31.5}\) lookups, checked by the verifier, with the same challenges (103.45 bits).
The recursive layers' terms use a 16-bit proof of work and \(D \le 2^{35.505}\), which every layer's setup and the verifier check.
Layer 1 also pins every absorbed element of the LogUp chunk assignment and of the layout message, the parameter list that follows the statement and that the verifier compares with its own.
The other parameters are these: the commitments are those of \cref{sec:sec-pcs}; a LogUp chunk of the main proof holds up to \(2^{31} - 2^{25}\) lookups against a table of \(2^{27}\) rows; the verifier bounds every sumcheck's degree by \(2^{10}\) and its variables by 48; at \(16\)K the largest read count of one identifier in layer 1 is 49.0\% of \(p\), and the setup checks an upper bound of 92.2\% of \(p\).
A dynamic set may hold more than \(p\) lookups, so the chunk argument does not give its no-wrap bound.
Instead, each tuple's first coordinate is the row's token index, a public column, so only the 8 rows (experts) or 512 rows (pools) of one token read it, each with numerator 1 or a public 0/1 value, and at most one row writes it, with minus a Boolean multiplicity, so its net multiplicity lies in \([-1, 512]\) whatever the committed values.
At \(4 \times 4\)K and \(16\)K the recorded graph has \(2.29 \times 10^9\) nodes, more than \(p \approx 2.13 \times 10^9\), so the memory identifier is \((\mathit{node} \bmod 2^{30}, \lfloor \mathit{node} / 2^{30} \rfloor, \mathit{half})\) with the node count asserted below \(2^{32}\).
The forks are covered by \cref{lem:forks} (\cref{app:forks}), which bounds the success of a prover with \(Q\) oracle queries by \(Q \cdot \epsilon_{\mathrm{rbr}} + Q^2/p^8\) plus the commitment terms, an argument not in the literature that we list as a risk.

\paragraph{Measurements.}
\label{sec:glm-results}
\label{sec:glm-limits}
\begin{table}[tb]
\centering\footnotesize
\setlength{\tabcolsep}{4pt}
\begin{tabular}{@{}lrrr@{}}
\toprule
& \(1 \times 4\)K & \(4 \times 4\)K & \(1 \times 16\)K \\
\midrule
\multicolumn{4}{@{}l}{\emph{Per batch, warm services} (s)} \\
Main proof & \(147.0 \pm 1.0\) & \(396.3 \pm 0.6\) & \(385.0 \pm 5.2\) \\
\quad forward pass / commit & \(42.4\ /\ 15.6\) & \(64.0\ /\ 72.1\) & \(59.6\ /\ 71.7\) \\
\quad prove (forks) / opening & \(63.5\ /\ 24.1\) & \(206.8\ /\ 50.8\) & \(201.2\ /\ 49.3\) \\
Recursion & \(185.7 \pm 7.8\) & \(316.3 \pm 20.8\) & \(288.3 \pm 7.4\) \\
\quad read main proof & \(12.0\) & \(19.1\) & \(18.8\) \\
\quad layer-1 build / proof & \(96.3\ /\ 51.7\) & \(107.0\ /\ 115.0\) & \(104.0\ /\ 106.0\) \\
\quad layer 2 / layer 3 & \(9.6\ /\ 3.5\) & \(24.0\ /\ 3.1\) & \(26.4\ /\ 2.8\) \\
\quad final layer / verify, per client & \(2.1\ /\ 0.9\) & \(2.4\ /\ 1.0\) & \(2.3\ /\ 1.0\) \\
Pipeline (sum of the means) & \(333\) & \(713\) & \(673\) \\
\addlinespace[2pt]
\multicolumn{4}{@{}l}{\emph{Sizes}} \\
Main / layer-1 proof (MiB) & \(1{,}100\ /\ 46.75\) & \(1{,}449\ /\ 118.00\) & \(1{,}449\ /\ 117.98\) \\
Final proof per client (KiB) & \(750\) & \(758\) & \(758\) \\
Layer-1 cells (G) & \(102.6\) & \(169.3\) & \(169.3\) \\
\addlinespace[2pt]
\multicolumn{4}{@{}l}{\emph{Once per process} (s, except peak)} \\
Main service warm-up batch & \(155\) & \(471\) & \(403\) \\
Recursion warm-up batch & \(1{,}629\) & \(3{,}192\) & \(2{,}896\) \\
\quad of which cold layer-1 build & \(805\) & \(1{,}584\) & \(1{,}328\) \\
Recursion peak memory (GiB) & \(584\) & \(1{,}295\) & \(1{,}295\) \\
\addlinespace[2pt]
\multicolumn{4}{@{}l}{\emph{Once per shape}} \\
Layer-1 record: workers / merge (min) & \(14\ /\ 33\) & \(25\ /\ 59\) & \(26\ /\ 61\) \\
Preparation (min) & \(29\) & \(48\) & \(55\) \\
Layer-1 first build / setup (s) & \(723\ /\ 608.8\) & \(968\ /\ 1{,}017.1\) & \(796\ /\ 970.7\) \\
Layer-2 record / first build / setup (s) & \(211\ /\ 105\ /\ 8.0\) & \(694\ /\ 344\ /\ 17.2\) & \(712\ /\ 323\ /\ 16.9\) \\
\bottomrule
\end{tabular}
\caption{GLM-5.3-Flash on eight GPUs, all 45 layers, Poseidon2 main proof.
Per batch: mean \(\pm\) sample standard deviation over three batches at different WikiText-2 offsets after a warm-up batch in the same process (sub-rows: means); the forward pass includes loading the cached calibration, and at \(1 \times 4\)K the commit time is the part after it.
Recursion: from reading the main proof to the last client's verified final proof; its sub-rows are the separately timed steps, with the final layer and the client's check counted once per client, and the other steps of a batch, which are not timed on their own, take the remaining 10 to 35\,s.
Once per process: the warm-up batches, excluded from the means, and the recursion process's largest resident memory, which holds the state of more than one batch.
Once per shape: the peak host memory is 365, 597 and 735\,GiB for the record, 519, 829 and 829\,GiB for the preparation and 671, 989 and 974\,GiB for layer 1's first build; the layer-1 setup includes the checks of (H5).}
\label{tab:glm-main}
\end{table}
A main-proof service and then a recursion service, one process per shape, each prove a warm-up batch and three measured batches (\cref{tab:glm-main}).
A main proof takes 147\,s at \(1 \times 4\)K and 385 to 396\,s at the larger shapes, which have the same domain sizes (16{,}384 token rows; the indexer's pools are global).
The recursion takes 1.26, 0.80 and 0.75 times the main proof's time, against 17 to 32\% for the Qwen models (\cref{tab:e2e}), since layer 1 has 102.6 and 169.3 billion cells against 10 to 52 billion (\cref{tab:l1}); the pipeline takes 178\,s per sequence at \(4 \times 4\)K.
All final proofs verify, at \(4 \times 4\)K each is rejected against another client's sequence, and at every shape the circuit recorded from one WikiText-2 window proves the main proof of another.
The prover refuses some inputs that are not natural text, and we found two at \(1 \times 4\)K.
For \(4{,}096\) uniformly random token ids, a wrap-free bound check in the first linear-attention layer stops the prover: the decay-logit shift reaches 23 against a bound of 18 on rows whose decay activations are tiny.
For one common token repeated \(4{,}096\) times, a quantization exponent in a latent-attention layer exceeds its range.
A repeated rare token, a cycle of 16 common words and a source file are provable, and on these and the WikiText-2 windows the tightest linear-attention check keeps a margin of 4.
The refusals come before any proof is made, so they limit completeness only.
A restarted recursion process pays the warm-up batch again, and the malicious-prover harness of \cref{app:faithful} has run on a small GLM model (two ranks) only.

\paragraph{Accuracy.}
Against the released FP8 checkpoint with its block scales, served in SGLang~\cite{sglang}, \(\FO\) scores 85.8 against 87.4\% on MMLU and 87.6 against 90.8\% on GSM8K (sign-test p-values \(4.5 \times 10^{-18}\) and \(6.6 \times 10^{-5}\)), and its WikiText-2 perplexity is 3.81\% higher (3.598 against 3.466; 95\% interval 3.25 to 4.38\%), with the protocols of \cref{tab:acc-summary} (141 windows, up to 256 generated tokens).
Against the BF16 dequantization and simulated SmoothQuant INT8~\cite{smoothquant} the losses are 1.59 and 1.66 points on MMLU, 3.26 and 2.50 points on GSM8K and 4.06 and 3.97\% in perplexity; the GSM8K loss against BF16 exceeds the Qwen models' 0.53 to 1.82 points.

\section{Related Work}
\label{sec:related}

\paragraph{Proofs of neural-network inference.}
\Cref{tab:related} compares the systems that report proofs of language-model inference, with each source's own numbers and hardware.
zkCNN~\cite{zkcnn} and zkLLM~\cite{zkllm} prove inference with sumcheck and GKR and are zero-knowledge for the weights; zkGPT~\cite{zkgpt} proves GPT-2 on a CPU without zero knowledge in its reported proofs.
Circuit compilers~\cite{zkml,ezkl,zkpytorch,zktorch} inherit the zero knowledge of their back ends; zkPyTorch reports 150\,s per token of Llama-3 inference.
Remainder~\cite{remainder}, Mystique~\cite{mystique}, zkDL~\cite{zkdl} and Artemis~\cite{artemis} address decision forests, conversions for private models, training and commit-and-prove; in Sable the weights are columns of the proof's own commitment, so no separate consistency proof arises.
Sable~\cite{sable} proves bit-exact inference of 32-billion-parameter models with a constraint system that never wraps modulo a 31-bit prime, without zero knowledge.
FlashProve~\cite{flashprove,flashproveblog} is the closest system.
It proves batches of up to 64 requests of a 400B mixture-of-experts model (4-bit integer weights) on one H100, opens a hiding weight commitment once per batch, and gives each client its own part of the proof with a shared part, which hide the weights, the trace and the other requests; link proofs let one commitment serve about 16 million proofs~\cite{flashproveblog}.
Its prover processes every token of a 1{,}024-token window, and its measured proofs check one token per request, the token following the prompt, one of the window's 1{,}024 tokens; checking every token of the reply instead did not change its speed (39.1 checked tokens per second).
Its verifier is specified in Lean, with soundness and, for one request per proof, zero knowledge proved there.
Its proving takes about 70 to 95 times vLLM's FP8 prefill GPU time.
Attestable~\cite{attestable} reports, without a published proof system or soundness analysis, a 31B dense model at our \(1 \times 16\)K and \(4 \times 4\)K shapes at 53 and 77 tokens per second on one H100; at those shapes our dense 32B pipelines prove 16{,}384 positions in 354 to 837\,s (\cref{tab:e2e}), 20 to 46 positions per second on one RTX PRO 6000.
Both systems prove the whole context, and they differ in four ways.
First, FlashProve hides the weights, a stronger property than zk-Sable's: zk-Sable keeps the weights public, and its weight commitment is not hiding.
Second, FlashProve gets through about 110 context positions per second of a 400B mixture-of-experts model on one H100 (24 requests of 1{,}024 tokens in 223\,s), and zk-Sable proves 20 to 66 positions per second of 30B to 32B models on one RTX PRO 6000 (\cref{tab:e2e}), at 4K and 16K tokens of context.
Third, zk-Sable compresses each client's proof by recursion through a verifier recorded into its own proof system, to about 0.8\,MiB verified in about 1\,s, against FlashProve's 18.8\,MB per request, after a one-time download of 6.24\,MB, verified in 17\,s.
Fourth, zk-Sable costs 134 to 708 times SGLang's FP8 serving time on the same GPU model (\cref{sec:discussion}), against FlashProve's reported 70 to 95 times vLLM's FP8 prefill GPU time on a different baseline.
Proving Sable's verifier in a general-purpose zkVM, which we have not measured, would pay for an emulated instruction set around every field operation and hash.

\begin{table*}[t]
\centering\footnotesize
\setlength{\tabcolsep}{3pt}
\resizebox{\textwidth}{!}{%
\begin{tabular}{@{}lllllll@{}}
\toprule
System & Model & What is hidden & Prove & Proof & Verify & Hardware \\
\midrule
zk-Sable (ours) & Qwen 32B, 30B-A3B; \(\le 4\) seq. of 4K or one of 16K & other sequences; weights public & 126--837\,s per batch & 819--858\,KiB & 0.95--1.08\,s & one RTX PRO 6000 \\
Sable~\cite{sable} & same & nothing & 85--669\,s & 106--477\,MiB & 19--56\,s & one RTX PRO 6000 \\
zkLLM~\cite{zkllm} & Llama-2-13B, 2{,}048 tokens & weights & 803\,s + 986\,s commit & 188\,kB & 3.95\,s & A100 40\,GB, 12 cores \\
zkGPT~\cite{zkgpt} & GPT-2 & nothing as measured & 21.8\,s & 101\,kB & 0.35\,s & 16-core Xeon \\
ZKML~\cite{zkml} & distilled GPT-2, 81M & weights & 3{,}652\,s & 28\,kB & 18.7\,s & 128 vCPUs \\
DeepProve~\cite{deepproverepo} & Gemma 3 1B, 512 tokens & nothing described & 18.95\,min & 21.7\,MiB & 4.3\,s & 24-core EPYC \\
FlashProve~\cite{flashprove} & Llama 4 Maverick (400B MoE), 1{,}024 tokens, one token checked & weights, trace, other requests & 223\,s per 24 requests & 18.8\,MB & 17\,s (24 threads) & H100 \\
Attestable~\cite{attestable} & Gemma 4 31B, 1\(\times\)16K, 4\(\times\)4K & weights (claimed) & 53--77 tokens/s & 4.35--7.92\,MiB & 0.16--0.65\,s & H100 \\
\bottomrule
\end{tabular}}
\caption{Reported proofs of language-model inference, as each source states them, in its units (FlashProve and Attestable: company reports; Attestable publishes no proof system or soundness analysis and claims to hide the weights without stating what else is hidden; DeepProve: its repository's benchmark).  zk-Sable's prove time is the per-proof pipeline of \cref{tab:e2e}, main proof included.  Sable row: the Sable paper's figures, with its parameters; with ours the main proofs are 117 to 540\,MiB (\cref{tab:main}).}
\label{tab:related}
\end{table*}

\paragraph{Recursion.}
Incrementally verifiable computation~\cite{valiant,bctv14} proves a verifier inside a proof; Fractal~\cite{fractal} and Plonky2~\cite{plonky2} do so with transparent hash-based arguments, as we do, while our verifier is a large multilinear argument whose cost comes as much from its algebra as from hashing.
Folding schemes~\cite{nova,hypernova} recurse with a few group scalar multiplications per step, under discrete-logarithm assumptions.
zkVM stacks wrap their last STARK in a pairing-based SNARK over BN254, Groth16~\cite{groth16} or PLONK~\cite{plonk}, after a recursive step that hashes with Poseidon over BN254's scalar field~\cite{risc0recursion}.
Such a wrap would shrink the client's proof to 128 to 256 bytes, but needs a trusted setup, is not post-quantum, would emulate our 31-bit field and BLAKE3 in non-native arithmetic, and adds pairing-based knowledge assumptions, so we leave it to deployments that need on-chain verification.
Recursion with a concrete hash in the circuit is heuristic~\cite{gk03}; for FRI-based arguments the Fiat--Shamir transform is analyzed in the random-oracle model in~\cite{bgkttz23}.

\paragraph{Zero-knowledge sumcheck and commitments.}
Libra~\cite{libra} masks a sumcheck with a random low-degree polynomial whose sum is sent first, and Chiesa, Forbes and Spooner~\cite{cfs} with a committed masking polynomial; we use Libra's sum of univariates.
Hiding variants of FRI and STARKs add random codeword or trace entries so that opened positions are uniform; Hab\"ock and Al Kindi~\cite{haboeck24zk} analyze how many are needed.
BaseFold~\cite{basefold} over a small field with extension challenges has two pitfalls for hiding: a fold's leaf pairs reveal the even and odd parts of the message separately, and a base-field mask folded with an extension challenge can be separated from the data entrywise; our final layer avoids both with random halves, an extension-valued randomizer and an opening at a single point.
Plonky3~\cite{plonky3} instantiates Poseidon2~\cite{poseidon2} over KoalaBear with our parameters; the indifferentiability of its sponge from a random oracle, for an ideal permutation, is the classical sponge result~\cite{bdpv08,bdpv11}.

\section{Discussion}
\label{sec:discussion}

\paragraph{Simpler alternatives.}
For an open-weight model several simpler designs suffice in their settings, where our construction is unnecessary.
Server signatures give attribution without integrity; a trusted service that checks the batch's Sable proof and signs an attestation per client gives integrity but sees every client's prompt and reply.
A client alone in its batch needs no zero knowledge, since the trace is a function of its own sequence and the public weights.
For such a client, layers 1 and 2 alone compress its proof to 1.36 to 1.43\,MiB at \(1 \times 4\)K, at 141, 180 and 123\,s per sequence for Qwen2.5-32B, Qwen3-32B and Qwen3-30B-A3B (\cref{tab:e2e} without the final layer); zero knowledge buys batching, at 88, 114 and 62\,s per sequence at \(4 \times 4\)K.
A client with the weights and a GPU can recompute a signed reply if the server's kernels are batch-invariant and bit-exact; with common serving stacks, repeated greedy runs can differ~\cite{he2025nondeterminism}.
Refereed delegation~\cite{crr11} and activation hashing~\cite{toploc} give no proof that a client can check alone.
A GPU trusted execution environment gives integrity and privacy, also of closed weights, under trust in the vendors' hardware and attestation, with throughput losses from about 0 to 7\% on Hopper GPUs~\cite{zhu2024cchopper} to 11 to 22\% for a 31B model on one Blackwell GPU~\cite{tinfoilcc}.
zk-Sable is for the remaining case: a service that batches different clients' sequences, whose clients have no weights or GPU, trust no hardware vendor and want a short proof that a third party can check later.

\paragraph{Limitations.}
Serving is far cheaper than proving on the same hardware.
We served with SGLang 0.5.21 on one RTX PRO 6000 Blackwell per run (the eight-GPU machine of \cref{sec:glm}), with batches of random token ids of each proved shape (\(B\) requests, prompts of \(S - 15\) tokens) and 16 generated tokens, and report the median of five runs; FP8 is each Qwen3 model's released FP8 checkpoint and SGLang's online FP8 quantization for Qwen2.5-32B, both of which differ from the simulated per-tensor FP8 of \cref{tab:acc-summary}.
A batch of each proved shape is served in 0.18 to 4.4\,s, and the pipeline of \cref{tab:e2e} takes 134 to 271 times as long as FP8 serving for the dense models (96 to 189 times BF16 serving) and 521 to 708 times for Qwen3-30B-A3B (369 to 527 times BF16), whose about 3B active parameters serve fast.
Except for Qwen3-32B in FP8, these serving runs shared the host with one or two other serving runs on separate GPUs, which can only lengthen the serving times and so understate the ratios.
\(\FO\) has no attention mask, so a batch combines at most four requests at \(4\)K tokens whose prompts have one length and whose replies end at one length; real traffic needs length buckets.
The GLM prover refuses some inputs that are not natural text, among them uniformly random token ids and a long run of one common token (\cref{sec:glm}), so its completeness is shown only on the text and code that we measured.
The reply itself ships at serving latency, and a client's proof arrives once its batch has filled and the pipeline has run, the main proof plus the recursion, 126 to 837\,s per batch in \cref{tab:e2e}.
Every shape needs its own record, preparation and keys, with one final key per client index, at the one-time costs of \cref{sec:eval-l1}: up to 116 minutes for the layer-1 record and 51 for the preparation, with up to 165\,GiB of host memory.
Sampling needs per-sequence seeds bound in each sequence commitment, a change to the main proof's statement checks.
The client statement binds no server identity, time or request, and the batch nonce is not part of it, so a proof can be presented again; a server signature over \(X_q\), a time and a request identifier adds attribution.
A client-chosen nonce absorbed into \(\sqc\) would show freshness against the client's own request, and a client-chosen blinding value absorbed there would stop a holder of a proof from confirming a guess of the prompt and reply; both change the sequence commitment's format.
The registry of key digests is not built, and the client verifier is a Python program.
Closed weights need a hiding \(C_W\), a one-time range proof of the committed weights (about \(3.4 \times 10^{10}\) range lookups for Qwen2.5-32B~\cite{sable}) and a registry entry from the model owner; salting the weight trees changes the main proof's weight commitment and hence layer 1's record, while the outer layers and the final layer stay as they are.
Two assumptions separate our theorems from an unconditional proof.
The first is faithful circuits (\cref{ass:faithful}), which the recorder's refusals, the coverage check, cross-proof records and a malicious-prover test on small models support but do not prove; the second is the Fiat--Shamir heuristic for the main proof and layers 1 and 2 (\cref{ass:fs}).
The GLM chain also rests on our argument for forked transcripts (\cref{sec:glm}), and zero knowledge needs none of these.

\section{Conclusion}

zk-Sable turns a bit-exact proof of LLM inference, too large and too revealing for anyone but an auditor, into a zero-knowledge proof of about 0.8\,MiB for each client of a batch, using Sable's own primitives, a recorded verifier and three layers, for three models of different architectures at every measured shape and for GLM-5.3-Flash on eight GPUs.

\section*{Availability}
The provers and verifiers of both pipelines (the three Qwen models on one GPU and GLM-5.3-Flash on eight), the recorder of the recursive layers, the setup checks, the tests (including the malicious-prover harness), design notes, the measurement scripts and their logs are released with this paper at \url{https://github.com/moonmath-ai/Sable}.
The tables of \cref{sec:eval} are generated from those logs by the released scripts.

\section*{Acknowledgements}
We thank Omer Shlomovits, Miki Asa, Karthik Inbasekar and Suyash Bagad for useful discussions and comments.

\bibliographystyle{alpha}
\bibliography{refs}

\newcommand{\etalchar}[1]{$^{#1}$}
\begin{thebibliography}{BSCTV14}

\bibitem[ABM23]{abm23}
Tomer Ashur, Thomas Buschman, and Mohammad Mahzoun.
\newblock Algebraic cryptanalysis of {HADES} design strategy: Application to
  {POSEIDON} and {Poseidon2}.
\newblock Cryptology {ePrint} Archive, Paper 2023/537, 2023.

\bibitem[ACC{\etalchar{+}}26]{remainder}
Makis Arsenis, Ryan Cao, Nick Cosby, Vishruti Ganesh, Ende Shen, Daniel Shorr,
  and Benjamin Wilson.
\newblock Scaling intelligence: Verifiable decision forest inference with
  {Remainder}.
\newblock Cryptology {ePrint} Archive, Paper 2026/1038, 2026.
\newblock First published on GitHub, March 2024.

\bibitem[{Ant}26]{flashprove}
{Anthropic}.
\newblock {FlashProve}: Hash-based proofs of {LLM} inference at 400 billion
  parameters.
\newblock Technical paper and software, version 0.16.0,
  \url{https://github.com/anthropics/FlashProve}, 2026.

\bibitem[{Att}26]{attestable}
{Attestable}.
\newblock Proving {LLMs} at scale.
\newblock \url{https://attestable.com/blog/proving-llms-scale}, 2026.
\newblock Company blog, accessed November 2026.

\bibitem[BBLP22]{bblp22}
Augustin Bariant, Cl{\'e}mence Bouvier, Ga{\"e}tan Leurent, and L{\'e}o Perrin.
\newblock Algebraic attacks against some arithmetization-oriented primitives.
\newblock {\em IACR Transactions on Symmetric Cryptology}, 2022(3), 2022.

\bibitem[BDPV08]{bdpv08}
Guido Bertoni, Joan Daemen, Micha{\"e}l Peeters, and Gilles {Van Assche}.
\newblock On the indifferentiability of the sponge construction.
\newblock In {\em Advances in Cryptology (EUROCRYPT)}, 2008.

\bibitem[BDPV11]{bdpv11}
Guido Bertoni, Joan Daemen, Micha{\"e}l Peeters, and Gilles {Van Assche}.
\newblock Duplexing the sponge: Single-pass authenticated encryption and other
  applications.
\newblock In {\em Selected Areas in Cryptography (SAC)}, 2011.

\bibitem[Ber08]{chacha}
Daniel~J. Bernstein.
\newblock {ChaCha}, a variant of {Salsa20}, 2008.
\newblock Workshop Record of SASC 2008.

\bibitem[BGK{\etalchar{+}}23]{bgkttz23}
Alexander~R. Block, Albert Garreta, Jonathan Katz, Justin Thaler,
  Pratyush~Ranjan Tiwari, and Micha{\l} Zaj{\c{a}}c.
\newblock {Fiat-Shamir} security of {FRI} and related {SNARKs}.
\newblock In {\em Advances in Cryptology (ASIACRYPT)}, 2023.

\bibitem[BSCI{\etalchar{+}}23]{bciks23}
Eli Ben-Sasson, Dan Carmon, Yuval Ishai, Swastik Kopparty, and Shubhangi Saraf.
\newblock Proximity gaps for {Reed-Solomon} codes.
\newblock {\em Journal of the ACM}, 70(5), 2023.
\newblock Theorem numbers as in the full version, Cryptology {ePrint} Archive,
  Report 2020/654; Theorem 4.1 is also Theorem~1 of~\cite{dg25}.

\bibitem[BSCS16]{bcs16}
Eli Ben-Sasson, Alessandro Chiesa, and Nicholas Spooner.
\newblock Interactive oracle proofs.
\newblock In {\em Theory of Cryptography Conference (TCC)}, 2016.

\bibitem[BSCTV14]{bctv14}
Eli Ben-Sasson, Alessandro Chiesa, Eran Tromer, and Madars Virza.
\newblock Scalable zero knowledge via cycles of elliptic curves.
\newblock In {\em Advances in Cryptology (CRYPTO)}, 2014.

\bibitem[CCG{\etalchar{+}}23]{aro}
Megan Chen, Alessandro Chiesa, Tom Gur, Jack O'Connor, and Nicholas Spooner.
\newblock Proof-carrying data from arithmetized random oracles.
\newblock In {\em EUROCRYPT}, 2023.

\bibitem[CCH{\etalchar{+}}19]{rbr}
Ran Canetti, Yilei Chen, Justin Holmgren, Alex Lombardi, Guy~N. Rothblum,
  Ron~D. Rothblum, and Daniel Wichs.
\newblock {Fiat-Shamir}: From practice to theory.
\newblock In {\em ACM Symposium on Theory of Computing (STOC)}, 2019.

\bibitem[CFS17]{cfs}
Alessandro Chiesa, Michael~A. Forbes, and Nicholas Spooner.
\newblock A zero knowledge sumcheck and its applications.
\newblock Cryptology ePrint Archive, Paper 2017/305, 2017.

\bibitem[CKB{\etalchar{+}}21]{gsm8k}
Karl Cobbe, Vineet Kosaraju, Mohammad Bavarian, Mark Chen, Heewoo Jun, Lukasz
  Kaiser, Matthias Plappert, Jerry Tworek, Jacob Hilton, Reiichiro Nakano,
  Christopher Hesse, and John Schulman.
\newblock Training verifiers to solve math word problems.
\newblock arXiv:2110.14168, 2021.

\bibitem[CMS19]{cms19}
Alessandro Chiesa, Peter Manohar, and Nicholas Spooner.
\newblock Succinct arguments in the quantum random oracle model.
\newblock In {\em Theory of Cryptography Conference (TCC)}, 2019.

\bibitem[COS20]{fractal}
Alessandro Chiesa, Dev Ojha, and Nicholas Spooner.
\newblock Fractal: Post-quantum and transparent recursive proofs from
  holography.
\newblock In {\em Advances in Cryptology (EUROCRYPT)}, 2020.

\bibitem[CRR11]{crr11}
Ran Canetti, Ben Riva, and Guy~N. Rothblum.
\newblock Practical delegation of computation using multiple servers.
\newblock In {\em ACM Conference on Computer and Communications Security
  (CCS)}, pages 445--454, 2011.

\bibitem[CTK25]{zktorch}
Bing-Jyue Chen, Lilia Tang, and Daniel Kang.
\newblock {ZKTorch}: Compiling {ML} inference to zero-knowledge proofs via
  parallel proof accumulation.
\newblock arXiv:2507.07031, 2025.

\bibitem[CWSK24]{zkml}
Bing-Jyue Chen, Suppakit Waiwitlikhit, Ion Stoica, and Daniel Kang.
\newblock {ZKML}: An optimizing system for {ML} inference in zero-knowledge
  proofs.
\newblock In {\em European Conference on Computer Systems (EuroSys)}, pages
  560--574, 2024.

\bibitem[CY24]{cy24}
Alessandro Chiesa and Eylon Yogev.
\newblock {\em Building Cryptographic Proofs from Hash Functions}.
\newblock 2024.
\newblock \url{https://snargsbook.org}.

\bibitem[{Dee}24]{deepseekv2}
{DeepSeek-AI}.
\newblock {DeepSeek-V2}: A strong, economical, and efficient mixture-of-experts
  language model.
\newblock arXiv:2405.04434, 2024.

\bibitem[{Dee}25]{dsa}
{DeepSeek-AI}.
\newblock {DeepSeek-V3.2-Exp}: Boosting long-context efficiency with {DeepSeek}
  sparse attention.
\newblock Technical report,
  \url{https://github.com/deepseek-ai/DeepSeek-V3.2-Exp}, 2025.

\bibitem[DG25]{dg25}
Benjamin~E. Diamond and Angus Gruen.
\newblock Proximity gaps in interleaved codes.
\newblock {\em IACR Communications in Cryptology}, 1(4), 2025.
\newblock Theorem numbers refer to this version; Cryptology {ePrint} Archive,
  Paper 2024/1351, numbers them Thm.~2.2, 3.1, 3.6 and Cor.~3.7.

\bibitem[DP24]{dp24fri}
Benjamin~E. Diamond and Jim Posen.
\newblock Polylogarithmic proofs for multilinears over binary towers.
\newblock Cryptology {ePrint} Archive, Paper 2024/504, 2024.

\bibitem[FKMV12]{fkmv12}
Sebastian Faust, Markulf Kohlweiss, Giorgia~Azzurra Marson, and Daniele
  Venturi.
\newblock On the non-malleability of the {Fiat-Shamir} transform.
\newblock In {\em Progress in Cryptology (INDOCRYPT)}, 2012.

\bibitem[FS86]{fiatshamir}
Amos Fiat and Adi Shamir.
\newblock How to prove yourself: Practical solutions to identification and
  signature problems.
\newblock In {\em Advances in Cryptology (CRYPTO)}, 1986.

\bibitem[GK03]{gk03}
Shafi Goldwasser and Yael~Tauman Kalai.
\newblock On the (in)security of the {Fiat-Shamir} paradigm.
\newblock In {\em IEEE Symposium on Foundations of Computer Science (FOCS)},
  2003.

\bibitem[GKR25]{gkr25}
Lorenzo Grassi, Katharina Koschatko, and Christian Rechberger.
\newblock {Poseidon} and {Neptune}: {Gr\"obner} basis cryptanalysis exploiting
  subspace trails.
\newblock {\em IACR Transactions on Symmetric Cryptology}, 2025.
\newblock Cryptology {ePrint} Archive, Paper 2025/954.

\bibitem[GKS23]{poseidon2}
Lorenzo Grassi, Dmitry Khovratovich, and Markus Schofnegger.
\newblock {Poseidon2}: A faster version of the {Poseidon} hash function.
\newblock In {\em Progress in Cryptology (AFRICACRYPT)}, 2023.

\bibitem[Gro16]{groth16}
Jens Groth.
\newblock On the size of pairing-based non-interactive arguments.
\newblock In {\em Advances in Cryptology (EUROCRYPT)}, 2016.
\newblock Cryptology {ePrint} Archive, Paper 2016/260.

\bibitem[GWC19]{plonk}
Ariel Gabizon, Zachary~J. Williamson, and Oana Ciobotaru.
\newblock {PLONK}: Permutations over {Lagrange}-bases for oecumenical
  noninteractive arguments of knowledge.
\newblock Cryptology {ePrint} Archive, Paper 2019/953, 2019.

\bibitem[Hab22]{logup}
Ulrich Hab{\"o}ck.
\newblock Multivariate lookups based on logarithmic derivatives.
\newblock Cryptology ePrint Archive, Paper 2022/1530, 2022.

\bibitem[HBB{\etalchar{+}}21]{mmlu}
Dan Hendrycks, Collin Burns, Steven Basart, Andy Zou, Mantas Mazeika, Dawn
  Song, and Jacob Steinhardt.
\newblock Measuring massive multitask language understanding.
\newblock In {\em International Conference on Learning Representations (ICLR)},
  2021.

\bibitem[HK24]{haboeck24zk}
Ulrich Hab{\"o}ck and Al~Kindi.
\newblock A note on adding zero-knowledge to {STARKs}.
\newblock Cryptology ePrint Archive, Paper 2024/1037, 2024.

\bibitem[HT25]{he2025nondeterminism}
Horace He and {Thinking Machines Lab}.
\newblock Defeating nondeterminism in {LLM} inference.
\newblock Thinking Machines Lab: Connectionism, September 2025.

\bibitem[{Kim}25]{kimilinear}
{Kimi Team}.
\newblock {Kimi Linear}: An expressive, efficient attention architecture.
\newblock arXiv:2510.26692, 2025.

\bibitem[KRS25]{krs25}
Dmitry Khovratovich, Ron~D. Rothblum, and Lev Soukhanov.
\newblock How to prove false statements: Practical attacks on {Fiat-Shamir}.
\newblock In {\em Advances in Cryptology (CRYPTO)}, 2025.
\newblock Cryptology {ePrint} Archive, Paper 2025/118.

\bibitem[KS24]{hypernova}
Abhiram Kothapalli and Srinath Setty.
\newblock {HyperNova}: Recursive arguments for customizable constraint systems.
\newblock In {\em Advances in Cryptology (CRYPTO)}, 2024.
\newblock Cryptology {ePrint} Archive, Paper 2023/573.

\bibitem[KST22]{nova}
Abhiram Kothapalli, Srinath Setty, and Ioanna Tzialla.
\newblock Nova: Recursive zero-knowledge arguments from folding schemes.
\newblock In {\em Advances in Cryptology (CRYPTO)}, 2022.
\newblock Cryptology {ePrint} Archive, Paper 2021/370.

\bibitem[{Lag}26]{deepproverepo}
{Lagrange Labs}.
\newblock {DeepProve}: Zero-knowledge proof system for neural network
  inference.
\newblock \url{https://github.com/Lagrange-Labs/deep-prove}, commit 9d1a53e,
  2026.

\bibitem[LFKN92]{lfkn}
Carsten Lund, Lance Fortnow, Howard Karloff, and Noam Nisan.
\newblock Algebraic methods for interactive proof systems.
\newblock {\em Journal of the ACM}, 39(4):859--868, 1992.

\bibitem[LVA{\etalchar{+}}24]{artemis}
Hidde Lycklama, Alexander Viand, Nikolay Avramov, Nicolas K{\"u}chler, and
  Anwar Hithnawi.
\newblock Artemis: Efficient commit-and-prove {SNARKs} for {zkML}.
\newblock arXiv:2409.12055, 2024.

\bibitem[LXZ21]{zkcnn}
Tianyi Liu, Xiang Xie, and Yupeng Zhang.
\newblock {zkCNN}: Zero knowledge proofs for convolutional neural network
  predictions and accuracy.
\newblock In {\em ACM Conference on Computer and Communications Security
  (CCS)}, pages 2968--2985, 2021.

\bibitem[MXBS17]{wikitext}
Stephen Merity, Caiming Xiong, James Bradbury, and Richard Socher.
\newblock Pointer sentinel mixture models.
\newblock In {\em International Conference on Learning Representations (ICLR)},
  2017.

\bibitem[OFP{\etalchar{+}}25]{toploc}
Jack~Min Ong, Matthew~Di Ferrante, Aaron Pazdera, Ryan Garner, Sami Jaghouar,
  Manveer Basra, Max Ryabinin, and Johannes Hagemann.
\newblock {TOPLOC}: A locality sensitive hashing scheme for trustless
  verifiable inference.
\newblock In {\em International Conference on Machine Learning (ICML)}, volume
  267 of {\em Proceedings of Machine Learning Research}, pages 47196--47211,
  2025.
\newblock arXiv:2501.16007.

\bibitem[{Pol}22]{plonky2}
{Polygon Zero Team}.
\newblock Plonky2: Fast recursive arguments with {PLONK} and {FRI}.
\newblock
  \url{https://github.com/0xPolygonZero/plonky2/blob/main/plonky2/plonky2.pdf},
  2022.

\bibitem[{Pol}24]{plonky3}
{Polygon Zero}.
\newblock Plonky3: a toolkit for polynomial {IOP}s.
\newblock \url{https://github.com/Plonky3/Plonky3}, 2024.

\bibitem[QSL{\etalchar{+}}25]{zkgpt}
Wenjie Qu, Yijun Sun, Xuanming Liu, Tao Lu, Yanpei Guo, Kai Chen, and Jiaheng
  Zhang.
\newblock {zkGPT}: An efficient non-interactive zero-knowledge proof framework
  for {LLM} inference.
\newblock In {\em USENIX Security Symposium}, pages 2045--2063, 2025.

\bibitem[RAC{\etalchar{+}}26]{flashproveblog}
Roy Rinberg, Alex Allain, Alessandro Chiesa, Miranda Christ, Rahul Dalal,
  Giacomo Fenzi, Ben Mayer, and Guy Weissenberg.
\newblock Progress on provable inference for large language models.
\newblock Anthropic research blog,
  \url{https://www.anthropic.com/research/provable-inference}, November 2026.

\bibitem[{RIS}26]{risc0recursion}
{RISC Zero}.
\newblock Recursive proving.
\newblock RISC Zero Developer Docs,
  \url{https://dev.risczero.com/api/recursion}, 2026.
\newblock Accessed November 2026.

\bibitem[SBLZ23]{zkdl}
Haochen Sun, Tonghe Bai, Jason Li, and Hongyang Zhang.
\newblock {zkDL}: Efficient zero-knowledge proofs of deep learning training.
\newblock arXiv:2307.16273, 2023.

\bibitem[SLZ24]{zkllm}
Haochen Sun, Jason Li, and Hongyang Zhang.
\newblock {zkLLM}: Zero knowledge proofs for large language models.
\newblock In {\em ACM Conference on Computer and Communications Security
  (CCS)}, pages 4405--4419, 2024.

\bibitem[Sol26]{sable}
Tomer Solberg.
\newblock Sable: A small-field sumcheck argument for bit-exact inference of
  large language models.
\newblock arXiv:2611.14083, and \url{https://github.com/moonmath-ai/Sable},
  2026.

\bibitem[Val08]{valiant}
Paul Valiant.
\newblock Incrementally verifiable computation or proofs of knowledge imply
  time/space efficiency.
\newblock In {\em Theory of Cryptography Conference (TCC)}, 2008.

\bibitem[VD26]{tinfoilcc}
Tanya Verma and Jules Drean.
\newblock The overhead of confidential computing.
\newblock Tinfoil blog,
  \url{https://tinfoil.sh/blog/2026-06-23-confidential-computing-overhead},
  2026.
\newblock Accessed November 2026.

\bibitem[WYX{\etalchar{+}}21]{mystique}
Chenkai Weng, Kang Yang, Xiang Xie, Jonathan Katz, and Xiao Wang.
\newblock Mystique: Efficient conversions for zero-knowledge proofs with
  applications to machine learning.
\newblock In {\em USENIX Security Symposium}, pages 501--518, 2021.

\bibitem[XLF{\etalchar{+}}25]{zkpytorch}
Tiancheng Xie, Tao Lu, Zhiyong Fang, Siqi Wang, Zhenfei Zhang, Yongzheng Jia,
  Dawn Song, and Jiaheng Zhang.
\newblock {zkPyTorch}: A hierarchical optimized compiler for zero-knowledge
  machine learning.
\newblock Cryptology {ePrint} Archive, Paper 2025/535, 2025.

\bibitem[XLS{\etalchar{+}}23]{smoothquant}
Guangxuan Xiao, Ji~Lin, Mickael Seznec, Hao Wu, Julien Demouth, and Song Han.
\newblock {SmoothQuant}: Accurate and efficient post-training quantization for
  large language models.
\newblock In {\em International Conference on Machine Learning (ICML)}, volume
  202 of {\em Proceedings of Machine Learning Research}, pages 38087--38099,
  2023.

\bibitem[XWC{\etalchar{+}}26]{mhc}
Zhenda Xie, Yixuan Wei, Huanqi Cao, Chenggang Zhao, Chengqi Deng, Jiashi Li,
  Damai Dai, Huazuo Gao, Mingyu Xu, Kuai Yu, Liang Zhao, Shangyan Zhou, Zhean
  Xu, Zhengyan Zhang, Wangding Zeng, Shengding Hu, Yuqing Wang, Jingyang Yuan,
  Lean Wang, and Wenfeng Liang.
\newblock {mHC}: Manifold-constrained hyper-connections.
\newblock In {\em Proceedings of the 43rd International Conference on Machine
  Learning (ICML)}, volume 306 of {\em Proceedings of Machine Learning
  Research}, pages 139786--139802, 2026.
\newblock arXiv:2512.24880.

\bibitem[XZZ{\etalchar{+}}19]{libra}
Tiancheng Xie, Jiaheng Zhang, Yupeng Zhang, Charalampos Papamanthou, and Dawn
  Song.
\newblock Libra: Succinct zero-knowledge proofs with optimal prover
  computation.
\newblock In {\em Advances in Cryptology (CRYPTO)}, 2019.

\bibitem[YKH25]{gdn}
Songlin Yang, Jan Kautz, and Ali Hatamizadeh.
\newblock Gated delta networks: Improving {Mamba2} with delta rule.
\newblock In {\em International Conference on Learning Representations (ICLR)},
  2025.
\newblock arXiv:2412.06464.

\bibitem[{Z.a}26]{glm53}
{Z.ai}.
\newblock {GLM-5.3-Flash}.
\newblock Model release, \url{https://huggingface.co/zai-org/GLM-5.3-Flash},
  2026.
\newblock Accessed November 2026.

\bibitem[ZCF24]{basefold}
Hadas Zeilberger, Binyi Chen, and Ben Fisch.
\newblock {BaseFold}: Efficient field-agnostic polynomial commitment schemes
  from foldable codes.
\newblock In {\em Advances in Cryptology (CRYPTO)}, 2024.

\bibitem[ZHH{\etalchar{+}}25]{hyperconn}
Defa Zhu, Hongzhi Huang, Zihao Huang, Yutao Zeng, Yunyao Mao, Banggu Wu, Qiyang
  Min, and Xun Zhou.
\newblock Hyper-connections.
\newblock In {\em International Conference on Learning Representations (ICLR)},
  2025.
\newblock arXiv:2409.19606.

\bibitem[{Zko}23]{ezkl}
{Zkonduit}.
\newblock {EZKL}: Easy zero-knowledge inference.
\newblock \url{https://github.com/zkonduit/ezkl}, 2023.

\bibitem[ZYD{\etalchar{+}}24]{zhu2024cchopper}
Jianwei Zhu, Hang Yin, Peng Deng, Aline Almeida, and Shunfan Zhou.
\newblock Confidential computing on {NVIDIA} {Hopper} {GPUs}: A performance
  benchmark study.
\newblock arXiv:2409.03992, 2024.

\bibitem[ZYX{\etalchar{+}}24]{sglang}
Lianmin Zheng, Liangsheng Yin, Zhiqiang Xie, Chuyue Sun, Jeff Huang, Cody~Hao
  Yu, Shiyi Cao, Christos Kozyrakis, Ion Stoica, Joseph~E. Gonzalez, Clark
  Barrett, and Ying Sheng.
\newblock {SGLang}: Efficient execution of structured language model programs.
\newblock In {\em Advances in Neural Information Processing Systems (NeurIPS)},
  2024.

\end{thebibliography}

\appendix
\section{Merkle Trees and Commitments}
\label{app:pcs}

\subsection{Merkle trees of a truncated permutation}
\label{app:tree}

The Merkle compression \(\mathsf{cp}(\mathit{left}, \mathit{right})\), the first eight outputs of the permutation of \((\mathit{left}, \mathit{right})\), is not collision resistant under inverse queries.
A tree of \cref{sec:main-p2} hashes each leaf chunk by the capacity-8 sponge (rate overwritten, fixed initial capacity), chains the chunk digests of a leaf by \(\mathsf{cp}\), computes the nodes by \(\mathsf{cp}\), and injects the leaf digest of a smaller class by compressing it with the node at its level.
We require:
(Tr1) the tree's shape (the chunks of a leaf, the sponge steps of a chunk, the depth, the cap level and the level at which each class is injected) is fixed by the verifier's parameters;
(Tr2) the verification of an opening recomputes every permutation of the path from the leaf chunks to the cap entry by forward queries;
(Tr3) the first sponge step of every chunk starts from the fixed initial capacity, and every later permutation of a path takes the output half of the preceding one (its last eight outputs for a sponge step inside a chunk, its first eight otherwise) as an input half, at a position that the shape fixes.

\begin{lemma}[Merkle trees of a truncated permutation]
\label{lem:tree}
For trees that satisfy (Tr1) to (Tr3), let \(Q\) count the forward and inverse permutation queries of a prover and of the verification of its output, and \(N_{\mathrm{fix}} \le Q\) the fixed initial values plus the digests in the prover's messages.
Except with probability at most \(2Q(4Q + N_{\mathrm{fix}})(1 + 2^{-200})/p^8 < Q^2 \cdot 2^{-244}\), for every root (cap entry) in the prover's messages and every position opened by an accepting path below it, the leaf is the one that an extractor reads from the forward queries made before that root first appeared, and it is the same for every accepting opening of the position.
\end{lemma}

\begin{proof}
Each query creates a pair \((\mathit{in}, \mathit{out})\) with \(\mathit{out} = \mathsf{P}(\mathit{in})\), whose answer (\(\mathit{out}\) for a forward query, \(\mathit{in}\) for an inverse one) is uniform among at least \(p^{16} - Q\) values.
Call the first and the last eight elements of a vector of \(\Fp^{16}\) its halves, and let \(\mathcal{X}_i\) be the set of 8-element vectors that, before query \(i\), are a half of an input or an output of an earlier pair, a fixed initial value, or a digest in the prover's messages; \(|\mathcal{X}_i| \le 4Q + N_{\mathrm{fix}}\).
Let \(E\) be the event that some answer has a half in \(\mathcal{X}_i\).
For a fixed half and a fixed value at most \(p^8\) of the candidate answers match, so \(\Pr[E] \le \sum_i 2 |\mathcal{X}_i|\, p^8 / (p^{16} - Q)\), which gives the bound; with \(N_{\mathrm{fix}} \le Q\) it is at most \(10\, Q^2 (1 + 2^{-200})/p^8 < Q^2 \cdot 2^{-244.5}\).
Assume \(\neg E\).
By (Tr2) and (Tr3), an accepting opening determines a chain of queried pairs from the leaf chunks to the root: an output half of each pair is an input half of the next at the position that (Tr1) and (Tr3) fix, the last pair's first eight outputs are the root, and the first sponge step of a chunk has the fixed initial capacity.
(i) No pair of the chain was created by an inverse query: for such a pair nearest to the leaves, an input half is the fixed capacity or an output half of the preceding pair, created by a forward query; if that pair was created earlier, the inverse answer has a half in \(\mathcal{X}_i\), and if later, its forward answer does.
(ii) Each pair of the chain was created after the pair that feeds it, and the top pair before the root first appeared, since otherwise the later answer would have a half in \(\mathcal{X}_i\).
(iii) Two forward pairs never share an output half, for the same reason.
By (iii), reading the chain from the root down, every pair is the unique forward pair with the required output half, and (Tr1) tells which input half to follow and when the chain ends; so the leaf is a function of the root, the shape and the forward queries, which by (ii) precede the root's first appearance.
\end{proof}

This argument is ours; the standard alternative, a compression with a feed-forward, costs eight additions per compression and would change the main proof's trees and every recorded circuit.

\subsection{Codes, classes and doomed states}

\paragraph{Codes and distances.}
Let \(\Omega_\ell\) be the evaluation domain at folding level \(\ell\), the subgroup of \(\Fp^\times\) of order \(|\Omega_0|/2^\ell\), with \(|\Omega_0| \le N_{\mathrm{cw}} = 2^{24}\), and \(\mathcal{C}_\ell\) the Reed--Solomon code of rate \(\varrho\) on it.
Squaring maps \(\Omega_\ell\) two-to-one onto \(\Omega_{\ell+1}\); a \emph{pair} is a fiber \(\{\pm\omega\}\) of one squaring and a \emph{leaf} a fiber \(\{\pm\omega, \pm\iota\omega\}\) of two.
The \emph{point}, \emph{pair} and \emph{leaf distances} \(\Delta_{\mathrm{pt}}\), \(\Delta_{\mathrm{pr}}\), \(\Delta_{\mathrm{lf}}\) of two tuples of words on \(\Omega_\ell\) are the fractions of points, pairs and leaves on which some word of one differs from the corresponding word of the other.
A nonzero codeword is nonzero on more than a fraction \(1 - \varrho\) of the points, pairs and leaves, so in each distance a tuple has at most one tuple of codewords within \(\delta = (1 - \varrho)/2\).

\paragraph{Classes.}
\label{app:pcs-classes}
GPCS commits columns of \(2^c\) entries, \(5 \le c \le 23\) (the class \(c\)), as codewords of \(\mathcal{C}_{L_c}\) with \(L_c = N_G - c\), where \(N_G\) is the number of variables of the opening; a class enters the folding at level \(L_c\) (the final layer has \(L_c = 0\) for every column).
For \(\ell \le L\), the replication of a word \(\upsilon\) on \(\Omega_L\) to level \(\ell\) is \(\mathrm{rep}_{L \to \ell}(\upsilon)(\omega) = \upsilon\big(\omega^{2^{L-\ell}}\big) \sum_{j < 2^{L - \ell}} \omega^j\) on \(\Omega_\ell\).
With \(\Delta_0 = \Delta_{\mathrm{lf}}\), \(\Delta_1 = \Delta_{\mathrm{pr}}\) and \(\Delta_L = \Delta_{\mathrm{pt}}\) for \(L \ge 2\), a class is \emph{close} when its tuple is within \(\Delta_{L_c}\)-distance \(\delta\) of \(\mathcal{C}_{L_c}\), and the messages of its unique codeword tuple are its \emph{committed columns}; every use of the committed assignment, in the layers' analyses and in the binding of \(C_W\), refers to them.

\paragraph{Units, segments and reductions.}
GPCS commits its columns in \emph{units}, groups of committed tensors (for instance one domain's witness columns or one layer's weights) whose columns of each class form one Merkle tree.
Once a unit's claims are known, the prover opens it: for each of its classes \(t\), a sumcheck over \(\Fq\) reduces the unit's claims to one point \(\varsigma_t\), the prover sends every column's value at \(\varsigma_t\), and the verifier draws coefficients \(\alpha_{t,i} \in \Fo\) that combine the columns into one word \(\upsilon_t\) with one claim \(v_t\).
A \emph{reduction} draws a weight \(\kappa_t \in \Fo\) per class of its units and runs a sumcheck over \(\Fo\) on the \(N_G\) variables of the opening that brings their claims to one point.
A \emph{per-layer segment} is a declared set of units (one layer's groups and weights in the main proof); when its last unit is opened, the segment's reduction leaves one combined word and claim per class, which then act as one unit.
After every unit is opened, the \emph{global reduction}, with challenges \(r^{\mathrm{G}}\), does the same over all units and segments and leaves, for each class \(c\), one combined word \(K_c\), with the claim \(V\) that BaseFold proves.

\paragraph{Doomed states of an opening.}
Let \(\mathcal{U}\) be the stacked tuple of all committed columns, each replicated to level 0.
\emph{Before batching}, the state is doomed if \(\mathcal{U}\) is not within leaf distance \(\delta\) of \(\mathcal{C}_0\), or it is and some claim of the transcript on the committed columns is false; if \(\mathcal{U}\) is close, every class is close with the corresponding decoding (\cref{lem:rep}).
\emph{During batching}, the opening keeps a \emph{live tuple}, initially \(\mathcal{U}\), of which each batching challenge replaces some words by combinations of them (an interleaved family of words for the global reductions of GPCS), with the claims combined accordingly; the state is doomed if the live tuple is not within leaf distance \(\delta\) of the code, or it is and a live claim is false for its decoding.
\emph{After batching} one word \(\Phi^{(0)}\) on \(\Omega_0\) remains (on \(\Omega_1\) for the final layer's Libra opening), with the claim \(V\) that BaseFold proves; the doomed states while folding are defined in \cref{app:fold}.

\paragraph{Mixed lengths.}
In GPCS, class \(c\) enters at level \(L_c\) as its combined word \(K_c\), a combination of its committed columns: at each query the verifier adds \(K_c\)'s opened leaf values at the query's points of \(\Omega_{L_c}\) to the values it has folded down to that level.
Let \(\ell_1 < \cdots < \ell_{I-1}\) be the levels of the fold oracles \(f^{(i)}\), \(\ell_0 = 0\), and \(\ell_I = L_{\mathrm{f}} = N_G - 5\) the level of the final message \(M_{\mathrm{f}}\).
The \emph{virtual oracles} are
\[
\Phi^{(i)} = f^{(i)} + \sum_{c \,:\, L_c \ge \ell_i} \mathrm{rep}_{L_c \to \ell_i}(K_c) \quad (0 < i < I), \qquad
\Phi^{(0)} = \sum_c \mathrm{rep}_{L_c \to 0}(K_c), \qquad \Phi^{(I)} = \mathrm{Enc}(M_{\mathrm{f}}).
\]
The argument uses the following properties of the commitment code; the structural parts (the class layout of (GP2) and (GP4), and the order of commitments, openings and the start of BaseFold in (GP1) and (GP2)) are asserted by the code at setup and at run time; the coefficient formula of (GP1) and (GP3) are read from the code, and the remaining parts follow from the order of the transcript's messages and challenges.
\begin{enumerate}
\item[(GP1)] Column \(i\) of a unit's class \(t\) enters \(\Phi^{(0)}\) with coefficient \(\kappa_t \eq(\varsigma_t, r^{\mathrm{G}}_{[L_c, N_G)})\, \alpha_{t,i}\): the \(\alpha_{t,i}\) are independent and uniform in \(\Fo\), drawn after the unit's columns are committed and its column values at the reduction point \(\varsigma_t\) are sent; \(\kappa_t\) is independent and uniform in \(\Fo\), drawn after every unit is opened, and \(r^{\mathrm{G}}\) are the challenges of the global reduction sumcheck (for a unit in a per-layer segment, the factor \(\kappa_t \eq(\cdot)\) is the product of such a factor of the segment's reduction and one of the global reduction).
All of these are drawn before the first folding challenge; the folding challenges are fresh.
\item[(GP2)] The class words \(K_c\) and the claim \(V\) are fixed when BaseFold starts, and every class enters at a level \(L_c \le L_{\mathrm{f}}\) (\(c \ge 5\)).
\item[(GP3)] At an oracle level the verifier compares the folded value with the oracle before it adds the classes entering there; at level \(L_{\mathrm{f}}\) it adds them and compares with the encoded final message.
\item[(GP4)] Fold oracles are at the even levels \(2, 4, \ldots\) below \(L_{\mathrm{f}}\), each sent before the next folding challenge, and \(M_{\mathrm{f}}\) after the last; \(L_{\mathrm{f}} \ge 2\) in every layer.
\end{enumerate}

\begin{lemma}[Commitment soundness]
\label{lem:pcs-ud}
Assume the trees are binding, the codewords have length at most \(N_{\mathrm{cw}}\), and the \(N_Q\) query positions are independent, each within statistical distance \(\eta\) of uniform.
A doomed state of an opening stays doomed
(a) through a batching challenge of \(m\) independent uniform coefficients in \(\Fo\) that replaces \(m\) words (or interleaved families) of the live tuple by their combination, except with probability \((m N_{\mathrm{cw}} + 1)/|\Fo|\);
(b) through a batching challenge \(z \in \Fo^{n_z}\) that replaces \(2^{n_z}\) words by their combination with the coefficients \(\eq(z, \cdot)\), except with probability \(n_z (N_{\mathrm{cw}} + 1)/|\Fo|\);
(c) through each degree-2 sumcheck round over \(\Fo\) together with the fold of the live tuple or family, or of the folded word, by its challenge, except with probability \((N_{\mathrm{cw}} + 2)/|\Fo|\);
and (d) if it is doomed after the last fold, the verifier accepts the queries with probability at most \(\big((1 + \varrho)/2 + \eta\big)^{N_Q}\).
For GPCS this holds for the mixed-length opening under (GP1) to (GP4).
\end{lemma}

Parts (a) to (c) rest on the proximity gaps (PL) and (PT) below; part (d) is a compliance argument in the style of FRI-Binius~\cite{dp24fri}, whose per-query term \((1 + \varrho)/2 = 1 - \delta\) improves on the \((2 + \varrho)/3\) of BaseFold's analysis~\cite[Lem.~7]{basefold}.
The batching steps and the reduction of mixed lengths to single-length BaseFold through virtual oracles (\cref{app:fold}) are ours, built only on (PL), (PT) and the elementary \cref{lem:rep}; for the reduction, the standard alternative multiplies each injected class by a fresh challenge, as Plonky3 does, at the cost of one more \(\Fo\) challenge per class (at most 19) and a change of the main proof's format.

\subsection{Folds and proximity gaps}

The fold of a word \(f\) on \(\Omega_\ell\) by \(\psi \in \Fo\) is the word on \(\Omega_{\ell+1}\)
\[
\mathrm{fold}(f, \psi)(\omega^2) = (1 - \psi)\, \frac{f(\omega) + f(-\omega)}{2} + \psi\, \frac{f(\omega) - f(-\omega)}{2\omega},
\]
the combination \((1 - \psi) f_0 + \psi f_1\) of the components of \(f(Y) = f_0(Y^2) + Y\, f_1(Y^2)\); on messages it is the partial evaluation of the first variable at \(\psi\), and it maps \(\mathcal{C}_\ell\) onto \(\mathcal{C}_{\ell+1}\).
More generally \(f(Y) = \sum_{j < 2^a} Y^j f_{a,j}(Y^{2^a})\) for \(a \in \{1, 2\}\); the \(2^a\) values of \(f\) on the fiber above \(\omega' = \omega^{2^a}\) are the image of \((f_{a,j}(\omega'))_j\) under an invertible map (\(\mathrm{diag}(\omega^j)\) followed by the Vandermonde matrix of the \(2^a\)-th roots of unity), and \(f \in \mathcal{C}_\ell\) exactly when every \(f_{a,j} \in \mathcal{C}_{\ell+a}\).
So the pair and leaf distances of a tuple are the point distances of its tuple of components on \(\Omega_{\ell+1}\) and \(\Omega_{\ell+2}\), and all our distances are distances of interleaved Reed--Solomon codes of block length at most \(N_{\mathrm{cw}}\).
A distance at most \(\delta\) on a code of block length \(N\) is a set of at most \(N_{\mathrm{err}} = \delta N\) disagreeing columns, an integer since \((1 - \varrho) N\) is even for our rates and lengths, with \(N_{\mathrm{err}} \le (N_{\min} - 1)/2\) for the minimum distance \(N_{\min} = N - \varrho N + 1\).
We regard every word as a word over \(\Fo\) and the codes as Reed--Solomon codes over \(\Fo\) on \(\Omega_\ell \subset \Fp\); the decoding of a base-field tuple within \(\delta\) is base-field, since the Frobenius map fixes the code and the distances and decoding is unique.

(PL) For a Reed--Solomon code \(\mathcal{C}\) of block length \(N\) over \(\Fo\) and \(N_{\mathrm{err}} \le (N_{\min}-1)/2\): if for interleaved words \(U_0, U_1\) of \(\mathcal{C}^{N_w}\) more than \(N\) values \(\psi \in \Fo\) give \((1 - \psi) U_0 + \psi U_1\) within \(N_{\mathrm{err}}\) columns of \(\mathcal{C}^{N_w}\), then \(U_0, U_1\) agree with codewords \(\bar U_0, \bar U_1\) outside a common set of at most \(N_{\mathrm{err}}\) columns.
For \(N_w = 1\) this is~\cite[Thm.~4.1]{bciks23} (as stated in~\cite[Thm.~1]{dg25}), and for every \(N_w\) it follows by~\cite[Thm.~2]{dg25}, whose hypothesis \(N \ge N_{\mathrm{err}} + 1\) holds.
Conversely, if \(U_0, U_1\) agree with \(\bar U_0, \bar U_1\) outside such a set, every combination \((1 - \psi) U_0 + \psi U_1\) agrees with \((1 - \psi) \bar U_0 + \psi \bar U_1\) outside it, which is therefore its unique decoding.

(PT) For \(2^{n_z}\) interleaved words \(U_h\): if \(\Pr_{z \in \Fo^{n_z}}[\sum_h \eq(z, h)\, U_h \text{ is within } N_{\mathrm{err}} \text{ columns of } \mathcal{C}^{N_w}] > n_z N/|\Fo|\), the \(U_h\) agree with codewords outside a common set of at most \(N_{\mathrm{err}}\) columns.
This is~\cite[Thms.~2 and~3]{dg25} applied to \(\mathcal{C}^{N_w}\), by the argument of~\cite[Cor.~1]{dg25}: Thm.~2 gives line proximity gaps for \((\mathcal{C}^{N_w})^{N'} = \mathcal{C}^{N_w N'}\) with the error \(N/|\Fo|\) of (PL), and Thm.~3 turns line gaps with error \(\epsilon_{\mathrm{line}}\) for every interleaving into the tensor gap over \(\Fo^{n_z}\) with error \(n_z \epsilon_{\mathrm{line}}\).

\begin{lemma}[Replication]
\label{lem:rep}
Let \(0 \le \ell \le L\) and let \(\upsilon\) be a word, \(\mathbf{G}\) a tuple of words, on \(\Omega_L\).
(i) \(\mathrm{rep}_{L \to \ell}\) maps \(\mathcal{C}_L\) into \(\mathcal{C}_\ell\), and the message of \(\mathrm{rep}_{L \to \ell}(\upsilon)\) is that of \(\upsilon\) extended to be constant in the first \(L - \ell\) variables.
(ii) For \(\ell < L\) and every \(\psi \in \Fo\), \(\mathrm{fold}(\mathrm{rep}_{L \to \ell}(\upsilon), \psi) = \mathrm{rep}_{L \to \ell+1}(\upsilon)\).
(iii) \(\Delta_{\mathrm{lf}}(\mathrm{rep}_{L \to 0}(\mathbf{G}), \mathrm{rep}_{L \to 0}(\mathbf{G}')) \le \Delta_L(\mathbf{G}, \mathbf{G}')\) for tuples \(\mathbf{G}, \mathbf{G}'\) on \(\Omega_L\).
(iv) If a tuple \(U\) of codewords of \(\mathcal{C}_0\) satisfies \(\Delta_{\mathrm{lf}}(\mathrm{rep}_{L \to 0}(\mathbf{G}), U) \le \delta\), then \(U = \mathrm{rep}_{L \to 0}(\mathbf{G}')\) for a tuple \(\mathbf{G}'\) of codewords of \(\mathcal{C}_L\) with \(\Delta_L(\mathbf{G}, \mathbf{G}') \le \delta\).
Hence \(\mathrm{rep}_{L \to 0}(\mathbf{G})\) is within leaf distance \(\delta\) of \(\mathcal{C}_0\) if and only if \(\mathbf{G}\) is within \(\Delta_L\)-distance \(\delta\) of \(\mathcal{C}_L\), with corresponding decodings.
\end{lemma}

\begin{proof}
Write \(\mathrm{geo}_a(Y) = \sum_{j < 2^a} Y^j\), so that \(\mathrm{rep}_{L \to \ell}(\upsilon)(Y) = \upsilon(Y^{2^{L - \ell}})\, \mathrm{geo}_{L - \ell}(Y)\) and \(\mathrm{geo}_a(Y) = \mathrm{geo}_{a-1}(Y^2)(1 + Y)\).
(i) If \(\upsilon\) has degree below \(\varrho |\Omega_L|\), the product has degree at most \(2^{L-\ell}(\varrho |\Omega_L| - 1) + 2^{L - \ell} - 1 < \varrho |\Omega_\ell|\), and its coefficient of \(Y^{2^{L-\ell} i + j}\), \(j < 2^{L - \ell}\), is \(\upsilon\)'s coefficient \(i\).
(ii) \(\mathrm{rep}_{L \to \ell}(\upsilon)(Y) = (1 + Y)\, \upsilon(Y^{2^{L-\ell}}) \mathrm{geo}_{L-\ell-1}(Y^2)\), so both components equal \(\mathrm{rep}_{L \to \ell+1}(\upsilon)\), and so does \((1 - \psi) f_0 + \psi f_1\).
(iii) For \(L = 0\) there is nothing to prove.
For \(L = 1\), \(\mathrm{rep}_{1 \to 0}(\mathbf{G})\) on the leaf \(\{\pm\omega, \pm\iota\omega\}\) depends only on \(\mathbf{G}\) on the pair \(\{\pm\omega^2\}\), and distinct leaves give distinct pairs.
For \(L \ge 2\), \(\mathrm{rep}_{L \to 0}(\mathbf{G})\) on the leaf above \(\omega' \in \Omega_2\) depends only on \(\mathbf{G}({\omega'}^{2^{L-2}})\), and each point of \(\Omega_L\) lies below \(2^{L-2}\) of the \(|\Omega_2| = 2^{L-2} |\Omega_L|\) points of \(\Omega_2\).
(iv) For \(L = 0\) take \(\mathbf{G}' = U\).
For \(L \ge 1\), let \(\mathcal{L} \subseteq \Omega_2\) be the set of points whose leaf carries equal values of \(\mathrm{rep}_{L \to 0}(\mathbf{G})\) and \(U\), so \(|\mathcal{L}| \ge (1 - \delta) |\Omega_2| > \varrho |\Omega_2|\), and write \(U = \sum_{j < 4} Y^j U_j(Y^4)\) with \(U_j\) tuples of codewords of \(\mathcal{C}_2\).
If \(L = 1\) and \(\mathbf{G} = \mathbf{G}_0(Y^2) + Y \mathbf{G}_1(Y^2)\), the components of \(\mathrm{rep}_{1 \to 0}(\mathbf{G})\) are \((\mathbf{G}_0, \mathbf{G}_0, \mathbf{G}_1, \mathbf{G}_1)\) and agree with \((U_0, U_1, U_2, U_3)\) on \(\mathcal{L}\); so the codewords \(U_1 - U_0\) and \(U_3 - U_2\) vanish on \(\mathcal{L}\), hence are zero, and \(U = \mathrm{rep}_{1 \to 0}(\mathbf{G}')\) for \(\mathbf{G}' = U_0(Y^2) + Y U_2(Y^2) \in \mathcal{C}_1\), whose components agree with \(\mathbf{G}\)'s on \(\mathcal{L}\): \(\Delta_{\mathrm{pr}}(\mathbf{G}, \mathbf{G}') \le \delta\).
If \(L \ge 2\), the four components of \(\mathrm{rep}_{L \to 0}(\mathbf{G}) = \mathrm{rep}_{2 \to 0}(\mathrm{rep}_{L \to 2}(\mathbf{G}))\) all equal \(\mathrm{rep}_{L \to 2}(\mathbf{G})\), so likewise \(U_j = U_0\) for all \(j\), \(U = \mathrm{rep}_{2 \to 0}(U_0)\), and \(U_0\) agrees with \(\mathrm{rep}_{L \to 2}(\mathbf{G})\) on \(\mathcal{L}\).
We show by induction on \(\ell' = 2, \ldots, L\) that \(U_0 = \mathrm{rep}_{\ell' \to 2}(\Upsilon^{(\ell')})\) for a tuple \(\Upsilon^{(\ell')}\) of codewords of \(\mathcal{C}_{\ell'}\) with \(\Delta_{\mathrm{pt}}(\mathrm{rep}_{L \to \ell'}(\mathbf{G}), \Upsilon^{(\ell')}) \le \delta\); \(\ell' = L\) gives the claim with \(\mathbf{G}' = \Upsilon^{(L)}\), and \(\ell' = 2\) holds with \(\Upsilon^{(2)} = U_0\).
For the step, let \(\mathcal{A} \subseteq \Omega_{\ell'}\) be the agreement set of \(\mathrm{rep}_{L \to \ell'}(\mathbf{G})\) and \(\Upsilon^{(\ell')}\), with \(|\Omega_{\ell'} \setminus \mathcal{A}| \le 2 \delta |\Omega_{\ell'+1}|\); write \(\upsilon_{\mathbf{G}} = \mathrm{rep}_{L \to \ell'+1}(\mathbf{G})\), so that \(\mathrm{rep}_{L \to \ell'}(\mathbf{G})(\omega) = \upsilon_{\mathbf{G}}(\omega^2)(1 + \omega)\), and \(\Upsilon^{(\ell')} = \Upsilon_0(Y^2) + Y \Upsilon_1(Y^2)\) with \(\Upsilon_0, \Upsilon_1\) tuples of codewords of \(\mathcal{C}_{\ell'+1}\).
At a point \(\omega' \in \Omega_{\ell'+1}\) with both square roots \(\pm\omega\) in \(\mathcal{A}\), \(\Upsilon_0(\omega') \pm \omega \Upsilon_1(\omega') = \upsilon_{\mathbf{G}}(\omega')(1 \pm \omega)\) gives \(\Upsilon_0(\omega') = \Upsilon_1(\omega') = \upsilon_{\mathbf{G}}(\omega')\); there are at least \((1 - 2\delta) |\Omega_{\ell'+1}| = \varrho |\Omega_{\ell'+1}|\) such points, so \(\Upsilon_1 = \Upsilon_0\) and \(\Upsilon^{(\ell')} = \mathrm{rep}_{\ell'+1 \to \ell'}(\Upsilon_0)\).
At a point \(\omega'\) with a square root \(\omega \in \mathcal{A}\), \(\omega \ne -1\), \(\Upsilon_0(\omega')(1 + \omega) = \upsilon_{\mathbf{G}}(\omega')(1 + \omega)\) gives \(\Upsilon_0(\omega') = \upsilon_{\mathbf{G}}(\omega')\).
So \(\Upsilon_0\) and \(\upsilon_{\mathbf{G}}\) differ at most at the points both of whose square roots lie outside \(\mathcal{A}\) and possibly at \(\omega' = 1\): at most \((|\Omega_{\ell'} \setminus \mathcal{A}| + 1)/2 \le \delta |\Omega_{\ell'+1}| + 1/2\) points, hence at most the integer \(\delta |\Omega_{\ell'+1}|\); and \(U_0 = \mathrm{rep}_{\ell' \to 2}(\mathrm{rep}_{\ell'+1 \to \ell'}(\Upsilon_0)) = \mathrm{rep}_{\ell'+1 \to 2}(\Upsilon_0)\), so \(\Upsilon^{(\ell'+1)} = \Upsilon_0\).
The final claim follows from (iii) and (iv).
\end{proof}

\subsection{Batching: parts (a) and (b) of \cref{lem:pcs-ud}}

A live tuple is a tuple of words on \(\Omega_0\), some grouped into interleaved families \(U = (U[h])_h\); its distance is the leaf distance of all its words together.
Replacing a word \(\upsilon\) by a family of scalar multiples of \(\upsilon\), with scalars not all zero, changes neither closeness nor, up to these scalars, the decoding.

\emph{Part (a).}
The challenge replaces \(U_1, \ldots, U_m\) by \(\sum_i \alpha_i U_i\), the rest \(U_{\mathrm{rest}}\) of the tuple being fixed before \(\alpha\) is drawn, and the claims by a combination linear in \(\alpha\).
Suppose the state is doomed.
If \(\alpha_1 \ne 0\) (probability at least \(1 - 1/|\Fo|\)), \(\sum_i \alpha_i U_i = \alpha_1 \big(U_1 + \sum_{i \ge 2} \alpha'_i U_i\big)\) with \(\alpha'_i = \alpha_i / \alpha_1\) independent and uniform, and the scaling changes no closeness.
Let \(U_{\le j} = U_1 + \sum_{2 \le i \le j} \alpha'_i U_i\).
If \((U_{\le j}, U_{j+1}, \ldots, U_m, U_{\mathrm{rest}})\) is far, then \((U_{\le j+1}, U_{j+2}, \ldots, U_{\mathrm{rest}})\) is the point \(\alpha'_{j+1}\) of the line through \((U_{\le j}, U_{j+2}, \ldots, U_{\mathrm{rest}})\) and \((U_{\le j} + U_{j+1}, U_{j+2}, \ldots, U_{\mathrm{rest}})\), whose ends are jointly close only if \((U_{\le j}, U_{j+1}, \ldots, U_{\mathrm{rest}})\) is; by (PL) it is far except with probability \(N_{\mathrm{cw}}/|\Fo|\).
After \(m - 1\) steps a far tuple stays far except with probability \(((m - 1) N_{\mathrm{cw}} + 1)/|\Fo|\).
If the live tuple is close with a false claim, the new tuple is close with the combined decoding by the converse of (PL), and the combined claim, affine in \(\alpha\) and not identically true, is false except with probability \(1/|\Fo|\).
In both cases the escape probability is at most \((m N_{\mathrm{cw}} + 1)/|\Fo|\).

\emph{Part (b).}
The same with (PT) on the family \((U_h)_h\), the fixed words \(U_{\mathrm{rest}}\) appended to every \(U_h\) (the coefficients \(\eq(z, \cdot)\) sum to 1, so they are kept): a far tuple stays far except with probability \(n_z N_{\mathrm{cw}}/|\Fo|\), and if it is close, the combined claim's error \(\sum_h \eq(z, h)\, \mathit{err}_h\) is a nonzero multilinear polynomial in \(z\) when some \(\mathit{err}_h \ne 0\), which vanishes with probability at most \(n_z/|\Fo|\).

\emph{The batching steps of GPCS.}
Each unit's class \(t\) is first reduced to one point \(\varsigma_t\) by a sumcheck over \(\Fq\) with claim coefficients over \(\Fq\) (rows ``sumcheck'' and ``batching coefficients'' of \cref{tab:budget}), which changes no word; a false reduced claim makes a sent column value at \(\varsigma_t\) false or fails the reduction's last check.
Then, following (GP1):
\begin{itemize}
\item \(\alpha_t\) is a step (a) with \(m\) the number of the class's columns: the words \(\mathrm{rep}(f_{t,i})\) are replaced by \(\mathrm{rep}(\upsilon_t)\), \(\upsilon_t = \sum_i \alpha_{t,i} f_{t,i}\), with the claim \(v_t = \sum_i \alpha_{t,i} f_{t,i}(\varsigma_t)\) built from the sent values.
\item A reduction over \(N_G\) variables (one per segment and the global one) first draws \(\kappa\), a step (a) on the families \(U_t = \big(\eq(\varsigma_t, h_{[L_t, N_G)})\, \mathrm{rep}(\upsilon_t)\big)_{h \in \bits^{N_G}}\) (\(L_t\) the entry level of \(t\)'s class), which yields the family \(W_h = \sum_t \kappa_t U_t[h]\) and the claim \(\sum_t \kappa_t 2^{L_t} v_t\).
The sumcheck that follows proves \(\sum_{\mathbf{x} \in \bits^{N_G}} \mathcal{F}(\mathbf{x})\) equal to that claim, where \(\mathcal{F}(\mathbf{x}) = \sum_t \kappa_t \eq(\varsigma_t, \mathbf{x}_{[L_t, N_G)})\, \mle{\upsilon}_t(\mathbf{x}_{[L_t, N_G)})\) for the multilinear extension \(\mle{\upsilon}_t\) of \(\upsilon_t\)'s message.
By \cref{lem:rep}(i) the message of \(\mathrm{rep}(\upsilon_t)\) has the extension \(\mathbf{x} \mapsto \mle{\upsilon}_t(\mathbf{x}_{[L_t, N_G)})\), so with \(\mathcal{Q}(h, \mathbf{x}) = \sum_t \kappa_t \eq(\varsigma_t, h_{[L_t, N_G)})\, \mle{\upsilon}_t(\mathbf{x}_{[L_t, N_G)})\) we have \(\mathcal{F}(\mathbf{x}) = \mathcal{Q}(\mathbf{x}, \mathbf{x})\), and \(W_h\) has the message \(\mathcal{Q}(h, \cdot)\).
A round binds coordinate \(j\) of both arguments, so after \(j\) rounds the claim is \(\sum_{h'} \mathcal{Q}((r^{\mathrm{G}}_{<j}, h'), (r^{\mathrm{G}}_{<j}, h'))\) and the family \(W^{(j)}_{h'} = \sum_{h_{<j}} \eq(r^{\mathrm{G}}_{<j}, h_{<j})\, W_{(h_{<j}, h')}\) has the messages \(\mathcal{Q}((r^{\mathrm{G}}_{<j}, h'), \cdot)\): each round is a degree-2 sumcheck round on the decoded family with the line fold \(W^{(j+1)}_{h''} = (1 - r^{\mathrm{G}}_j) W^{(j)}_{(0, h'')} + r^{\mathrm{G}}_j W^{(j)}_{(1, h'')}\), a step (c).
After the last round the family is the word \(\sum_t \kappa_t \eq(\varsigma_t, r^{\mathrm{G}}_{[L_t, N_G)})\, \mathrm{rep}(\upsilon_t) = \sum_c \mathrm{rep}(K_c)\), \(K_c = \sum_{t \in c} \kappa_t \eq(\varsigma_t, r^{\mathrm{G}}_{[L_c, N_G)})\, \upsilon_t\), with the claim \(\sum_c \mle{K}_c(r^{\mathrm{G}}_{[L_c, N_G)})\).
A segment's reduction is the same with its own challenges in place of \(r^{\mathrm{G}}\).
\item A segment's reduction ends with class values \(v_c\), checked to sum to the claim, and replaces the live word \(\sum_c \mathrm{rep}(K^{\mathrm{seg}}_{c})\), with \(K^{\mathrm{seg}}_c\) the \(K_c\) of the segment's own reduction, by the words \(\mathrm{rep}(K^{\mathrm{seg}}_{c})\) with the claims \(v_c\); a doomed state stays doomed, since if the new tuple were close its sum would be close with the summed decoding, and if the sum's claim is false some \(v_c\) is false.
\item The global reduction leaves \(\Phi^{(0)} = \sum_c \mathrm{rep}(K_c)\) with the claim \(V\), with the coefficients of (GP1).
\end{itemize}
The final layer's common-point opening is a step (b) followed by a step (a) with \(m = 4\) (\cref{lem:point-sound}).
Its Libra opening combines the claims on the Libra vector by coefficients over \(\Fo\) (a claim step, \(1/|\Fo|\)) and runs a degree-2 sumcheck over the vector's message variables, the mask bit first, then over its column-index variables.
Round 0 is a step (c): \(\vartheta\) folds every committed column from \(\Omega_0\) to \(\Omega_1\) along the line through its two components, so a leaf-far tuple becomes pair-far except with probability \(N_{\mathrm{cw}}/|\Fo|\); the other message rounds change no word (claim steps, \(2/|\Fo|\)), each column-index round is a step (c) on the family of columns indexed by its variable, and the coefficients of the vectors are a step (a).
BaseFold then starts at level 1, with a first segment to the oracle at level 2 measured in pair distance.

\subsection{Folding: parts (c) and (d) of \cref{lem:pcs-ud}}
\label{app:fold}

\paragraph{Reduction rounds.}
In a round of a reduction sumcheck, a far family stays far after the line fold except with probability \(N_{\mathrm{cw}}/|\Fo|\) by (PL), and a close family with a false claim stays close with the folded decoding, its claim false except with probability \(2/|\Fo|\), since the prover's round polynomial differs from the true one of degree 2.

\paragraph{The identity.}
In BaseFold let \(\ell_0\) be the level at which folding starts (0, or 1 for the Libra opening), \(\ell_1 < \cdots < \ell_{I-1}\) the oracle levels, \(\ell_I = L_{\mathrm{f}}\), and \(a_i = \ell_{i+1} - \ell_i \in \{1, 2\}\).
For a single length, \(\Phi^{(i)} = f^{(i)}\) and \(\Phi^{(0)}\) is the batched word.
By (GP2) and (GP4), \(\Phi^{(i)}\) is fixed before \(\psi_{\ell_i}\) is drawn, and \(\Phi^{(I)}\) is a codeword of \(\mathcal{C}_{L_{\mathrm{f}}}\).
Fix a query and, for \(\ell_i \le \ell \le \ell_{i+1}\), let \(\mathit{held}_\ell\) be the values the verifier holds at the query's points of \(\Omega_\ell\) after adding the classes entering at \(\ell\).
Then \(\mathit{held}_\ell = \mathrm{fold}^{\ell - \ell_i}(\Phi^{(i)}) - \sum_{L_c > \ell} \mathrm{rep}_{L_c \to \ell}(K_c)\) at those points: at \(\ell = \ell_i\) this is the definition of \(\Phi^{(i)}\), and from \(\ell\) to \(\ell + 1\) the verifier folds its values, a fold at a point depends only on the pair above it, and by linearity and \cref{lem:rep}(ii) the folded values are \(\mathrm{fold}^{\ell + 1 - \ell_i}(\Phi^{(i)}) - \sum_{L_c > \ell} \mathrm{rep}_{L_c \to \ell+1}(K_c)\), to which it adds the classes with \(L_c = \ell + 1\).
At an oracle level \(\ell_{i+1} < L_{\mathrm{f}}\) the verifier compares the folded values before adding (GP3) with \(f^{(i+1)} = \Phi^{(i+1)} - \sum_{L_c \ge \ell_{i+1}} \mathrm{rep}_{L_c \to \ell_{i+1}}(K_c)\), so its check holds exactly when \(\mathrm{fold}^{a_i}(\Phi^{(i)}) = \Phi^{(i+1)}\) at the query's points; at \(L_{\mathrm{f}}\) every class has entered (GP2), and the comparison with \(\mathrm{Enc}(M_{\mathrm{f}}) = \Phi^{(I)}\) is the same statement.
So the verifier runs single-length BaseFold on \(\Phi^{(0)}, \ldots, \Phi^{(I)}\).

\paragraph{Compliance and bad events.}
Measure \(\Phi^{(i)}\) in the distance of its fold's fibers (leaf distance if \(a_i = 2\), pair distance if \(a_i = 1\)), and call it close if it is within \(\delta\) of \(\mathcal{C}_{\ell_i}\), with decoding \(\bar\Phi^{(i)}\); \(\bar\Phi^{(I)} = \Phi^{(I)}\).
Index \(i < I\) is \emph{compliant} if \(\Phi^{(i)}\) and \(\Phi^{(i+1)}\) are close and \(\bar\Phi^{(i+1)} = \mathrm{fold}^{a_i}(\bar\Phi^{(i)})\).
For a round \(\ell\) of segment \(i\) let \(\Xi_\ell = \mathrm{fold}^{\ell - \ell_i}(\Phi^{(i)})\), fixed before \(\psi_\ell\) and measured in the distance of the fibers of the remaining \(\ell_{i+1} - \ell\) folds, and define the bad events
\(E^{\mathrm{prox}}_\ell\): \(\Xi_\ell\) is far but \(\Xi_{\ell+1} = \mathrm{fold}(\Xi_\ell, \psi_\ell)\) is close;
\(E^{\mathrm{prop}}_\ell\): \(\Phi^{(i)}\) is close and, for some pair of \(\Omega_\ell\) on which \(\Xi_\ell\) differs from \(\bar \Xi_\ell = \mathrm{fold}^{\ell - \ell_i}(\bar\Phi^{(i)})\), the fold of \(\Xi_\ell - \bar \Xi_\ell\) by \(\psi_\ell\) vanishes at the pair's image.
The distance of \(\Xi_\ell\) is that of its \(2^{\ell_{i+1} - \ell}\) components on \(\Omega_{\ell_{i+1}}\), and the fold is the line through its two halves, so \(\Pr[E^{\mathrm{prox}}_\ell] \le |\Omega_{\ell_{i+1}}|/|\Fo| \le |\Omega_\ell| / (2|\Fo|)\) by (PL); each pair in \(E^{\mathrm{prop}}_\ell\) gives a nonzero polynomial of degree 1 in \(\psi_\ell\), so \(\Pr[E^{\mathrm{prop}}_\ell] \le |\Omega_\ell|/(2|\Fo|)\).

\paragraph{Doomed states while folding.}
After the challenge \(\psi_{\ell - 1}\), with \(\Phi^{(0)}, \ldots, \Phi^{(i)}\) present (\(\ell_i < \ell\)), the state is doomed if no bad event has occurred in rounds \(0, \ldots, \ell - 1\) and it is not the case that indices \(0, \ldots, i - 1\) are compliant, \(\Phi^{(i)}\) is close and the current claim is true for the message of \(\mathrm{fold}^{\ell - \ell_i}(\bar\Phi^{(i)})\); after \(M_{\mathrm{f}}\) is sent, the last condition reads ``indices \(0, \ldots, I - 1\) are compliant and the claim is true for \(M_{\mathrm{f}}\)''.
Before the first fold this is the state ``\(\Phi^{(0)}\) far, or close with \(V\) false'' that batching leaves.

\emph{Part (c) for BaseFold.}
Through round \(\ell\) (the round polynomial, the oracle \(f^{(i+1)}\) if \(\ell = \ell_{i+1}\), and \(\psi_\ell\)), a doomed state stays doomed unless \(E^{\mathrm{prox}}_\ell\) or \(E^{\mathrm{prop}}_\ell\) occurs or a false claim becomes true: a non-compliant index or a far \(\Phi^{(i)}\) stays so; if they are compliant and close and the claim is false for \(\mathrm{fold}^{\ell - \ell_i}(\bar\Phi^{(i)})\), the next claim is false for \(\mathrm{fold}^{\ell + 1 - \ell_i}(\bar\Phi^{(i)})\) except with probability \(2/|\Fo|\), and if a new oracle makes index \(i\) compliant, its decoding is that fold.
The total is at most \((|\Omega_\ell| + 2)/|\Fo| \le (N_{\mathrm{cw}} + 2)/|\Fo|\).
The message \(M_{\mathrm{f}}\) keeps a doomed state doomed: if index \(I - 1\) is compliant, \(\mathrm{Enc}(M_{\mathrm{f}}) = \mathrm{fold}^{a_{I-1}}(\bar\Phi^{(I-1)})\) and a false claim stays false for \(M_{\mathrm{f}}\).

\emph{Part (d).}
Let the state be doomed after \(M_{\mathrm{f}}\).
If every index is compliant, the claim is false for \(M_{\mathrm{f}}\) and the verifier's final check rejects.
Otherwise let \(i^*\) be the largest non-compliant index; \(\Phi^{(i^*+1)}\) is close (by compliance of \(i^* + 1\), or as a codeword if \(i^* + 1 = I\)).
Let \(\mathcal{Z}_{\mathrm{dis}} \subseteq \Omega_{\ell_{i^*+1}}\) be the set where \(\mathrm{fold}^{a_{i^*}}(\Phi^{(i^*)})\) differs from \(\bar\Phi^{(i^*+1)}\).
If \(\Phi^{(i^*)}\) is far, then, no \(E^{\mathrm{prox}}\) having occurred in segment \(i^*\), \(\mathrm{fold}^{a_{i^*}}(\Phi^{(i^*)})\) is more than \(\delta\) from every codeword in point distance, so \(|\mathcal{Z}_{\mathrm{dis}}| > \delta |\Omega_{\ell_{i^*+1}}|\).
If it is close, the codewords \(\mathrm{fold}^{a_{i^*}}(\bar\Phi^{(i^*)}) \ne \bar\Phi^{(i^*+1)}\) differ at more than \(2 \delta |\Omega_{\ell_{i^*+1}}|\) points, while \(\mathrm{fold}^{a_{i^*}}(\Phi^{(i^*)})\) differs from \(\mathrm{fold}^{a_{i^*}}(\bar\Phi^{(i^*)})\) only at the images of the at most \(\delta |\Omega_{\ell_{i^*+1}}|\) fibers where \(\Phi^{(i^*)}\) differs from its decoding; again \(|\mathcal{Z}_{\mathrm{dis}}| > \delta |\Omega_{\ell_{i^*+1}}|\).
A query's projection to \(\Omega_{\ell_{i^*+1}}\) is within statistical distance \(\eta\) of uniform, the projections being regular maps, so it lies in \(\mathcal{Z}_{\mathrm{dis}}\) with probability at least \(\delta - \eta\), and then, by the identity, the value \(v\) that the verifier computes there differs from \(\bar\Phi^{(i^*+1)}\).
If \(i^* + 1 = I\), the comparison with \(\Phi^{(I)}\) fails.
Otherwise either \(v \ne \Phi^{(i^*+1)}\) there and the oracle check fails, or \(\Phi^{(i^*+1)}\) differs from \(\bar\Phi^{(i^*+1)}\) at that point; then the opened fiber of \(\Phi^{(i^*+1)}\) differs from its decoding on the pair that contains the point, and since no \(E^{\mathrm{prop}}\) has occurred, each fold of the segment keeps a nonzero difference at the image, so the value computed at \(\ell_{i^*+2}\) differs from \(\mathrm{fold}^{a_{i^*+1}}(\bar\Phi^{(i^*+1)}) = \bar\Phi^{(i^*+2)}\).
By induction over the compliant indices, the query is rejected at an oracle check or at the final comparison.
So each query is accepted with probability at most \(1 - \delta + \eta = (1 + \varrho)/2 + \eta\), and the \(N_Q\) independent queries with probability at most \(\big((1 + \varrho)/2 + \eta\big)^{N_Q}\).
\qed

\section{Per-Layer Soundness}
\label{app:layers}

\subsection{The per-tuple LogUp lemma}
\label{app:logup}

\begin{lemma}[Per-tuple LogUp]
\label{lem:logup-tuple}
Consider a set of LogUp terms of two kinds.
(a) Memory terms: tuples \((\mathsf{tag}, \mathit{id}, v)\); each \((\mathsf{tag}, \mathit{id})\) is written by at most one row, whose identifier is a fixed column, with some multiplicity \(\mathit{mult}\) (a fixed column or an arbitrary committed value), and read with numerators in \(\{0, 1\}\), fewer than \(p\) reads per identifier.
(b) Table terms: lookups with numerators in \(\{0, 1\}\) into fixed tables whose rows carry arbitrary multiplicities, fewer than \(p\) lookups per table tag, with distinct tags for distinct tables and the memories.
If \(\sum_i \nu_i / \phi_{u_i}\) is identically zero, then every read with a nonzero numerator is of an identifier that has a writer and returns the value that writer wrote, and every table lookup with a nonzero numerator has a tuple that is a row of its table.
\end{lemma}

\begin{proof}
The function is identically zero exactly when, for every distinct tuple, the numerators of its terms sum to zero in \(\Fq\).
For an identifier written with value \(v^*\) and a value \(v \ne v^*\), the terms with tuple \((\mathsf{tag}, \mathit{id}, v)\) are reads with numerators 0 or 1, fewer than \(p\), so their sum is an integer in \([0, p)\) that vanishes modulo \(p\), hence is zero: no read with a nonzero numerator returns \(v\).
For an identifier with no writer row, every term with tuple \((\mathsf{tag}, \mathit{id}, v)\), for any \(v\), is a read with numerator 0 or 1, so the same argument makes their sum zero: no read of an unwritten identifier has a nonzero numerator.
For a table tag and a tuple that is not a row of its table, the terms with that tuple are lookups with numerators 0 or 1, fewer than \(p\), so their sum is again an integer in \([0, p)\) that vanishes modulo \(p\), hence is zero: no lookup with a nonzero numerator has that tuple.
\end{proof}

\subsection{The main proof and layers 1 and 2}

\paragraph{The main proof.}
The main proof proves the relation of the Sable paper with its constraint system, domains, lookups and gathers, and the commitment of \cref{sec:sec-pcs}; a partial transcript of its interactive proof is doomed if:
(P1) the opening's state is doomed (\cref{app:pcs});
(P2) the committed columns are defined and the transcript contains a claim that is false for them: a claim on a column's multilinear extension, a sumcheck or GKR claim, a fraction sum of a LogUp tree, or a recorded opening claim;
(P3) it ends before the zerocheck point of a domain whose constraints or output constraints the committed assignment violates at some row;
(P4) it ends before \((Z, \beta)\) and some chunk contains a failing lookup or gather (a dynamic lookup set of the Sable paper, such as the attention row maximum's read of the selected key row) of the committed assignment, or it contains \((Z, \beta)\), ends before the chunks' fraction sums, and some such chunk has every denominator nonzero and a nonzero fraction sum at \((Z, \beta)\);
(P5) it contains the fraction sums, ends before the chunk combination \(\gamma\), and the sums are true and do not balance.
By~\cite[Lem.~6.1, 6.2, 7.1, 7.2]{sable}, an assignment that violates no constraint, output constraint, lookup or gather is the execution of \(\FO\) on the committed weights and satisfies the relation, so for a false statement the state after the commitments is doomed.
Each round leaves the doomed set with probability at most: \(19/|\Fq|\) for a sumcheck or GKR round~\cite[Lem.~3.1]{sable}; \(49/|\Fq|\) for a zerocheck point and \(2/|\Fq|\) for its batching coefficients; \(2D/|\Fq|\) for the LogUp challenges, by \cref{lem:tuple} applied to the chunk with the failing lookup (the identity holds with nonzero denominators or a denominator vanishes), with \(D \le 2^{30} + 2^{26}\) for lookups and \(D \le 2^{30}\) for gathers, charged to this round and its 11-bit proof of work; \(1/|\Fq|\) for the chunk combination; and \cref{lem:pcs-ud} for the commitment's rounds.
A transition from (P3), (P4) or (P5) yields a false claim (P2), which the sumcheck rounds keep false down to a false claim on the committed columns, which the opening carries to (P1).
An 11-bit proof of work read from one Poseidon2 element holds with probability \((127 \cdot 2^{13} + 1)/p\), so the LogUp chunks give \(103.8\) bits per hash evaluation and the gathers \(103.9\); the queries give \((3/4 + \eta)^{177} \cdot 128 (127 \cdot 2^{18} + 1)/p^2 = 2^{-103.45}\) with the Poseidon2 transcript, where a query position of \(N_{\mathrm{pos}} = N_G - 1 \le 22\) bits is one squeezed element and \(\eta = (2^{N_{\mathrm{pos}}} - 1)/(2^{N_{\mathrm{pos}}} p) < p^{-1}\) changes the query term by a factor below \((1 + \tfrac{4}{3} p^{-1})^{177} < 1 + 2^{-22}\) (\cref{sec:main-p2}), and \(2^{-103.46}\) with BLAKE3.
The per-round error is thus at most \(2^{-103.4}\) per hash evaluation, and \(2^{-73.4}\) per round without the proofs of work.

\paragraph{The prefix formula.}
\label{app:prefix}
\begin{lemma}[Prefix sums of \(\eq\)]
\label{lem:prefix}
For \(r^{\mathrm{blk}}, r'^{\mathrm{blk}} \in \F^{n_{\mathrm{blk}}}\) and \(0 < N_{\mathrm{blk}} \le 2^{n_{\mathrm{blk}}}\), write \(\theta_i(1) = r^{\mathrm{blk}}_i r'^{\mathrm{blk}}_i\), \(\theta_i(0) = (1 - r^{\mathrm{blk}}_i)(1 - r'^{\mathrm{blk}}_i)\) and \(\bar\theta_i = \theta_i(0) + \theta_i(1)\).
Then, with \(N_{\mathrm{blk}}[j]\) the bit \(j\) of \(N_{\mathrm{blk}}\) (and \(\prod_i \bar\theta_i\) on the left for \(N_{\mathrm{blk}} = 2^{n_{\mathrm{blk}}}\)),
\[
\sum_{\mathbf{x} < N_{\mathrm{blk}}} \eq(r^{\mathrm{blk}}, \mathbf{x})\, \eq(r'^{\mathrm{blk}}, \mathbf{x}) = \sum_{j \,:\, N_{\mathrm{blk}}[j] = 1} \Big(\prod_{i > j} \theta_i(N_{\mathrm{blk}}[i])\Big)\, \theta_j(0)\, \Big(\prod_{i < j} \bar\theta_i\Big).
\]
With \(\theta_i(1) = r^{\mathrm{blk}}_i\), \(\theta_i(0) = 1 - r^{\mathrm{blk}}_i\) and \(\bar\theta_i = 1\), the same formula gives \(\sum_{\mathbf{x} < N_{\mathrm{blk}}} \eq(r^{\mathrm{blk}}, \mathbf{x})\).
\end{lemma}

\begin{proof}
\(\eq(r^{\mathrm{blk}}, \mathbf{x})\, \eq(r'^{\mathrm{blk}}, \mathbf{x}) = \prod_i \theta_i(\mathbf{x}_i)\); group the \(\mathbf{x} < N_{\mathrm{blk}}\) by the highest bit \(j\) where \(\mathbf{x}_j \ne N_{\mathrm{blk}}[j]\), so \(N_{\mathrm{blk}}[j] = 1\), \(\mathbf{x}_j = 0\), the bits above \(j\) are \(N_{\mathrm{blk}}\)'s and those below are free.
\end{proof}

The verifier evaluates \cref{lem:prefix} with \(O(n_{\mathrm{blk}})\) operations: it forms \(\theta_i(0), \theta_i(1)\) and \(\bar\theta_i\), the prefix products \(\mathit{lo}_j = \prod_{i < j} \bar\theta_i\), and scans \(j\) from \(n_{\mathrm{blk}} - 1\) down to 0, keeping \(\mathit{hi} = \prod_{i > j} \theta_i(N_{\mathrm{blk}}[i])\) and adding \(\mathit{hi} \cdot \theta_j(0) \cdot \mathit{lo}_j\) when \(N_{\mathrm{blk}}[j] = 1\); for \(N_{\mathrm{blk}} = 2^{n_{\mathrm{blk}}}\) it returns \(\prod_i \bar\theta_i\) (or 1 without \(r'^{\mathrm{blk}}\)); a test compares it with brute-force sums.

\paragraph{Layers 1 and 2.}
They use the main proof's domain and commitment protocols, with the degree and variable bounds and commitment rows of \cref{tab:budget} (constraint degree at most 3), so clauses (P1) to (P3) apply unchanged; in place of the chunks of (P4) and (P5), which concern the main proof's tables, the single LogUp identity gives the clause
(P4') it ends before \((Z, \beta)\), the committed assignment satisfies every constraint, and some read with a nonzero numerator returns a value other than the one its identifier's writer wrote (or reads an identifier without a writer) or some table lookup with a nonzero numerator has a tuple that is not a row of its table; or it contains \((Z, \beta)\), ends before the domains' fraction sums, and for such an assignment every denominator is nonzero at \((Z, \beta)\) and the LogUp sum there is nonzero.
In the first case \cref{lem:logup-tuple} makes the LogUp function not identically zero, so by \cref{lem:tuple} \((Z, \beta)\) leaves (P4') with probability at most \(2D/|\Fq|\), charged to this round and its 14-bit proof of work (one Poseidon2 element, probability \((127 \cdot 2^{10} + 1)/p\)); after it, some domain's fraction sum is false, which is (P2), or all are true and do not balance, and the verifier's check that the roots balance rejects.
The lemma is applied to an assignment that satisfies the constraints: rows whose numerators the constraints force to zero then contribute no term and every read's numerator is 0 or 1, so the lemma's ``at most one row'' per \((\mathsf{tag}, \mathit{id})\) concerns the live writer rows, which (H5) bounds.
For layer 1 with \(\Ver_1'\) (the bit decompositions, the vocabulary bound, the permutation arguments at \((\chi_1, \chi_2)\), the order and tie range checks and the pick rows, one per block of a block sum, which read the chain accumulated in sorted order at the block's last row, replacing the checks of the statement columns), the doomed set adds:
(P6) the transcript contains the sorted orders, ends before \((\chi_1, \chi_2)\), and for some block-sum call the multiset of tuples \((\mathit{index}, \mathit{block}, \mathit{operand})\) of the array differs from that of its sorted copy.
The \(N_{\mathrm{call}} = 5\) calls (two for the less-than indicator of the targets, one for their one-hot indicator, one for each of the two claims on the embedding output) compare products of \(N_{\mathrm{sort}} \le 2^{14}\) factors, the length of the largest token array.
With the two challenges shared by all calls, each difference of products with differing multisets is a nonzero polynomial of total degree at most \(2 N_{\mathrm{sort}}\), so (P6) is left with probability at most \(2 N_{\mathrm{call}} N_{\mathrm{sort}} / |\Fq| = 2^{-106.6}\), after which the products of some call differ and \(\Ver_1'\) rejects.
If no clause holds, the sorted copies are permutations of the arrays and the range checks make them the sorted orders (\cref{sec:outer-stmt}), so the statement columns are those that layer 1's native verifier computes from \(\st\); this proves \cref{thm:rbr-layers}.

\subsection{The final layer}

A partial transcript of the final layer's interactive proof is doomed (\cref{thm:zkl-sound}) if:
(i) the state of an opening is doomed (\cref{app:pcs});
(ii) the committed columns are defined and the transcript contains a false sumcheck claim, a false claim on the Libra vector, or, for some data column of the common-point opening and some aligned block at the current level of \cref{lem:packed}, a nonzero accumulated error of the claims in that block;
(iii) it ends before \((Z, \beta)\), and the witness vector is not committed, or its committed assignment, with honest values on its padding rows, violates a constraint, makes a read return a value other than the one written, or puts a table lookup outside its table;
(iv) it contains \((Z, \beta)\), ends before the fraction vector is committed, and the committed assignment violates a constraint at a non-padding row, or every denominator \(\phi_l\) of its lookup terms on non-padding rows is nonzero at \((Z, \beta)\) and \(\sum_l \nu_l/\phi_l \ne 0\);
(v) it contains the fraction vector, ends before \(\gamma, \gamma', \lambda, \tau\), and some \(C_{d,i}\) or \(R_{d,\mathcal{G}}\) is nonzero at a non-padding row or \(\mathit{fsum} \ne 0\), where \(\mathit{fsum} = \sum_d \sum_{\mathbf{x}} \sel(\mathbf{x}) \sum_{\mathcal{G}} \mathit{fr}_{d,\mathcal{G}}(\mathbf{x})\);
(vi) it contains \(\gamma, \gamma', \lambda, \tau\), ends before \(\lambda_g\), and \(\Gamma(\tau) \ne 0\) (\(\Gamma\) below).

\begin{proof}[Proof of \cref{thm:zkl-sound}]
Clause (i) is kept by every round of the openings except with the probabilities of \cref{lem:pcs-ud}, and trivially by every other round, the committed words being fixed.
If the circuit is not satisfied for \(X_q\), clause (iii) holds before \((Z, \beta)\).

\emph{The LogUp challenges.}
If the committed assignment violates a constraint at a non-padding row, (iv) holds after \((Z, \beta)\).
Otherwise every constraint holds, so rows whose numerators the constraints force to zero contribute no term and every read's numerator is 0 or 1, and the lemma's ``at most one row'' per \((\mathsf{tag}, \mathit{id})\) concerns the live writer rows, which (H5) bounds; a read or a table lookup is wrong, \cref{lem:padding} turns the gated assignment into one of the original domains with the same lookup terms, and by \cref{lem:logup-tuple} \(\sum_l \nu_l/\phi_l\) is not identically zero; by \cref{lem:tuple} it vanishes at \((Z, \beta)\) with every denominator nonzero with probability at most \((D - 1)/|\Fq|\), and a denominator vanishes with probability at most \(D/|\Fq|\), so (iv) fails after \((Z, \beta)\) with probability at most \(2D/|\Fq|\), charged to this round and its 14-bit proof of work.

\emph{The fractions.}
Whatever fraction vector the prover commits, (iv) implies (v) or (i): if every constraint holds and \(R_{d,\mathcal{G}} = 0\) on every non-padding row, then, every denominator being nonzero, \(\mathit{fr}_{d,\mathcal{G}} = \sum_{l \in \mathcal{G}} \nu_l/\phi_l\) on those rows and \(\mathit{fsum} = \sum_l \nu_l/\phi_l \ne 0\).

\emph{The combination.}
Let \(\Gamma(\tau) = \sum_d \mle{(\sel \cdot C_{\gamma, d})}(\tau_{< n_d}) + \lambda\, \mathit{fsum}\) with \(C_{\gamma, d} = \sum_i \gamma_{d,i} C_{d,i} + \sum_{\mathcal{G}} \gamma'_{d,\mathcal{G}} R_{d,\mathcal{G}}\), so that \(\sum_{\mathbf{x}} \sum_d 2^{n_d - N_V} H_d(\mathbf{x}_{<n_d}) = \Gamma(\tau)\).
On a Boolean point \(\mathbf{x}\), \(\Gamma(\mathbf{x})\) is an affine function of the independent \(\gamma\)'s, drawn after every commitment.
If a constraint fails at a non-padding row \(\mathbf{x}^*\), the coefficient of one \(\gamma_{d^*, i}\) (or \(\gamma'_{d^*,\mathcal{G}}\)) at a point \(\mathbf{x}\) extending \(\mathbf{x}^*\) is nonzero, so \(\Gamma(\mathbf{x}) = 0\) with probability at most \(1/|\Fq|\); otherwise \(\Gamma \equiv \lambda\, \mathit{fsum}\), which vanishes only if \(\lambda = 0\).
A nonzero multilinear \(\Gamma\) vanishes at the random \(\tau\) with probability at most \(N_V / |\Fq|\), so (v) implies (vi) except with probability \((2 + N_V)/|\Fq|\).

\emph{The mask.}
The claimed total is \(\lambda_g G\) with \(G\) sent before \(\lambda_g\), and the true total is \(\Gamma(\tau) + \lambda_g \sum_{\mathbf{x}} g(\mathbf{x})\) for the committed \(g\); when \(\Gamma(\tau) \ne 0\) their difference is a nonzero polynomial of degree at most 1 in \(\lambda_g\), so (vi) implies (ii) except with probability \(1/|\Fq|\).
The sumcheck keeps a false claim false except with probability \(\deg_g / |\Fq|\) per round and ends in a false claim on the committed columns, the fraction columns \(\mathit{fr}_{d,\mathcal{G}}\) and \(g\), of some slot or of \(g(r)\), which the openings carry to (i) except with the errors of \cref{lem:packed,lem:point-sound} and of the Libra opening (\cref{lem:pcs-ud}).

\emph{The levels.}
Each term of \cref{tab:budget} without its proof of work is at most \(2^{-73.8}\), attained by the queries, \((9/16)^{89} = 2^{-73.877}\).
In the transform an \(N_{\mathrm{pow}}\)-bit proof of work before a challenge makes each attempt at it cost \(2^{N_{\mathrm{pow}}}\) hash evaluations~\cite{bgkttz23}: the query and LogUp rows become \(2^{-103.877}\) and \(2^{-110.9}\) per evaluation, and every other row is below \(2^{-119}\) without a proof of work.
\end{proof}

\begin{lemma}[Packed claims]
\label{lem:packed}
Let a data column hold slots \(s\) of sizes \(2^{n_s}\) at aligned offsets \(o_s 2^{n_s}\), and let each slot's claim \(v_s\) be fixed before \(r_{n_s}, \ldots, r_{N_V - 1}\) are drawn.
If some claim is false, the column's combined claim \(\sum_s \eq(r_{[n_s, N_V)}, o_s)\, v_s\) equals its true evaluation at \(r\) with probability at most \((N_V - \min_s n_s)/|\Fq|\).
\end{lemma}

\begin{proof}
The difference is \(\mathrm{dif} = \sum_s \eq(r_{[n_s, N_V)}, o_s)\, \mathit{err}_s\) with errors \(\mathit{err}_s\), each fixed before the coordinates its coefficient uses.
By induction on the column's top variable: every slot with \(n_s < N_V\) lies in the lower or the upper half, so \(\mathrm{dif} = (1 - r_{N_V - 1})\, \mathrm{dif}^{\mathrm{lo}} + r_{N_V - 1}\, \mathrm{dif}^{\mathrm{hi}}\) with the differences of the two halves, fixed before \(r_{N_V - 1}\) (a slot with \(n_s = N_V\) fills the column and \(\mathrm{dif} = \mathit{err}_s\)).
If they are not both zero, \(\mathrm{dif} = 0\) with probability at most \(1/|\Fq|\); if both are zero, the half that contains a false claim satisfies the hypothesis with one variable less.
\end{proof}

\begin{lemma}[Soundness of the common-point opening]
\label{lem:point-sound}
Assume the trees are binding.
Write \(v_{\mathrm{vec}, h}\) for the combined claim of data column \(h\) of a vector (\cref{lem:packed}), \(v_\Psi\) for the prover's value of \(\mle{\Psi}(r, 0)\), and \(V' = \sum_{\mathrm{vec}} \mu_{\mathrm{vec}} \sum_h \eq(z, h)\, v_{\mathrm{vec}, h} + \zeta v_\Psi\) for the value that BaseFold opens.
If the stacked tuple of the three vectors and \(\Psi\) is not within leaf distance \(\delta\) of the code, or it is and some combined claim or \(v_\Psi\) is false, the verifier accepts with probability at most \(\big((N_K + 1) + (N_K + 4)\, N_{\mathrm{cw}}\big)/|\Fo| + (N_V + 1)(N_{\mathrm{cw}} + 2)/|\Fo| + \epsilon_{\mathrm{query}}\), where \(N_K\) is the number of column-index bits, \(N_{\mathrm{cw}}\) the codeword length and \(\epsilon_{\mathrm{query}} = (9/16)^{89}\) the query term.
\end{lemma}

\begin{proof}
BaseFold folds \(\Phi' = \sum_{\mathrm{vec}} \mu_{\mathrm{vec}} U^z_{\mathrm{vec}} + \zeta \Psi\) with \(U^z_{\mathrm{vec}} = \sum_h \eq(z, h)\, U_{\mathrm{vec}, h}\) (a vector with fewer data columns is padded with zero columns).
The challenge \(z\) is a step (b) of \cref{lem:pcs-ud} on the family whose word \(h\) is \((U_{1,h}, U_{2,h}, U_{3,h}, \Psi)\), \(\Psi\) being kept since the coefficients \(\eq(z, \cdot)\) sum to 1: except with probability \(N_K (N_{\mathrm{cw}} + 1)/|\Fo|\), the tuple \((U^z_1, U^z_2, U^z_3, \Psi)\) is far, or close with the combined decoding and with combined claim errors \(\sum_h \eq(z, h)\, \mathit{err}_{\mathrm{vec}, h}\) not all zero; the coefficients \((\mu, \zeta)\) are a step (a) with \(m = 4\), probability \((4 N_{\mathrm{cw}} + 1)/|\Fo|\).
So, except with probability \(\big((N_K + 1) + (N_K + 4) N_{\mathrm{cw}}\big)/|\Fo|\), \(\Phi'\) is far or \(V'\) is false for its decoding, and BaseFold's \(N_V + 1\) rounds and its queries accept with probability at most \((N_V + 1)(N_{\mathrm{cw}} + 2)/|\Fo| + \epsilon_{\mathrm{query}}\) by \cref{lem:pcs-ud}(c, d).
\end{proof}

\section{Assumptions and Proof of the Composition Theorem}
\label{app:composed}

Two properties, (H3) and (H4), connect a satisfied recorded circuit to an accepting verifier.

\begin{assumption}[Faithful circuits]
\label{ass:faithful}
An assignment that satisfies layer 1's recorded circuit for public input \(X_1 = \st\) determines a main proof \(\pi_0\) that passes the main verifier's proof checks for \(\st\), every such check being a constraint of the circuit (the policy's checks of the statement are excluded, \cref{lem:batch}).
For layer 2 and for the final layer, an assignment that satisfies the layer's recorded circuit for public input \(X\) determines a public input \(X'\) and a proof \(\pi'\) of the layer it verifies (layer 1 and layer 2, respectively) that the verifier of that layer accepts, every check of that verifier on its proof being a constraint of the circuit, with \(X\) the values that the layer publishes; for layer 2 the verifier is \(\Ver_1'\), whose challenges \((\chi_1, \chi_2)\) are those of the transcript of \(\pi'\) (here \(\pi' = \pi_1\)).
This includes the two inputs that (H3) names.
\end{assumption}

The recorder makes this plausible by construction (\cref{sec:l1-record,sec:outer}); \cref{ass:faithful} is the analogue, for a recorded circuit, of the statement that a hand-written verifier circuit implements its verifier.
Every layer's transcript absorbs its public input, and its label names its role and soundness parameters; the final layer's transcript absorbs the digest of its whole key, and each layer pins the key it verifies (\cref{sec:outer}), so the published digest of the final key fixes every circuit.
That the circuits it fixes compute their verifiers is the assumption (H3), which includes that the verifier's domains of layers 1 and 2 have the prover's structure, which their keys do not bind.

\paragraph{Tests.}
\label{app:faithful}
Besides the coverage check and the pins (\cref{sec:l1-record}), a malicious-prover harness faults each class of check of the main verifier and the committed witness, and substitutes statements that name other tokens, on three small models (dense, QK-normalized, mixture-of-experts): the native verifier rejects every faulty proof, and layer 1's constraints fail under records made from the same and from another statement; at every measured shape the circuit recorded from one main proof verifies a main proof on uniformly random tokens (\cref{sec:eval}).
The tests do not establish (H3): the coverage check is only necessary, the opening's point-reduction rounds are tested only through the values they reduce, the liveness of assertions reached after an earlier check is not tested, each class is faulted at one or two messages, and the harness runs on small models only.
The released repository documents each test.

\begin{assumption}[Fiat--Shamir for the recursive layers]
\label{ass:fs}
For layer \(k \in \{1, 2\}\), the Fiat--Shamir transform of its interactive proof with the Poseidon2 transcript (for layer 1 with \(\Ver_1'\)) is an argument of knowledge for \(\Rel_k\): from a prover that makes \(Q\) hash evaluations (including its proof-of-work attempts), whether or not they are part of another circuit's witness, and outputs a public input of its choice with a proof that the verifier accepts with probability \(\epsilon\), a straight-line extractor, which reads the prover's hash evaluations and does not rerun it, obtains a witness for that public input with probability at least \(\epsilon - Q \cdot 2^{-103.4} - Q^2 \cdot 2^{-244}\).
The prover's Poseidon2 evaluations inside a circuit's witness behave, for collisions of the statement commitments, as queries to the ideal permutation.
For the main proof (\(k = 0\)), the transform with Poseidon2 is sound against such provers: a prover that outputs a statement \(\st\) and a main proof that passes the main verifier's proof checks for \(\st\) outputs, except with probability \(Q \cdot 2^{-103.4} + Q^2 \cdot 2^{-244}\), a statement for which the relations that those checks establish hold.
\end{assumption}

The loss in \cref{ass:fs} is that of \cref{thm:rbr-layers} and presumes (H5).
It is the heuristic of every deployed recursive proof system: a circuit evaluates Poseidon2 itself, so the prover's evaluations are not oracle queries an extractor could read, and our protocols are not analyzed in models that make recursion provable~\cite{aro}.
Fiat--Shamir fails for contrived protocols~\cite{gk03}; the attack of~\cite{krs25}, a functionally equivalent circuit that hashes the commitment to its own input, does not carry over informally, since our circuits are fixed by the key and recorded from the honest verifier, every witness column is committed before the first challenge, and the hashes inside layer \(k + 1\)'s circuit start from layer \(k\)'s label, a sponge different from layer \(k + 1\)'s transcript.

\begin{lemma}[Batch independence]
\label{lem:batch}
Assume that \(\FO\) processes the sequences of a batch independently: attention is per sequence and causal, every quantization exponent is a constant of the model or computed from the row it scales, with no statistic taken over the batch, and a mixture-of-experts layer routes each token by its own hidden state, with no expert capacity limit and no dropped tokens (as in the models we evaluate, \cref{sec:model}).
If a main proof for a batch statement \(\st\) passes the main verifier's proof checks and the relations those checks establish hold, every token of every sequence of \(\st\) is below the vocabulary, and sequence \(q\) of \(\st\) passes the policy's checks, then \(y_q\) is the greedy output of \(\FO\) on \(x_q\) under the weights the proof is bound to, whatever the other sequences of \(\st\) are.
\end{lemma}

\begin{proof}
The relations that the main verifier's proof checks establish (\cref{thm:rbr-layers}) are, per position, the relation of each layer's output to its inputs and the weights, and the output layer's greedy relation between each sequence's logits and its targets.
By the assumption on \(\FO\), every relation of a position of sequence \(q\) involves only positions of sequence \(q\), and the vocabulary bound on every sequence keeps the block sums of the output layer and the embedding inside each sequence's rows (a token of another sequence beyond the vocabulary could otherwise move a block sum into sequence \(q\)'s rows).
With the policy's checks on sequence \(q\), these relations are exactly greedy decoding of \(x_q\).
\end{proof}

\begin{proof}[Proof of \cref{thm:composed}]
In \(\Rel_1\), layer 1's statement columns are computed from \(X_1 = \st\) as its native verifier computes them; \(X_2 = (\gc(\hd), \sqc(x_0, y_0), \ldots)\), and the final layer's public input for client \(q\) is \(X_q\).
Each extractor runs its prover once and reads its hash evaluations, so the prover derived from it makes the same \(Q\) evaluations, and the composed extractor, of depth 3, runs in polynomial time.

\emph{Step 1: the final proof.}
Let \(\Pro^*\) make the client accept \(X_q\) with probability \(\epsilon\).
By \cref{thm:zkl-ks}, an extractor \(\mathcal{E}_{\mathrm{fin}}\) with access to \(\Pro^*\)'s BLAKE3 evaluations outputs \(w_{\mathrm{fin}}\) with \((X_q, w_{\mathrm{fin}}) \in \Rel_{\mathrm{fin}}\) with probability at least \(\epsilon - Q \cdot 2^{-103.8} - Q^2 \cdot 2^{-235}\).
By \cref{ass:faithful}, \(w_{\mathrm{fin}}\) determines a layer-2 public input \(X_2\) and proof \(\pi_2\) that layer 2's verifier accepts, with the final layer's published rows equal to rows \(0, 1, 2 + 2q, 3 + 2q\) of \(X_2\); since the client checked them, \(X_2\) contains \(\gc(\hd)\) and, at sequence \(q\), \(\sqc(x_q, y_q)\).

\emph{Step 2: layer 2.}
The algorithm that runs \(\mathcal{E}_{\mathrm{fin}}\) and outputs \((X_2, \pi_2)\) is a prover for layer 2 that succeeds with the probability of step 1, and its hash evaluations are those of \(\Pro^*\), since \(\mathcal{E}_{\mathrm{fin}}\) only reads them, inside or outside a circuit's witness, the case that \cref{ass:fs} assumes.
By \cref{ass:fs} for layer 2, an extractor \(\mathcal{E}_2\) obtains \(w_2\) with \((X_2, w_2) \in \Rel_2\), losing \(Q \cdot 2^{-103.4} + Q^2 \cdot 2^{-244}\).
By \cref{ass:faithful}, \(w_2\) determines a batch statement \(\st\) (its zero padding included, which layer 2 asserts zero) and a proof \(\pi_1\) that \(\Ver_1'\) accepts for \(\st\), and layer 2's circuit computed \(X_2\) from \(\st\): its first entry is \(\gc\) of \(\st\)'s head and its entry \(b\) is \(\sqc\) of \(\st\)'s sequence \(b\), also checked against the commitment in \(\st\)'s label.
Layer 2 asserts the head's \(C_W\) and \(h_{\mathrm{circ}}\) against constants of its key, and layer 1 pins the caps of the weights of that \(C_W\) (\cref{sec:l1-record,sec:outer-stmt}), so the head names the model whose weights the main proof is bound to.
If \(\st\)'s head differs from \(\hd\), or its sequence \(q\) from \((x_q, y_q)\), two distinct inputs of the Poseidon2 sponge with the same domain tag and length have equal outputs.
Following the two absorptions backwards, there is a last permutation evaluation at which their inputs differ, and the outputs there agree on a half: the first eight elements if it is the last evaluation, the last eight (the capacity, from which the next, equal, inputs continue) otherwise.
Layer 2 computes \(\sqc\) inside its circuit, so one of the two absorptions may consist of rows of a witness, which (H1) alone does not treat as oracle queries; the bound treats such evaluations as queries, which \cref{ass:fs} and (H4) assume. A standard-model alternative is to assume directly that the Poseidon2 sponge is collision resistant with this bound for adversaries of \(Q\) evaluations.
Under (H1), extended by (H4) to the evaluations inside a witness, each answer is uniform among at least \(p^{16} - Q\) values, so two given evaluations agree on a given half with probability at most \(p^8/(p^{16} - Q)\), and over the at most \(Q^2/2\) pairs of evaluations and two halves \(\epsilon_{\mathrm{cr}} \le Q^2 (1 + 2^{-200})/p^8\).
The collision event is contained in the event \(E\) of \cref{lem:tree} when the same evaluations are counted, also for inverse queries: an inverse query's answer is its input, and its matching the chain's capacity half (the fixed initial capacity or a half of the preceding output) is the event \(E\).

\emph{Step 3: layer 1.}
Likewise, \(\mathcal{E}_1\) applied to the prover that outputs \((\st, \pi_1)\) yields, by \cref{ass:fs} for layer 1 with \(\Ver_1'\), \(w_1\) with \((\st, w_1) \in \Rel_1\), losing \(Q \cdot 2^{-103.4} + Q^2 \cdot 2^{-244}\), and by \cref{ass:faithful} \(w_1\) determines a main proof \(\pi_0\) that passes the main verifier's proof checks for \(\st\), with every token of every sequence of \(\st\) below the vocabulary (layer 2's bound).

\emph{Step 4: the main proof.}
The algorithm that outputs \((\st, \pi_0)\) is a prover for the main proof whose Poseidon2 evaluations are part of the witnesses of layers 1 and 2.
By \cref{ass:fs} for \(k = 0\), except with probability \(Q \cdot 2^{-103.4} + Q^2 \cdot 2^{-244}\) the relations that the main verifier's proof checks establish hold for \(\st\); the client checked sequence \(q\) against the policy, and \cref{lem:batch} gives that \(y_q\) is the greedy output of \(\FO\) on \(x_q\) under the weights committed by \(C_W\) (the policy in \(\hd\) fixes greedy decoding).

Summing the losses gives the bound.
Since \(3 \cdot 2^{-103.4} + 2^{-103.8} < 2^{-101.49}\) and, for \(Q \le 2^{100}\), the quadratic terms are below \(Q \cdot 2^{-134}\), the loss is below \(Q \cdot 2^{-101.4}\).
Steps 2 to 4 and \(\epsilon_{\mathrm{cr}}\) use (H1) with (H4), and step 1 is a theorem in the random-oracle model for BLAKE3; as in every recursive argument, no single idealized model covers the whole composition.
\end{proof}

\section{Knowledge Soundness of the Final Layer}
\label{app:ks}

We prove \cref{thm:zkl-ks} by the BCS transformation~\cite{bcs16} with round-by-round knowledge soundness~\cite{cms19,fractal} (a textbook treatment is~\cite{cy24}), written out because the final layer's trees, transcript and proofs of work share one oracle.

\paragraph{Model.}
BLAKE3 is the random oracle \(\mathcal{H}\) of (H2), a query reading a prefix of a string's output stream.
The final layer hashes transcript prefixes, encoded injectively with each message preceded by its length in 8 bytes; a challenge that needs more output than one read continues from the output on the prefix followed by the tag \texttt{squeeze} and the first 32 bytes of the previous output.
A proof of work evaluates \(\mathcal{H}(\mathcal{H}(\mathsf{str}) \,\|\, \mathit{nonce})\) for the transcript's string \(\mathsf{str}\), and the next challenge is read from \(\mathsf{str}\) extended by the encoded nonce.
Tree inputs (leaf chunks, chain links, pairs of children) are not domain-separated, so the verifier and the extractor read every tree by its shape, which the key fixes.
The longest string that the protocol hashes is a transcript prefix, so \(\Lambda < 2^{20}\); an adversary's query on a string of \(N_{\mathrm{byte}}\) bytes counts \(\lceil N_{\mathrm{byte}} / \Lambda \rceil\) times in \(Q\), its work in units of \(\Lambda\) bytes.

\paragraph{Round-by-round knowledge soundness.}
Let the extractor \(\mathcal{E}_{\mathrm{rbr}}\) of a partial transcript decode the witness vector if it is committed and its tuple is within leaf distance \(\delta\) of the code (column by column, for instance by the Berlekamp--Welch algorithm, since leaf distance bounds point distance), unpack its slots into the domains' witness columns, and replace the padding rows by honest values; otherwise it outputs nothing.
The honest padding rows depend only on the key: they are row-local, their statement columns are zero and their lookup numerators vanish (\cref{lem:padding}), so the rows of any honest assignment for the key serve.
The doomed predicate of \cref{thm:zkl-sound}, extended to complete transcripts by ``doomed if the verifier rejects'', satisfies
(K1) the empty transcript is doomed for every public input (clause (iii)); and
(K2) for every doomed partial transcript \(\mathsf{tr}\) that is empty or ends with a challenge, and every next prover message \(\mathsf{msg}\) such that \(\mathcal{E}_{\mathrm{rbr}}(\mathsf{tr}, \mathsf{msg})\) is not a witness, the next challenge leaves the doomed set with probability at most the round's term \(\epsilon_i\) in \cref{tab:budget}, without its proof of work.
(K2) holds because the proof of \cref{thm:zkl-sound} bounds every round's escape from any doomed state, except at \((Z, \beta)\), where it uses that the committed assignment is not a witness, which is the hypothesis on \(\mathcal{E}_{\mathrm{rbr}}\); the query round's term is \cref{lem:pcs-ud}(d).
By \cref{tab:budget}, \(\max_i \epsilon_i^{\mathrm{h}} \le 2^{-103.8}\).

\begin{proof}[Proof of \cref{thm:zkl-ks}]
\emph{The extractor.}
\(\mathcal{E}\) runs \(\tilde\Pro\), answering its queries by lazy sampling and recording them, runs the verifier on the output (recording its queries too), and stops if it rejects.
For every tree whose cap is in the proof and each position, it starts from the cap entry, finds the recorded query whose answer is the current node, reads the child on the position's side from that query's input as the shape prescribes, and continues to the leaf digest and through the chunk chain to the leaf's symbols; a position at which a step finds no query gets the symbol 0.
It applies \(\mathcal{E}_{\mathrm{rbr}}\) to the output proof's transcript with the extracted words as oracles, in time polynomial in the proof size and \(Q\).

\emph{A bad event.}
Let \(\mathsf{Bad}\) be the event that the first 256 bits of some query's answer equal those of an earlier answer, a 32-byte substring of an earlier input at a byte offset, or one of at most \(Q\) fixed values of the verifier (initial values, the key digest and the digests of the setup's trees, whose queries \(Q\) counts).
A new answer is uniform and independent of everything before it; with the weighting of \(Q\), the earlier inputs of a run have at most \(Q \Lambda\) byte offsets in all, so before each query there are at most \(Q (\Lambda + 1) + Q\) such values, and over at most \(Q\) queries \(\Pr[\mathsf{Bad}] \le (\Lambda + 2)\, Q^2\, 2^{-256}\).
Assume \(\neg \mathsf{Bad}\).

\emph{Binding and order.}
An accepting opening recomputes, by queries, the chain from the leaf's symbols to the cap entry; no two queries have the same answer, so from the cap entry down each node is the answer of exactly one query, the one the extractor finds, and the opened leaf is the extracted one.
The query that produces a node precedes every query whose input contains it, since otherwise its answer would equal a substring of an earlier input; by induction from the cap entry, every query that a tree's extraction uses precedes the first query containing its cap, in particular the derivation of the first challenge after the commitment.
So the extracted words of a commitment are fixed before any challenge that depends on it, and the verifier's checks on the output are those of the interactive verifier on the extracted words.

\emph{No escape.}
A query that derives a challenge (the first read of its output) has a string that encodes a partial transcript \(\mathsf{tr}\), empty or ending with a challenge, a prover message \(\mathsf{msg}\) and, if the round has a proof of work, a nonce.
At that moment \(\mathsf{tr}\), \(\mathsf{msg}\) and the extracted words of their caps are fixed, hence so are the doomed status of \(\mathsf{tr}\) and \(\mathcal{E}_{\mathrm{rbr}}(\mathsf{tr}, \mathsf{msg})\).
If the string is new, the challenge is read from a fresh uniform output (over several squeezes, from fresh outputs under \(\neg \mathsf{Bad}\); for BLAKE3's challenge sampling, uniform conditioned on the sampling succeeding, \cref{sec:zkl-pcs}).
Let \(\mathrm{Esc}\) be the event that for some such query \(\mathsf{tr}\) is doomed, \(\mathcal{E}_{\mathrm{rbr}}(\mathsf{tr}, \mathsf{msg})\) is not a witness, the challenge takes \(\mathsf{tr}\) out of the doomed set, and, if the round has a proof of work, the nonce passes.
By (K2), a query of a round without a proof of work contributes at most \(\epsilon_i\).
For a round with an \(N_{\mathrm{pow},i}\)-bit proof of work, the proof-of-work string \(\mathcal{H}(\mathsf{str}) \| \mathit{nonce}\) and the challenge's string differ, so both outputs are fresh and independent at the first query of either, and a pair (challenge string, nonce) escapes with probability at most \(2^{-N_{\mathrm{pow},i}} \epsilon_i\); we charge it to that first query, and under \(\neg\mathsf{Bad}\) a query is the first query of at most one pair, since \(\mathcal{H}(\mathsf{str})\) determines \(\mathsf{str}\).
So \(\Pr[\mathrm{Esc}] \le Q \max_i \epsilon_i^{\mathrm{h}}\); an escape whose nonce fails does not matter, since the verifier rejects that nonce.

\emph{Extraction.}
Assume \(\neg \mathsf{Bad}\), \(\neg \mathrm{Esc}\) and that the verifier accepts, and let \(\mathsf{tr}_0, \ldots, \mathsf{tr}_{N_{\mathrm{ch}}}\) be the partial transcripts of the output proof (\(\mathsf{tr}_i\) after the \(i\)-th challenge), with the extracted words as oracles, and \(\mathsf{msg}_1, \ldots, \mathsf{msg}_{N_{\mathrm{ch}}}\) its prover messages.
If \(\mathcal{E}_{\mathrm{rbr}}(\mathsf{tr}_{i-1}, \mathsf{msg}_i)\) is a witness for some \(i\), so is \(\mathcal{E}\)'s output, since \(\mathcal{E}_{\mathrm{rbr}}\) depends only on the witness vector's commitment in \(\mathsf{msg}_1\).
Otherwise \(\mathsf{tr}_0\) is doomed by (K1), and since each challenge of the output was derived by a recorded query whose proof of work, if any, passes, and that query did not escape, each \(\mathsf{tr}_i\) is doomed; then the complete transcript is doomed, so the interactive verifier rejects on the extracted words, and so does the verifier of the output, a contradiction.
Hence \(\mathcal{E}\) fails on an accepted output only on \(\mathsf{Bad} \cup \mathrm{Esc}\); with \(\Lambda < 2^{20}\), \((\Lambda + 2) 2^{-256} < 2^{-235}\).
\end{proof}

The extractor is straight-line and outputs a witness for the public input that the prover chose, so \cref{thm:zkl-ks} is the statement that \cref{ass:fs} makes for the other layers, with \(Q^2 \cdot 2^{-235}\) in place of \(Q^2 \cdot 2^{-244}\), and \cref{thm:composed} uses it in that form.

\section{Proof of Zero Knowledge}
\label{app:zk}

The honest prover samples, independently and uniformly, the padding entries of every witness and fraction base column (\cref{sec:zkl-pad,sec:zkl-logup}), the coefficients of the \(g_j\) in \(\Fq\) (\cref{sec:zkl-sumcheck}), and the random upper halves of the hiding data columns, the randomizer \(\Psi\), the Libra vector's random half and its \(\Fo\)-valued mask, and the salts (\cref{sec:zkl-pcs}); everything it sends is a deterministic function of these, the witness, the public input and the verifier's challenges.

\subsection{Uniform claims and the masked sumcheck}

\begin{lemma}[Spanning]
\label{lem:span}
Let \(\mathbb{K}\) be a finite extension of \(\Fp\), of degree \([\mathbb{K} : \Fp]\), and \(r_0, \ldots, r_{N_\Pi - 1}\) uniform in \(\mathbb{K}\).
The \(\Fp\)-span of \(\{\eq(r, \mathbf{x}) : \mathbf{x} \in \bits^{N_\Pi}\}\) is all of \(\mathbb{K}\) except with probability at most \(\sum_{i \le [\mathbb{K} : \Fp] - 2} \binom{N_\Pi}{i} p^{-(N_\Pi - i)}\).
For \(\mathbb{K} = \Fq\) and \(N_\Pi = 6\) this is below \(22\,p^{-4} \approx 2^{-119.5}\).
\end{lemma}

\begin{proof}
The span of \(\{\eq(r, \mathbf{x})\}_{\mathbf{x}}\) equals that of the monomials \(\prod_{j \in \mathcal{J}} r_j\), \(\mathcal{J} \subseteq [N_\Pi]\), since each family is an integer combination of the other (\(\prod_{j \in \mathcal{J}} r_j = \sum_{\mathbf{x} \supseteq \mathcal{J}} \eq(r, \mathbf{x})\)).
Let \(\mathcal{M}_0 = \Fp\) and \(\mathcal{M}_{j+1} = \mathcal{M}_j + r_j \mathcal{M}_j\), the span of the monomials in \(r_0, \ldots, r_j\).
If \(\dim \mathcal{M}_j < [\mathbb{K} : \Fp]\), then \(\dim \mathcal{M}_{j+1} = \dim \mathcal{M}_j\) only if \(r_j \mathcal{M}_j \subseteq \mathcal{M}_j\), which, since \(1 \in \mathcal{M}_j\), implies \(r_j \in \mathcal{M}_j\): probability at most \(p^{\dim \mathcal{M}_j - [\mathbb{K} : \Fp]} \le p^{-1}\) given \(r_0, \ldots, r_{j-1}\).
Each step that does not stall raises the dimension by at least one, so \(\dim \mathcal{M}_{N_\Pi} < [\mathbb{K} : \Fp]\) allows at most \([\mathbb{K} : \Fp] - 2\) non-stalling steps and requires at least \(N_\Pi - [\mathbb{K} : \Fp] + 2\) stalls; a union bound over the positions of the non-stalling steps gives the claim.
\end{proof}

With \(N_\Pi = 4\) or \(5\) the bound is only \(2^{-59.3}\) or \(2^{-89.6}\), hence the six free padding variables of every domain.

\begin{lemma}[Uniform evaluations]
\label{lem:uniform}
For a domain \(d\) of \(n_d\) variables whose padding rows contain the rows with their top \(n_d - N_\Pi\) bits set and their other \(N_\Pi \ge 6\) bits free (its last 64 rows, \(N_\Pi = 6\); or, if extended, its upper half, \(N_\Pi = n_d - 1 \ge 6\)), there is a set of challenge points \(r_{< n_d}\) of probability at most \((n_d - N_\Pi) / |\Fq| + 22\,p^{-4}\), those with \(\prod_{i \ge N_\Pi} r_i = 0\) or whose coefficients \(\eq(r_{< N_\Pi}, \cdot)\) fail to span \(\Fq\) over \(\Fp\), outside which the claims at \(r_{< n_d}\) of the domain's witness columns and fraction base columns are uniform and independent in \(\Fq\), given the witness and all other randomness of the prover.
\end{lemma}

\begin{proof}
With \(\Pi\) the domain's padding rows, a column's claim is
\[\textstyle \sum_{\mathbf{x} \notin \Pi} \eq(r, \mathbf{x}) w(\mathbf{x}) + \sum_{\mathbf{x} \in \Pi} \eq(r, \mathbf{x})\, \mathit{pad}_{\mathbf{x}},\]
with its own uniform base-field padding entries.
For the padding rows with the top \(n_d - N_\Pi\) bits set, \(\eq(r, \mathbf{x}) = \prod_{i \ge N_\Pi} r_i \cdot \eq(r_{< N_\Pi}, \mathbf{x}_{< N_\Pi})\), so the \(\Fp\)-linear map \(\mathit{pad} \mapsto \sum_{\mathbf{x}} \eq(r, \mathbf{x})\, \mathit{pad}_{\mathbf{x}}\) onto \(\Fq\) is surjective when these coefficients span \(\Fq\) (\cref{lem:span}); other padding rows only add to the image.
A surjective linear image of a uniform vector is uniform, and the columns' paddings are independent.
\end{proof}

\begin{lemma}[Masked sumcheck]
\label{lem:libra}
Number rounds, polynomials \(g_j\) and coordinates \(r_j\) from 0 to \(N_V - 1\), round \(j\) binding \(r_j\) (\cref{sec:zkl-sumcheck}).
Fix the challenges \(\gamma, \gamma', \lambda, \tau, r\) and \(\lambda_g \ne 0\), the witness and the padding.
Over the uniform coefficients of the \(g_j\), the messages \(G, \mathit{rp}_0, \ldots, \mathit{rp}_{N_V - 1}\) and the value \(g(r)\) are distributed as follows: \(G\) is uniform; each \(\mathit{rp}_j\) is uniform among polynomials of degree at most \(\deg_g\) with \(\mathit{rp}_j(0) + \mathit{rp}_j(1) = \mathit{cl}_j\), where \(\mathit{cl}_0 = \lambda_g G\) and \(\mathit{cl}_{j+1} = \mathit{rp}_j(r_j)\); and \(g(r) = (\mathit{cl}_{N_V} - H(r))/\lambda_g\), where \(H(r) = \sum_d 2^{n_d - N_V} H_d(r_{< n_d})\).
\end{lemma}

\begin{proof}
Write \(g_j = \frac{1}{2} \bar g_j + g^\circ_j\) with \(\bar g_j = g_j(0) + g_j(1)\) and \(g^\circ_j\) in the \(\deg_g\)-dimensional space of polynomials of degree at most \(\deg_g\) with \(g^\circ_j(0) + g^\circ_j(1) = 0\); \(\bar g_j\) is uniform in \(\Fq\) and \(g^\circ_j\) uniform in that space, independently, and \(G = 2^{N_V - 1} \sum_j \bar g_j\) is uniform.
After round \(j\) binds \(r_j\), \(N_V - 1 - j\) variables remain free, so
\[
\mathit{rp}_j(Y) = A_j(Y) + \lambda_g\, 2^{N_V - 1 - j}\Big(\sum_{i < j} g_i(r_i) + \tfrac{1}{2} \bar g_j + g^\circ_j(Y)\Big) + \lambda_g\, 2^{N_V - 2 - j} \sum_{i > j} \bar g_i,
\]
with \(A_j\) the honest round polynomial of the \(H\) part.
Given \(G\), \(\mathit{rp}_0, \ldots, \mathit{rp}_{j-1}\) and the claims sent so far, \(\lambda_g\, 2^{N_V - 1 - j} g^\circ_j\) is uniform in the space of \(g^\circ_j\), which enters none of them, so \(\mathit{rp}_j\) is uniform in the affine space that its sum condition defines; and \(\mathit{cl}_{N_V} = H(r) + \lambda_g g(r)\) by construction.
\end{proof}

\subsection{The masked openings}

A hat denotes the polynomial whose coefficients are a message, \(\hat{\mathcal{D}}(Y) = \sum_i \mathcal{D}[i]\, Y^i\), so a codeword symbol at \(\omega\) is \(\hat{\mathcal{D}}(\omega)\).
In both openings a claim is a linear functional of the data that vanishes on every random half and every mask.
In the \emph{hybrid}, the digests of unopened leaves of the salted trees are replaced by independent uniform digests.

\begin{lemma}[Hiding of the common-point opening]
\label{lem:masked}
Fix the challenges of the common-point opening, with \(\zeta \ne 0\), and suppose \(4 N_Q \le 2^{N_V}\).
In the hybrid, for any two data assignments of the witness and fraction vectors with equal claims, the opening's views (caps, \(\mle{\Psi}(r, 0)\), BaseFold's messages, oracle caps and final message, and the opened leaves with their salts and paths) have the same distribution over the random halves \(\mathcal{N}\), \(\Psi\) and the salts \(\sigma\).
\end{lemma}

\begin{proof}
Let \(\mathcal{K}\) be the difference of the data, whose claims are zero, and \(\mathcal{W}\) the at most \(4 N_Q\) opened codeword positions.
For each data column \(h\), the matrix \((\omega^{2^{N_V} + i})_{\omega \in \mathcal{W},\, i < 2^{N_V}}\) is a diagonal matrix of nonzero powers times a Vandermonde matrix on distinct points, of full row rank, so some \(\xi_{\mathcal{N},h}\) makes \(\hat{\Theta}_h = 0\) on \(\mathcal{W}\) for \(\Theta_h = (\mathcal{K}_h \,\|\, \xi_{\mathcal{N},h})\); \(\Theta\) changes no claim, since claims are at \(\mathbf{x}_R = 0\), where \(\Theta = \mathcal{K}\).
Let \(\xi_\Phi = \sum_{\mathrm{vec}} \mu_{\mathrm{vec}} \sum_h \eq(z, h)\, \Theta_{\mathrm{vec}, h}\), an \(\Fo\)-valued message, and \(\xi_\Psi = -\xi_\Phi / \zeta\); since \(\Psi\) is uniform over \(\Fo\)-valued messages, \((\mathcal{N}, \Psi, \sigma) \mapsto (\mathcal{N} + \xi_{\mathcal{N}}, \Psi + \xi_\Psi, \sigma)\) is a bijection that preserves the distribution.
Under it and the changed data, the batched word \(\Phi'\) is unchanged, hence so is everything BaseFold sends and opens; the opened symbols of every data column are unchanged, since \(\hat{\Theta}_h\) vanishes on \(\mathcal{W}\); those of \(\Psi\)'s eight base columns change by the coordinates of \(-\hat{\xi}_\Phi(\omega)/\zeta = 0\); \(\mle{\Psi}(r, 0)\) changes by \(-\mle{\xi}_\Phi(r, 0)/\zeta\), a combination of \(\mathcal{K}\)'s claims, hence zero; and the caps and paths are computed from unchanged opened digests and, in the hybrid, uniform digests of unopened subtrees.
\end{proof}

\begin{lemma}[Libra opening]
\label{lem:masked-g}
Fix the challenges of the Libra vector's opening, with \(\vartheta \ne 0\), and suppose \(2 N_Q \le 2^{n_{\mathrm{Lib}}}\), where the vector's data and its random half \(\mathcal{N}\) have \(2^{n_{\mathrm{Lib}}}\) entries each.
In the hybrid, for any two assignments of the coefficient slot with equal claim, the opening's views have the same distribution over \(\mathcal{N}\), the mask \(\mathcal{B}\) and the salts \(\sigma\).
\end{lemma}

\begin{proof}
Let \(\mathcal{K}\) be the difference and \(\mathcal{Y}\) the at most \(2 N_Q\) points \(\omega^2\) of the opened positions \(\pm\omega\); with \(\hat{\mathcal{B}}_0\) and \(\hat{\mathcal{B}}_i\), \(i \ge 1\), the encodings of the base-field coordinates of \(\mathcal{B}\), an opened leaf's symbols \(\hat{\mathcal{D}}(\omega^2) \pm \omega \hat{\mathcal{B}}_0(\omega^2)\) and \(\pm\omega \hat{\mathcal{B}}_i(\omega^2)\), \(i \ge 1\), are in bijection with \(\hat{\mathcal{D}}(\omega')\) and the \(\hat{\mathcal{B}}_i(\omega')\), \(\omega' \in \mathcal{Y}\).
As above, choose \(\xi_{\mathcal{N}}\) so that \(\Theta = (\mathcal{K} \,\|\, \xi_{\mathcal{N}})\) has \(\hat{\Theta} = 0\) on \(\mathcal{Y}\), and let \(\xi_{\mathcal{B}} = -\frac{1 - \vartheta}{\vartheta} \Theta\), an \(\Fo\)-valued vector; \((\mathcal{N}, \mathcal{B}, \sigma) \mapsto (\mathcal{N} + \xi_{\mathcal{N}}, \mathcal{B} + \xi_{\mathcal{B}}, \sigma)\) preserves the distribution, \(\mathcal{B}\) being uniform over \(\Fo\)-valued vectors.
Then \(T = (1 - \vartheta) \mathcal{D} + \vartheta \mathcal{B}\) is unchanged, and with it every message after the first round; the first round reveals the batched claim \(\langle \varpi, \mathcal{D} \rangle\) and \(\langle \varpi, \mathcal{B} \rangle\), where the weight vector \(\varpi\) is zero on the random half, and the latter changes by \(-\frac{1-\vartheta}{\vartheta} \langle \varpi, \mathcal{K} \rangle = 0\); the opened symbols change by \(\hat{\Theta}(\omega')\) and by the coordinates of \(-\frac{1-\vartheta}{\vartheta}\hat{\Theta}(\omega')\), both zero on \(\mathcal{Y}\).
\end{proof}

The proof needs \(\mathcal{B}\) to be \(\Fo\)-valued, since \(\xi_{\mathcal{B}}\) has \(\Fo\) entries.
With \(N_Q = 89\), the hypotheses of \cref{lem:masked,lem:masked-g} are \(356 \le 2^{N_V}\) and \(178 \le 2^{n_{\mathrm{Lib}}}\), which the prover asserts.

\begin{lemma}[The hybrid]
\label{lem:hybrid}
Against a distinguisher that makes \(Q_{\mathrm{zk}}\) random-oracle queries, the real views and the hybrid views are at statistical distance at most \(4 \cdot 2^{22} Q_{\mathrm{zk}} (p^{-32} + 2^{-256}) = 2^{24} Q_{\mathrm{zk}} (p^{-32} + 2^{-256})\).
\end{lemma}

\begin{proof}
A leaf holds one row per column of the vector, followed by eight salt rows, hashed in chunks of 64 rows, and the prover checks that the salt rows fall in the last chunk; the leaf's digest is the hash of that chunk when there is one, and otherwise the chain \(\mathsf{ch}_0 = \mathsf{dg}_0\), \(\mathsf{ch}_i = \mathcal{H}(\mathsf{ch}_{i-1} \,\|\, \mathsf{dg}_i)\) of the chunk digests.
The last chunk contains 32 uniform salt elements, which the view never reveals, so its digest is uniform over 256 bits unless the distinguisher queries that chunk, with probability at most \(p^{-32}\) per query.
An unopened leaf's digest is the oracle's output on an input that is or contains that digest, so the views differ only if the distinguisher queries that input: probability at most \(p^{-32} + 2^{-256}\) per query and leaf, for at most \(2^{22}\) leaves in each of the four salted trees (witness, fractions, \(\Psi\), Libra vector).
The digests of earlier chunks, hashes of unsalted symbols, are never sent.
\end{proof}

\subsection{The theorem and its corollaries}

\begin{proof}[Proof of \cref{thm:hvzk}]
The simulator \(\Sim(X_q)\), given the public input and the verification key:
(1) samples the verifier's coins;
(2) samples every claim of a witness or fraction base column uniformly in \(\Fq\), and computes the claims of the fixed and statement columns and \(H(r)\);
(3) samples \(G\) and \(\mathit{rp}_0, \ldots, \mathit{rp}_{N_V - 1}\) as in \cref{lem:libra}, and sets \(g(r) = (\mathit{cl}_{N_V} - H(r)) / \lambda_g\);
(4) builds data with these claims: each witness and fraction base column zero except its padding entries, chosen to give the sampled claim (possible when the coefficients span), and the coefficient slot with \(g_0 \equiv g(r)\) and \(g_j \equiv 0\) for \(j > 0\), whose claim is then \(g(r)\); as in the protocol (\cref{sec:zkl-pcs}), the Libra opening proves this one claim, so of the coefficients it reveals only the functional \(g(r)\);
(5) runs the honest commitments and openings on this data with fresh randomness and the sampled coins, and outputs the transcript.
Let \(\mathsf{Good}\) be the event that \(\zeta \ne 0\), \(\vartheta \ne 0\), \(\lambda_g \ne 0\) and \(r\) lies outside the exceptional set of \cref{lem:uniform} for every domain; since \(n_d - N_\Pi \le N_V\), its complement has probability at most \(2/|\Fo| + 1/|\Fq| + N_{\mathrm{dom}}(N_V/|\Fq| + 22\,p^{-4})\).
Fix coins in \(\mathsf{Good}\) and work in the hybrid.
Write a view as \((\mathbf{v}, G, \mathit{rp}, g(r), \mathit{op})\), where \(\mathbf{v}\) are the claims of the witness and fraction base columns (the other claims are public functions of \(r\)) and \(\mathit{op}\) is everything the commitments and openings send.
The prover's randomness splits into two independent parts: the padding entries and the coefficients of the \(g_j\), which determine the data, and the random halves, masks and salts, which the openings use.

\emph{The openings given the claims.}
By \cref{lem:masked,lem:masked-g}, for fixed data the distribution of \(\mathit{op}\) over the second part depends on the data only through \(\mathbf{v}\), the public claims and \(g(r)\) (the coefficients of \(g\) enter the commitments only through that claim); call it \(\mathcal{O}(\mathbf{v}, g(r))\).
As the second part is independent of the first, the real view is distributed as: draw \((\mathbf{v}, G, \mathit{rp}, g(r))\) from its real distribution, then \(\mathit{op} \sim \mathcal{O}(\mathbf{v}, g(r))\); the simulator's data has the claims \(\mathbf{v}\) and \(g(r)\) and its openings use fresh randomness, so its view is: draw \((\mathbf{v}, G, \mathit{rp}, g(r))\) as \(\Sim\) does, then \(\mathit{op} \sim \mathcal{O}(\mathbf{v}, g(r))\).

\emph{The claims and the sumcheck.}
In the real protocol \(\mathbf{v}\) is uniform in \(\Fq^{|\mathbf{v}|}\), independently of the witness, by \cref{lem:uniform}, as \(\Sim\) samples it.
Given the padding, \(H(r)\) is a public function of \(\mathbf{v}\) and \(r\), and by \cref{lem:libra} the conditional distribution of \((G, \mathit{rp}, g(r))\) depends on the padding only through \(\mathbf{v}\) and is the one that \(\Sim\) samples given \(\mathbf{v}\).
So the two views agree in the hybrid for coins in \(\mathsf{Good}\).
Charging \cref{lem:hybrid} once for the real and once for the simulated view, both of which commit with salted trees, adds \(2 \cdot 2^{24} Q_{\mathrm{zk}} (p^{-32} + 2^{-256}) = 2^{25} Q_{\mathrm{zk}} (p^{-32} + 2^{-256})\), which gives \(\epsilon_{\mathrm{zk}}\) and the numbers stated in \cref{thm:hvzk}.
\end{proof}

\begin{proof}[Proof of \cref{cor:nizk}]
The honest prover restarts on the \(2^{-44}\) event of a short challenge draw (\cref{sec:zkl-pcs}), and so does the simulator, which changes neither distribution.
For each proof of work, the simulator runs the prover's nonce search with the oracle sampled lazily at the fresh prefix, so the nonce is distributed as the prover's smallest passing one.
Every programmed prefix contains the cap of the witness vector, the transcript's first message after the public input; in the hybrid every entry of that cap has min-entropy at least 256 bits, so a distinguisher queried a programmed prefix before the programming with probability at most \(Q_{\mathrm{zk}}\, 2^{-256}\) per prefix.
Otherwise the programmed oracle is distributed as a random oracle, and the simulated proof as \(\Sim\)'s transcript~\cite{fkmv12}.
\end{proof}

\begin{proof}[Proof of \cref{cor:client}]
The final proofs of one batch share the witness (the layer-2 proof), but each draws its own randomness and salts, so given that witness they are independent.
The joint view of the clients in \(J\) is simulated by running the simulator of \cref{cor:nizk} once per client from \((X_q)_{q \in J}\); the simulators program one shared oracle at disjoint prefixes, because each final layer's transcript first absorbs the digest of its verification key, and the keys of different client indices have different digests.
A hybrid over the clients of \(J\), replacing one real proof by a simulated one at a time, gives the bound \(|J| (\epsilon_{\mathrm{zk}} + Q_{\mathrm{zk}}\, N_{\mathrm{ch}} 2^{-256})\).
\end{proof}

\paragraph{Tests.}
For the Libra vector's commitment, a test checks that the even parts of opened pairs vary between commitments of the same data and that the mask is \(\Fo\)-valued (a base-field mask puts every table entry after the first round in \(\mathrm{span}_{\Fp}(1, \vartheta)\)).
For the common-point opening, a test checks that two commitments of the same data share no codeword symbol and no BaseFold message beyond the claims.
A statistical test proves a small circuit 24 times for each of two witnesses with the same public input and compares, message by message, the distributions of the revealed values by a two-sample chi-square test (standard score \(-0.4\)) and counts values repeated across proofs (0, against 0.39 expected for uniform values); with the prover's randomness set to zero it gives a standard score of 273 and \(37{,}168\) repeated values.

\section{Forked Transcripts}
\label{app:forks}

The GLM-5.3-Flash main proof (\cref{sec:glm}) runs on eight ranks, each committing and proving a contiguous range of layers; after the statement and a layout message of parameters, rank 0 absorbs all caps in a fixed order, merges the LogUp multiplicities, checks a proof of work and draws \((Z, \beta)\).
Each work unit (a layer, a mixing group, the output layer, the embedding, and the LogUp table side) then proves on its own \emph{fork} of the transcript, whose sponge starts from the main state after \((Z, \beta)\) and the fork's label and first absorbs the final states of the forks whose claims it opens; the main transcript then absorbs every fork's final state in a fixed order and runs the opening.
Layer 1 is proved on eight ranks in the same way, each on its own fork after \((Z, \beta)\), with one opening.
The forks need an argument of their own, since the Fiat--Shamir analysis of round-by-round soundness~\cite{rbr} hashes the whole prefix for every challenge.

\begin{lemma}[Forked transcripts]
\label{lem:forks}
Consider a public-coin protocol whose transcript has a prefix \(\mathcal{T}_0\) (every commitment, the lookup proof of work and the LogUp challenges), forks \(\mathfrak{f} \in \mathfrak{F}\), and a final part (the commitment's opening).
The challenges of fork \(\mathfrak{f}\) are random-oracle outputs on an injective encoding of a digest of \(\mathcal{T}_0\)'s state, \(\mathrm{label}(\mathfrak{f})\), digests of the final states of the forks in \(\mathrm{prod}(\mathfrak{f})\) and the messages of \(\mathfrak{f}\) so far; the labels are distinct from each other and from the main transcript's label, and the producer relation is acyclic.
The final part's challenges hash the main state after it has absorbed the digest of every fork's final state in a fixed order.
Every claim made in fork \(\mathfrak{f}\) is opened in a fork that has \(\mathfrak{f}\) among its producers or carried to the final part; a fork may also read values that another part proves from the committed columns and \(\mathcal{T}_0\) alone, such as the LogUp chunk sums that \texttt{tab} combines and the dynamic-set sums of all forks, which the final part reads, whose \emph{true values} \(\mathcal{T}_0\) fixes.
Call a fork (or the final part) doomed if some class is not close in its distance \(\Delta_{L_c}\) (\cref{app:pcs-classes}, paragraph \emph{Classes}), or if, for the committed columns, it holds a false claim (made in it or received from a producer), a value it proves that differs from its true value, or a constraint, LogUp root or reduction that does not hold, with every value read from another part taken at its true value.
Let \(\epsilon_{\mathrm{rbr}}\) bound, per hash evaluation, the probability that a round of a fork or of the final part leaves the doomed set, and the probability that the LogUp challenges of \(\mathcal{T}_0\) make the LogUp identity hold for an assignment that violates it.
Then a prover with \(Q\) oracle queries makes the verifier accept, while the committed assignment does not satisfy the relation, with probability at most \(Q \cdot \epsilon_{\mathrm{rbr}} + Q^2/p^8\) plus the terms of \cref{lem:tree,lem:pcs-ud}.
\end{lemma}

\begin{proof}[Proof sketch]
By \cref{lem:tree} the caps in \(\mathcal{T}_0\) fix the committed tuples, and a close class has one \(\Delta_{L_c}\) decoding, so whether a part is doomed is a function of the inputs of its own hash queries.
An 8-element digest that a fork absorbs is the output of an earlier query on the producer's final state and, up to a collision of two digests (probability at most \(Q^2/p^8\)), determines that state.
Since the encoding is injective and the labels are distinct, every query is an attempt at one round of one part, which leaves that part's doomed set with probability at most \(\epsilon_{\mathrm{rbr}}\).
Suppose the assignment violates the relation and \(\mathcal{T}_0\)'s LogUp challenges did not hide it.
Then some part is doomed when it starts: a class that is not close dooms every part; each domain and reduction belongs to one fork; and if the LogUp identity fails, the true chunk sums, fixed before \texttt{tab} draws its combination challenge, fail \texttt{tab}'s comparison except with probability \(1/|\Fq|\).
A part that reads a value that differs from the true one does not escape by it, since the part that proves the value is then doomed and must escape too.
A false claim stays in its fork until a consumer opens it, and the consumer absorbs the producer's final state before its first challenge, so it starts doomed; or the claim reaches the final part, which absorbs every fork's state before its first challenge.
As the producer relation is acyclic, an accepting run needs an escape at some query; a union bound over the \(Q\) queries concludes.
\end{proof}

For layer 1's rank forks the lemma applies with no producers; doom uses the distance of the union of a class's columns over all ranks' trees, which are queried at the same positions, and \cref{lem:pcs-ud} covers the batching over ranks, since the opening meets (GP1) to (GP4).
We do not know of this argument in the literature, and we list it as a risk: it would follow from a round-by-round Fiat--Shamir theorem for challenges that hash a function of the prefix that determines the state of their part, which~\cite{rbr} does not state, and it needs the unique-decoding regime.
The standard alternative, a lock-step transcript in which every active fork sends its message in each global round and one transcript absorbs them in a fixed order, changes the proof format, and its prove phase would take at least about 1.8 times as long at \(1 \times 4\)K and 1.5 times at the larger shapes, a lower bound from the counted rounds (167{,}709 and 327{,}261) and a measured 326\,\(\mu\)s per round; the GLM parameters are listed in \cref{sec:glm-proto}.

\section{Parameters}
\label{app:params}

\begin{table}[h]
\centering\small
\begin{tabular}{@{}p{0.2\linewidth}p{0.4\linewidth}p{0.34\linewidth}@{}}
\toprule
Item & Main proof, layers 1 and 2 & Final layer \\
\midrule
Field, challenges & \(\Fp\), \(\Fq\) (protocol), \(\Fo\) (commitment) & same \\
Transcript & Poseidon2 duplex sponge, rate 8 & BLAKE3, as in the Sable paper \\
Merkle trees & Poseidon2 sponge leaves (64-column chunks), compression nodes, caps of \(2^7\) & BLAKE3 leaves (64-column chunks) and nodes, caps of \(2^7\); 8 salt rows per leaf of a hiding tree \\
Code rate & \(1/2\) & \(1/8\) \\
Queries, proof of work & 177 (unique-decoding regime), 30 bits & 89 (unique-decoding regime), 30 bits \\
LogUp & LogUp-GKR (main proof: chunked tables; layers: one identity); 11-bit (main proof) and 14-bit (layers) proof of work & committed fractions, 8 lookups per fraction column; 14-bit proof of work \\
Tuple coefficients & 8 independent & 8 independent \\
Sumcheck & one per domain & one over all domains, Libra mask of degree \(\deg_g\) \\
Padding & none & the last 64 rows, or \(\max(n'_d, 6) + 1\) variables for a domain of \(n'_d\) variables \\
Hiding data columns & none & data columns of \(2^{N_V}\) entries with a random upper half; \(\Fo\)-valued randomizer \(\Psi\) (8 columns); Libra vector: random half and \(\Fo\)-valued mask (8 columns) \\
Opening & batched claims by sumcheck & one point (claims sent as domains are bound); Libra vector by sumcheck \\
Final message, oracles & \(2^5\) entries in the clear, an oracle every second level & same \\
\bottomrule
\end{tabular}
\caption{Protocol parameters of the layers, as used in \cref{sec:eval}.  The query counts put each commitment in the unique-decoding regime: \((3/4)^{177} \le 2^{-73.4}\) at rate \(1/2\) and \((9/16)^{89} \le 2^{-73.8}\) at rate \(1/8\), each followed by a 30-bit proof of work.}
\label{tab:params}
\end{table}

\end{document}